\documentclass[amsmath,amssymb,aps,prb,reprint,floatfix]{revtex4-2}
\usepackage{ragged2e}
\usepackage{amsmath}
\usepackage{graphicx}
\usepackage{dcolumn}
\usepackage{bm}
\usepackage[utf8]{inputenc}
\usepackage{subcaption}
\usepackage{placeins}
\usepackage{hyperref}
\usepackage{etoolbox}
\renewcommand{\bibsection}{\section*{References}}
\makeatletter

\def\CombinedPart{main}
\patchcmd{\frontmatter@footnotemark}{frontmatter.#1}{frontmatter.\CombinedPart.#1}{}{\errmessage{Footnote mark patch failed}}
\patchcmd{\frontmatter@makefntext}{frontmatter.\expandafter}{frontmatter.\CombinedPart.\expandafter}{}{\errmessage{Footnote text patch failed}}
\patchcmd{\titleblock@produce}{\label{FirstPage}}{\phantomsection\label{\CombinedPart:FirstPage}}{}{\errmessage{FirstPage patch failed}}
\patchcmd{\NAT@bibsetnum}{\ref{LastBibItem}}{\ref{\CombinedPart:LastBibItem}}{}{\errmessage{Bib width patch failed}}
\patchcmd{\endthebibliography}{\label{LastBibItem}}{\label{\CombinedPart:LastBibItem}}{}{\errmessage{Bib label patch failed}}
\let\auto@bib@innerbib\@empty
\let\write@bibliographystyle\relax
\let\@bibdataout@init\relax
\auto@bib@empty
\let\CombinedAuthor\author
\let\CombinedAffiliation\affiliation
\let\CombinedEmail\email
\let\CombinedThanks\thanks
\def\CombinedRestartFrontmatter{%
 \frontmatter@init
 \let\author\CombinedAuthor
 \let\affiliation\CombinedAffiliation
 \let\email\CombinedEmail
 \let\thanks\CombinedThanks
 \let\maketitle\frontmatter@maketitle
 \global\setbox\absbox\box\voidb@x
}
\def\CombinedOneColumn{%
 \onecolumngrid
 \clearpage
 \@booleanfalse\twocolumn@sw
 \let\set@footnotewidth\set@footnotewidth@one
 \let\compose@footnotes\compose@footnotes@one
 \def\title@column##1{\minipagefootnote@init##1\minipagefootnote@foot}
 \def\close@column{\newpage}
}

\makeatother
\begin{document}

\title{\Large Theory of STM-Induced Hydrogen Desorption from Diamond}
\vspace{1em}

\author{Lachlan Oberg$^{1}$}\email{Corresponding author: l.oberg@qut.edu.au}
\author{Cedric Weber$^2$}
\author{Marcus W. Doherty$^2$}

\affiliation{%
  $^1$ Advanced Sensing and Quantum Systems,
  Queensland University of Technology, Gardens Point Campus, Brisbane, QLD 4000, Australia.%
}
\affiliation{%
  $^2$ Quantum Brilliance Pty Ltd, 60 Mills Road, Acton, ACT 2601, Australia.%
}

\date{\today}

% Source: text/sections/abstract.tex
\begin{abstract}

A bottom-up fabrication technique for nitrogen-vacancy (NV) centers is critical for unlocking the next generation of diamond quantum technologies. Specifically, the ability to deterministically position NV centers with atomic-scale precision would enable scalable and room-temperature quantum computers and quantum sensors with unprecedented sensitivity. Such fabrication technologies already exist for Si and Ge-based architectures, where a scanning tunneling microscope is used to nanopattern surface adsorption sites through targeted desorption of hydrogen (H) termination. While several proof-of-concept demonstrations for STM-based H desorption on diamond exist in the literature, there is limited control or understanding of the underlying physics. Consequently, this work rigorously establishes a theory of STM-induced H desorption on diamond with a focus on guiding experimental implementation. Density functional theory is used to identify the electronic and vibrational structure of the technologically relevant H--C(100):$2\times1$ and H--C(111):$1\times1$ surfaces. This reveals that desorption occurs through inelastic tunneling via electron and hole resonances associated with vibrational stretch modes of the C--H bond, and we determine the experimental voltages required to achieve desorption. The critical current required to induce desorption is quantified through perturbation theory, and we predict that H desorption should be facile on the scale of tens of nA. We conclude that STM is a viable method for nanopatterning adsorption sites in pursuit of bottom-up NV center fabrication.

\end{abstract}

\maketitle

% Source: text/sections/introduction.tex
\section{Introduction}
\label{main:sec:int}

The nitrogen-vacancy (NV) center is a point defect in diamond which enables room-temperature quantum computing~\cite{main:Doherty2013,main:Oberg2019Transport} and quantum sensing~\cite{main:Oberg2020Electrometry,main:Barson2021Electrometry}. While small-scale quantum computers have already been developed, the barrier to large-scale devices is a scalable fabrication technique for NV centers~\cite{main:Oberg2025BottomUp,main:ObergThesis2024,main:ObergPatent}. For optimal device performance, many NV centers must be positioned to within 10--15~nm of each other with a spatial precision of several nanometers. This level of accuracy is currently unobtainable at scale using top-down fabrication techniques for NV centers such as ion implantation. Recent work has therefore proposed a bottom-up fabrication protocol following similar methods in silicon and germanium quantum technologies~\cite{main:Fuechsle2012,main:Scappucci2011}. This method would similarly enable fabrication of next-generation diamond quantum sensing devices with unprecedented sensitivity~\cite{main:Yoshinaga2021}.

In the proposed technique, atomic-scale spatial precision is achieved using a scanning tunneling microscope (STM) operating in an unconventional desorption mode. Beginning with a hydrogen-terminated diamond surface, the STM is used to target and remove individual hydrogen (H) atoms through so-called desorption lithography. This produces a chemically-reactive carbon (C) surface radical which subsequently acts as an adsorption site for a N-containing molecule~\cite{main:Oberg2026DanglingBond,main:Griffin2026Acetonitrile}. The N surface adsorbate is then converted to a bulk NV center through diamond overgrowth using chemical vapour deposition~\cite{main:Oberg2021NitrogenOvergrowth,main:Oberg2025BottomUp}. Critically, H desorption is the lynchpin for this bottom-up fabrication process because it determines both reaction chemistry and position of the NV centers. The ultimate goal is deterministic desorption of a target H atom with single-site precision. While similar capabilities exist on both Si and Ge surfaces, H desorption on diamond  has only been explored in two proof-of-concept demonstrations~\cite{main:BobrovHDL,main:Sung2025SurfaceNoise}. These demonstrate that single-site desorption is feasible on diamond, but there is currently limited control over the yield and spatial precision necessary for bottom-up fabrication.

A theory for H desorption on diamond is essential for its experimental maturation, but has so far been neglected in the literature. Consequently, the aim of this paper is to develop a systematic understanding of STM-based H desorption on diamond to guide experimental implementation. We focus on both the H--C(100):$2\times1$ and H--C(111):$1\times1$ diamond surfaces, as these are the most common facets and also those most amenable to bottom-up fabrication\cite{main:Oberg2025BottomUp}. We consider desorption via inelastic tunneling, which is also termed the \textit{below threshold} regime, low bias regime, or DIMET (desorption induced by multiple electronic transitions) in the literature~\cite{main:Shen1995,main:Avouris1996}. This desorption mode uses lower biases in the tunnelling regime to enable greater control of the desorption rate and resolution, and is contrasted with the \textit{above threshold} regime which occurs at higher sample bias~\cite{main:Shen1995}. The latter is not considered here as it possesses much lower spatial precision and is therefore expected to be unsuitable for bottom-up fabrication on diamond. Our theoretical treatment adapts conventional frameworks for inelastic scattering to the context of diamond. This is a perturbative method originally formulated by Persson and Baratoff~\cite{main:Persson1987} and then expanded by Stokbro~\textit{et al.}~\cite{main:StokbroHOMO,main:StokbroLUMO} for compatibility with \textit{ab initio} techniques.

The structure of this work is as follows. Section~\ref{main:sec:CM} presents our computational methodology using density functional theory (DFT). This is used to model the electronic properties of the diamond surface and reveal key features relevant to H desorption. Section~\ref{main:sec:ME} introduces a master equation formalism for describing the rate of desorption. This reveals a competition between cooling due to phonon relaxation and heating due to inelastic tunneling within the vibrational eigenstates of the C--H stretch mode. In Section~\ref{main:sec:VP} we identify the vibrational modes explicitly and estimate the relaxation rate. In Section~\ref{main:sec:EP} we show that inelastic scattering is mediated through hole and electron resonances associated with the C--H bonding and anti-bonding orbitals, and present an anharmonic perturbation theory to calculate the inelastic tunneling rate. In Section~\ref{main:sec:CC} we solve the master equation to calculate the critical elastic currents required for H desorption. In Section~\ref{main:sec:conc} we conclude that STM-based H desorption is substantially more difficult on diamond than silicon, but appreciable desorption yields can be attained through large (but practically achievable) tunnelling currents.

%

% Source: text/sections/computational.tex
\section{Computational methodology and Surface Electronic Structure}
\label{main:sec:CM}

\subsection{Density functional theory}

DFT was performed using the Vienna \textit{Ab initio} Simulation Package (VASP)\cite{main:Kresse1996,main:Kresse1996a} employing the projector-augmented wave method\cite{main:Blochl1994,main:Joubert1999}. We use a plane-wave energy cut-off of 600~eV, an electronic convergence tolerance of 0.1~meV, and an $8\times8\times1$ Monkhorst--Pack $\mathbf{k}$-point mesh~\cite{main:Monkhorst1976}. Geometries for the slab models used to represent the surface were optimised using PBE functionals~\cite{main:Perdew1996} to a force tolerance of $10^{-4}$~eV/\AA. Electronic calculations for the surface use either PBE or HSE06 functionals~\cite{main:Heyd2003,main:Krukau2006} depending on the context, with the choice specified in the text.

The diamond surfaces were represented using slab models. The dimensions were chosen by optimising quantities relevant to the surface electronic structure to a target energy resolution of approximately 25~meV. Specifically, the slab thickness was optimised through convergence of the electron affinity while the lateral dimensions were optimised by minimising inter-cell interactions between defects. Details of these optimisations are provided in~\cite{main:ObergThesis2024}. The optimised slabs have dimensions as follows: $5\times4\times6$ primitive unit cells consisting of 240 C atoms and 40 H atoms for (100), and $5\times6\times5$ primitive unit cells consisting of 300 C atoms and 60 H atoms for (111). Visualisations of these slabs are provided in \hyperref[supp:sec:supp-slab-model]{Section~S2} of the Supporting Information (SI). Successive cells in the out-of-plane direction are separated by 15~\AA. Electric-field effects were included self-consistently through an artificial dipole layer in the vacuum region. This produces a constant external field normal to the slab.

\subsection{Electronic Structure of the Diamond Surface}

\begin{figure*}[t]
    \centering
    \begin{subfigure}[b]{0.88\textwidth}
        \centering
        \includegraphics[width=\linewidth]{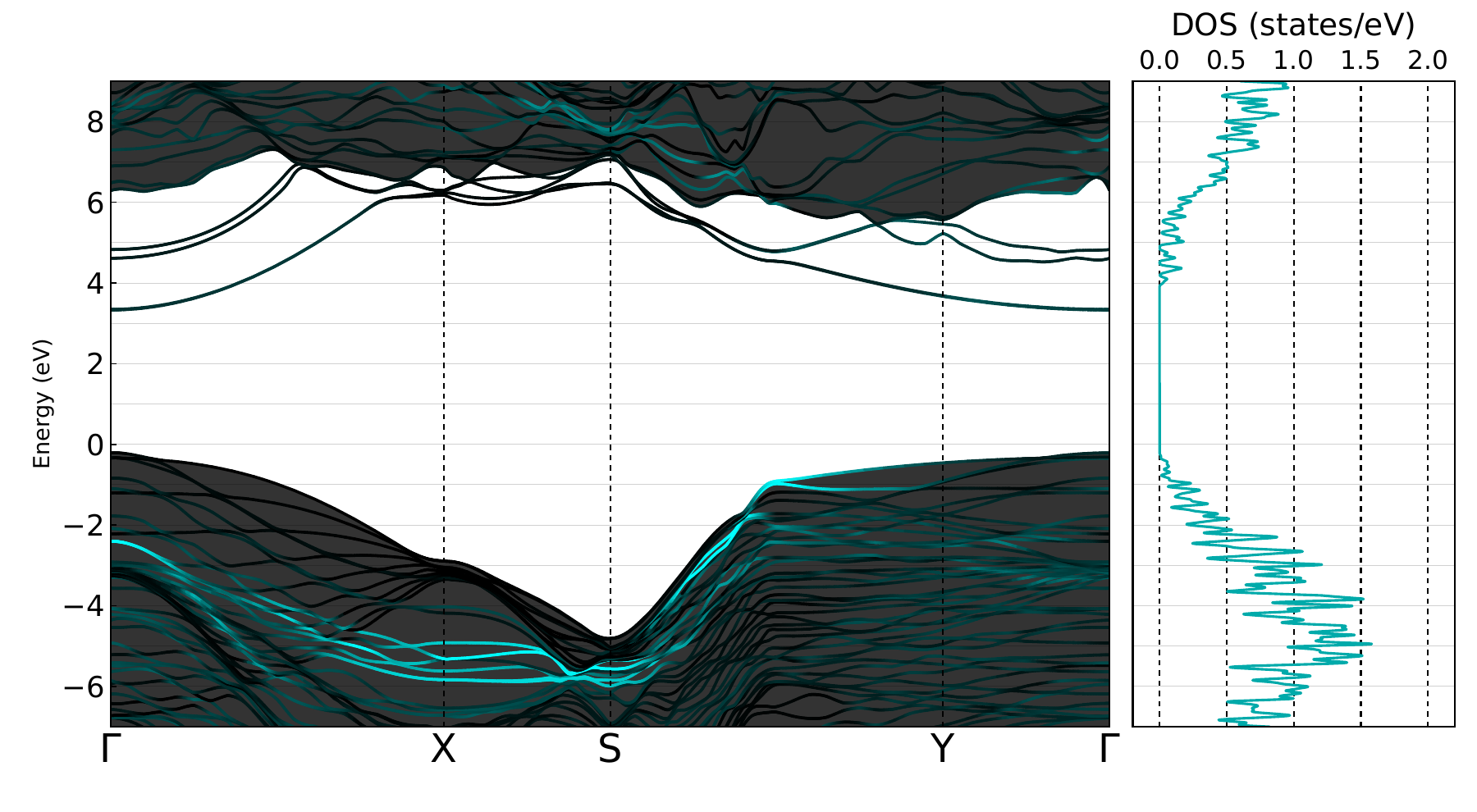}
        \caption{Band structure. States related to surface C atoms are identified through a PDOS and depicted in cyan.}
        \label{main:fig:comp-HC100-bands}
    \end{subfigure}

    \medskip
    \begin{subfigure}[b]{0.40\textwidth}
        \centering
        \includegraphics[width=\linewidth]{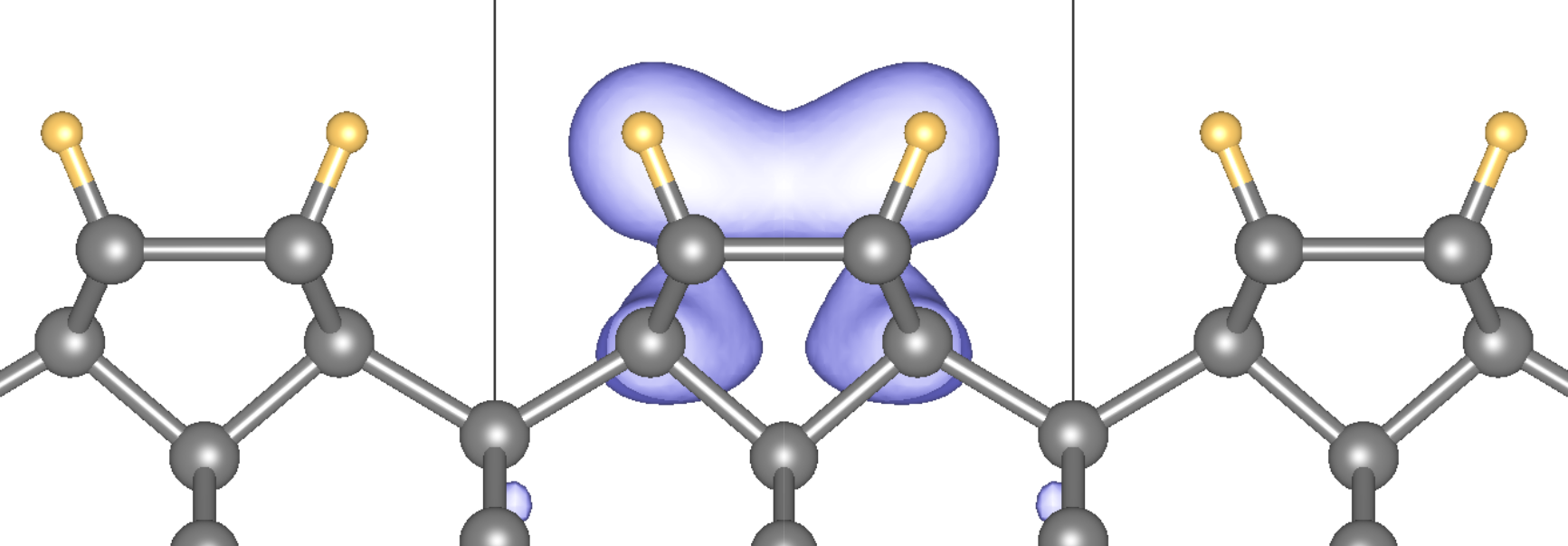}
        \caption{The C--H bonding orbital sampled at the $X$ point.}
        \label{main:fig:comp-HC100-bonding}
    \end{subfigure}\hfill
    \begin{subfigure}[b]{0.40\textwidth}
        \centering
        \includegraphics[width=\linewidth]{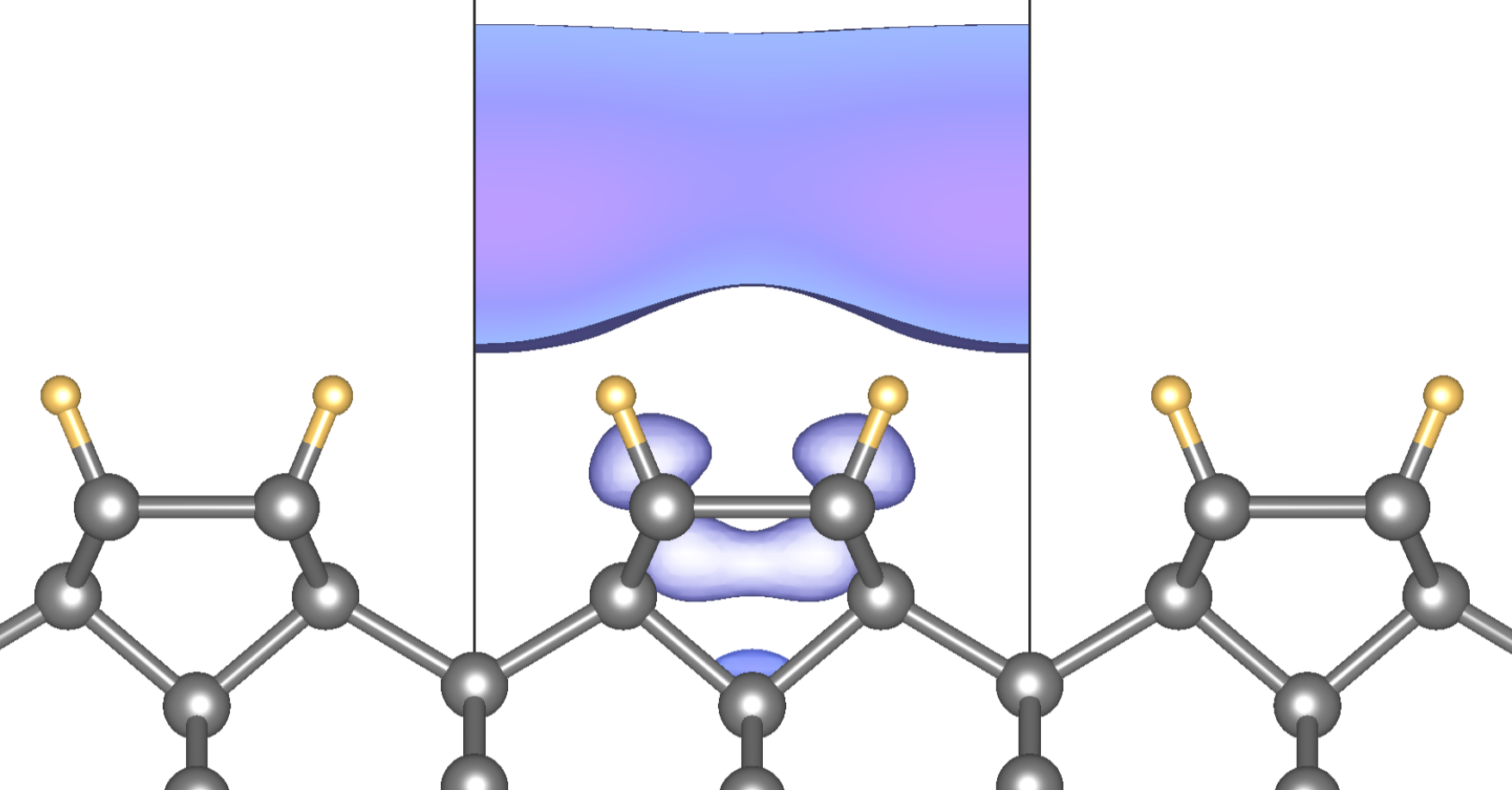}
        \caption{The image state/C--H anti-bonding orbital sampled at the $\Gamma$ point.}
        \label{main:fig:comp-HC100-antibonding}
    \end{subfigure}
    \caption{Electronic structure of the H--C(100):$2\times1$ diamond surface calculated using the HSE06 functional.}
    \label{main:fig:comp-HC100}
\end{figure*}

The aforementioned methodology was used to model the electronic structure of the H--C(100):$2\times1$ and H--C(111):$1\times1$ surfaces. This revealed critical electronic features of the C--H bonds relevant to H desorption. The bandstructure for the (100) surface is presented in Figure~\ref{main:fig:comp-HC100}, whereas the highly similar (111) band structure is included in \hyperref[supp:fig:comp-HC111]{Figure~S3} of the SI. States corresponding to the top-most surface C atoms have been highlighted in cyan and are accompanied by a projected density of states (PDOS). This has been determined through projection of the charge density onto Wigner-Seitz spheres surrounding each atomic centre. Also included in these figures are charge density isocontours of important states relevant to H desorption.

The band structures for both surfaces are characterised by the C--H bonding and anti-bonding orbitals. It will be shown in Section~\ref{main:sec:EP} that these orbitals are associated with resonances which facilitate H desorption, and hence they are now discussed in depth. For (100), the bonding orbitals are positioned deep into the valence band (approximately 5.5~eV below the VBM) and span the $\Gamma$, $X$, and $S$ high-symmetry points. A charge density isocontour for the bonding orbital located at the $X$ point is depicted in Figure~\ref{main:fig:comp-HC100-bonding}. The majority of the charge is localised on the C--H bond and is symmetric across the dimer. The bonding orbitals for the (111) surfaces are situated approximately $4-5$~eV below the VBM concentrated between the $\Gamma$ and $J$ high symmetries. The properties of the anti-bonding orbital are considerably more nuanced. For both surfaces, it is characterised by a strongly dispersive mid-gap state positioned approximately 3.7~eV above the VBM. The dispersion is parabolic and symmetric about $\Gamma$. Note that it is an acceptor state. Although the PDOS indicates that this state has little surface character, the isocontour depicted in Figures~\ref{main:fig:comp-HC100-antibonding} displays considerable charge density localised around and above the surface.

On closer inspection, these charge densities display character of both a C--H anti-bonding orbital and an \textit{image state}. The anti-bonding character is evident from a node which separates the two lobes centred on the surface C and H atoms. The image state is characterised by a localisation of charge density several angstroms above the surface and extending deep into the vacuum. First theorised by Shockley in 1939\cite{main:Shockley1939}, the existence of the image state is due to the surface's negative electron affinity and has been the subject of considerable literature\cite{main:Kaviani2014,main:Marsili2010,main:Voros2009,main:Patrick2013,main:Han2017}. \hyperref[supp:sec:supp-electronic]{Section~S3} of the SI investigates these image state properties further through an effective model compared to DFT results. To summarise, our computational methodology accurately represents expected properties of the diamond surface, in particular the C--H electronic structure which is critical to STM-induced H desorption.

% Source: text/sections/master_equation.tex
\section{Master equation formalism}
\label{main:sec:ME}

\begin{figure}[tb]
    \centering
    \includegraphics[width=0.95\linewidth]{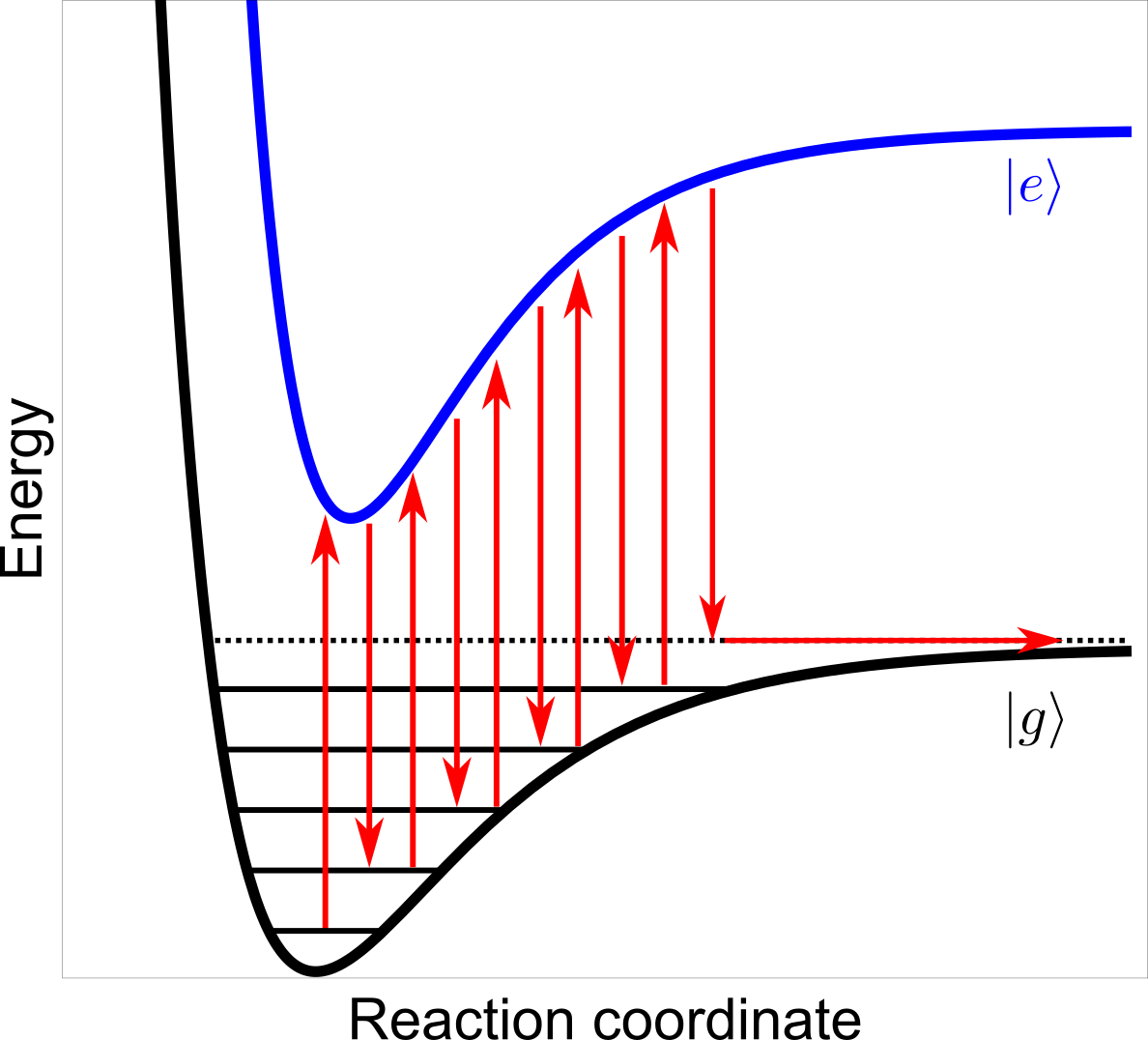}
    \caption{Schematic for the DIMET mechanism. Black and blue curves represent the potential energy surface (PES) for the ground and excited states respectively, while the red arrows represent electronic transitions and nuclear evolution. When the excited-state PES is short lived, multiple electronic transitions are required for desorption. These electronic transitions effectively couple vibrational modes of the ground-state PES, thereby inducing localised heating.}
    \label{main:fig:DIMET}
\end{figure}

The principle underlying below-threshold desorption is that many inelastic scattering events induce vibrational heating within the ground-state potential energy surface (PES). Desorption then occurs when the vibrational energy stored in the C--H bond exceeds the desorption energy barrier. This process is depicted schematically in Figure~\ref{main:fig:DIMET}. During tunnelling from tip to sample, a fraction of carriers will transiently occupy \textit{resonances} associated with the C--H bond. These are charged excited states localised to the bond and are termed as hole or electron resonances depending on the charge polarity. While the PES for these resonances are typically attractive, the resonance lifetimes are extremely short due to electronic broadening with the rest of the sample. Upon the carrier leaving the resonance, the C--H bond de-excites to the ground-state PES, but may retain either a higher or lower vibrational energy. Each electronic transition may therefore be conceptualised as an inelastic scattering event which couples together vibrational modes of the ground-state PES.

Desorption then occurs when many successive scattering events raise the vibrational energy in the ground-state PES beyond the required energy barrier. For this reason, the heating process is sometimes referred to as ``vibrational ladder climbing''~\cite{main:Tikhodeev2004}. Moreover, the process is often decoherent due to anharmonic coupling between the C--H bond vibrational modes and substrate phonons. While this can raise or lower the energy stored in the bond, the latter process is often much more likely. Hence, anharmonic coupling acts primarily as a channel for energy dissipation out of the C--H bond at a characteristic rate $\gamma$ (i.e. traversing down the ladder). Below-threshold desorption is therefore a competition between heating through inelastic scattering and cooling through phonon relaxation. In general, the desorption rate scales as $(I^\text{in}/q\gamma)^{m_\text{max}}$, where $I^\text{in}$ is the inelastic tunnelling current and $m_\text{max}$ is the number of electronic transitions required to achieve desorption. For context, perturbative treatments on H-terminated silicon identify $m_\text{max}=13$~\cite{main:StokbroLUMO} and therefore the onset of desorption is effectively a `switch' occurring above a critical tunnelling current. A key aim of this work is therefore to identify the critical tunneling current (and the corresponding desorption rate) on diamond.

The desorption rate may be calculated through the dynamical evolution of the vibrational system. This is described using a Lindblad master equation as follows
\begin{equation}\label{main:ME}
\frac{\partial \hat{\rho}_s}{\partial t} = -\frac{i}{\hbar}[\hat{H}_g,\hat{\rho}_s] + \mathcal{L}_D\hat{\rho}_s,
\end{equation}
for $\rho_s$ the density matrix corresponding with the C--H bond vibrational structure\cite{main:Boendgen2000}. The dissipative terms are given by
$$\mathcal{L}_D(\hat{\rho}_s) = \sum_{n,m}\hat{C}_{n,m}\hat{\rho}_s \hat{C}_{n,m}^\dagger -\frac{1}{2}\{\hat{C}^\dagger_{n,m}\hat{C}_{n,m},\hat{\rho}_s \},$$
where
$$\hat{C}_{n,m} = \sqrt{\Gamma_{n,m}}|n\rangle\langle m|$$
are the Lindblad operators. The terms $\Gamma_{m,n}$ define the transition rate from state $|n\rangle$ to $|m\rangle$ and are determined through the inelastic scattering current, $I^\text{in}_{m,n}$, and vibrational relaxation rate $\gamma_{m,n}$. In total, $\Gamma_{m,n} = I^\text{in}_{m,n}/q+\gamma_{m,n}$. Only diagonal elements of $\hat{\rho}_s$ are required to calculate the desorption rate, and fortunately the dynamical evolution of these terms can be recast from equation~\eqref{main:ME} into a much simpler form. Following the treatment provided in Appendix B.2 of~\cite{main:Boendgen2000},
\begin{equation}\label{main:MEf}
\langle n | \dot{\hat{\rho}}_s | n \rangle = \dot{\rho}_{n,n} = \sum_{m\neq n}\Gamma_{n,m} \rho_{m,m} - \rho_{n,n}\sum_{m\neq n}\Gamma_{m,n}.
\end{equation}
Or, alternatively
\begin{equation}\label{main:matMEf}
\dot{\vec{\rho}}_s=\mathbf{\Gamma}\cdot\vec{\rho}_s,
\end{equation}
for $\vec{\rho}_s$ a vector defined by the diagonal entries of $\hat{\rho}_s$ and $\mathbf{\Gamma}$ a matrix with elements $\Gamma_{n,m}$. Equation~\eqref{main:matMEf} defines a set of coupled differential equations which must be solved numerically. Importantly, the steady state solution is defined as the vector ${\vec{\rho}}^{\,\text{ss}}$ that satisfies $\mathbf{\Gamma}\cdot{\vec{\rho}}^{\,\text{ss}}=0$. This is simply the kernel of $\mathbf{\Gamma}$.

The steady state solution may then be used to calculate the desorption rate. This is given by the sum of all transition rates from bound states into continuum states multiplied by their respective population. Formally,
\begin{equation}\label{main:desSS1}
R = \sum_{m}^{m_\text{max}} \sum_k \Gamma_{k,m} \rho^{\text{ss}}_m,
\end{equation}
where the index $k$ represents the wavevector of the continuum wavefunctions. In practice, continuum states can be excluded from the evaluation of equation~\eqref{main:desSS1} using a closure approximation similar to that employed in standard perturbation theory~\cite{main:Sakurai1986}. We assume that the final bound state, $|m_\text{max}\rangle$, provides an effective representation of the continuum states. This is justified because the strongest coupling is between bound states with high energy and continuum states with low kinetic energy, and moreover these low energy continuum states are near resonant with $|m_\text{max}\rangle$. Hence, coupling of bound states to the whole continuum can be approximated by coupling with $|m_\text{max}\rangle$ as follows
\begin{equation}\label{main:desSS2}
R = \sum_{m}^{m_\text{max}-1} \Gamma_{m_\text{max},m} \rho^\text{ss}_{m}.
\end{equation}
This avoids the inconvenient normalisation of the continuum wavefunctions, and is similar to previous treatments of desorption using a truncated harmonic oscillator\cite{main:Gao1997}. We therefore use equation~\eqref{main:desSS2} in this work, but emphasise the conclusions for bottom-up fabrication are relatively unaffected by this choice. Due to the extreme scaling of desorption rate with tunnelling current, successful implementation of H desorption is more dependent on the ratio $q^{-1}I^\text{in}/\gamma$ than the specifics of the high energy vibrational states.

To summarise, equations~\eqref{main:desSS1} and~\eqref{main:desSS2} may be used to calculate the desorption rate given a suitable $\mathbf{\Gamma}$. Obtaining $\mathbf{\Gamma}$ requires a model for both the relaxation rate and inelastic scattering rate between the effective vibrational eigenstates. The following section focuses on identifying the vibrational eigenstates relevant to desorption and estimating their relaxation rate $\gamma$. Section~\ref{main:sec:EP} then identifies the resonances which couple to these vibrational eigenstates and derives an expression for the inelastic scattering rate.

%

% Source: text/sections/vibrations.tex
\section{Vibrational properties}
\label{main:sec:VP}

\subsection{Vibrational modes}

We first identify the vibrational modes associated with desorption and then estimate their relaxation rate. Fortunately, the vibrational structure of $\text{H--C(100):}2\times1$ and $\text{H--C(111):}1\times1$ surfaces has been the focus of numerous theoretical\cite{main:Sandfort1995} and experimental\cite{main:Lee1993} works. For both surface geometries, these have consistently identified three key optical branches relevant to the C--H surface bond; two bending modes at approximately 165~meV which are resonant with bulk optical branches, and a stretching mode at approximately 360~meV. These findings have been reproduced using DFT and are detailed in \hyperref[supp:sec:vibstruc]{Section~S4.1} of the SI, including the phonon band structures and depictions of the stretch modes.

\begin{figure}[t]
    \centering
    \begin{subfigure}[t]{0.48\textwidth}
        \includegraphics[width=\linewidth]{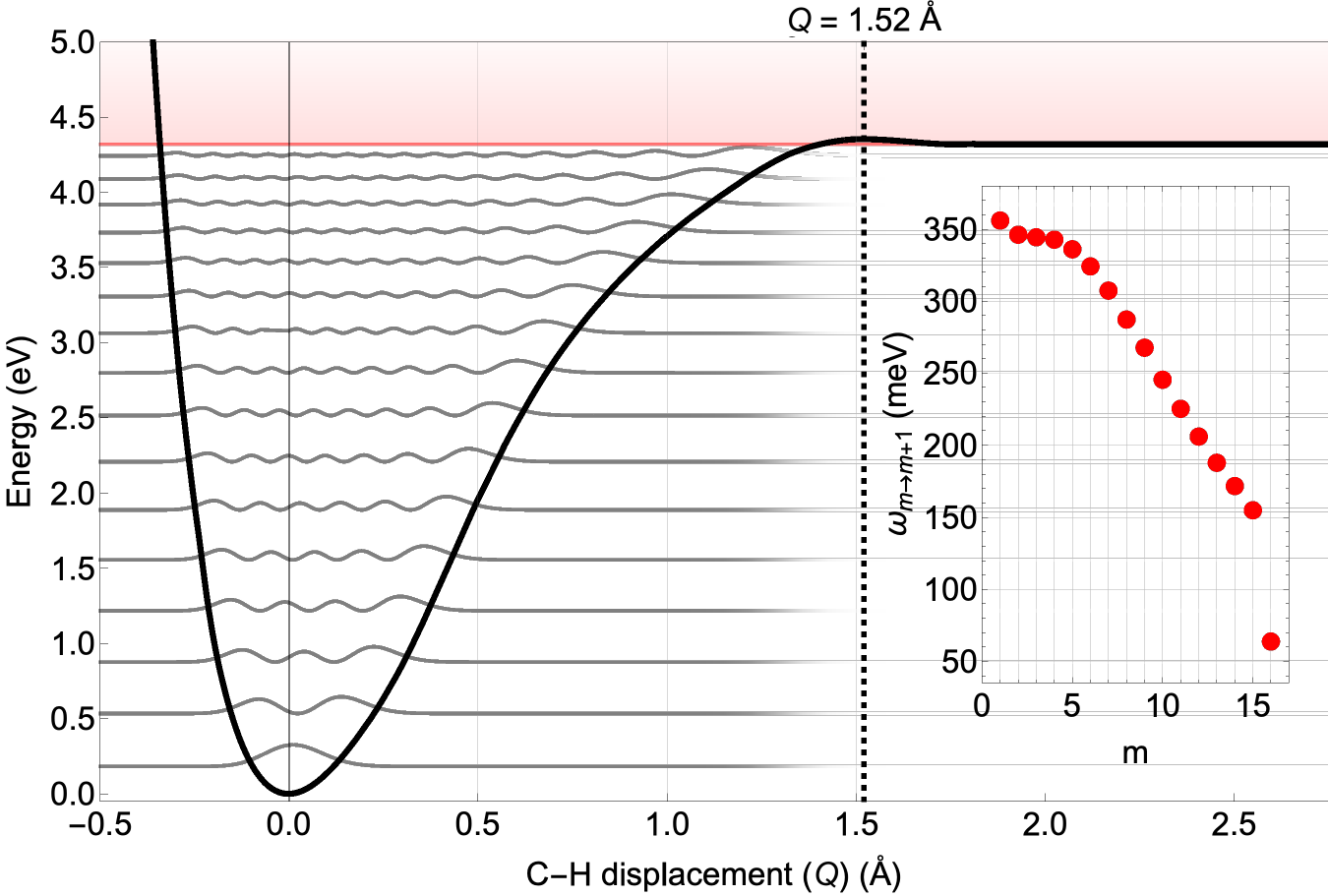}
        \caption{$\text{H--C(111):}1\times1$.}
    \end{subfigure}\hfill
    \begin{subfigure}[t]{0.48\textwidth}
        \includegraphics[width=\linewidth]{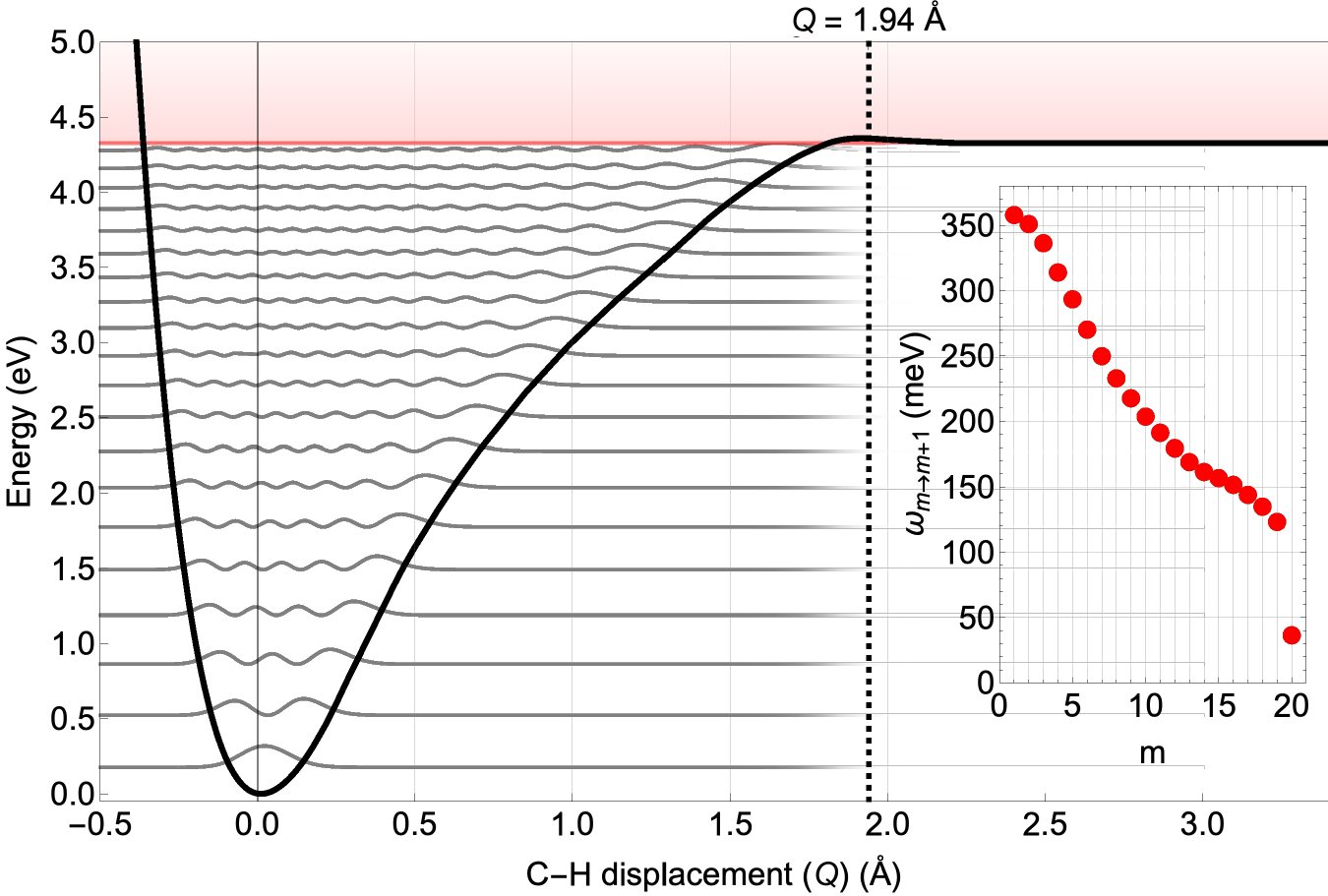}
        \caption{$\text{H--C(100):}2\times1$.}
    \end{subfigure}
\caption{PES and vibrational wavefunctions for the C--H stretching mode on the $\text{H--C(111):}1\times1$ and $\text{H--C(100):}2\times1$ surfaces. The reaction coordinate is parameterised by the C--H bond displacement, $Q$. The potential (black) is obtained through DFT using PBE functionals. Transition states have been identified at $Q=1.52$~\AA \ and 1.94~\AA \ for the (111) and (100) surfaces respectively. This corresponds to desorption of the H radical from the surface with an energy barrier of 4.35~eV and 4.33~eV respectively. The vibrational eigenstates have been calculated numerically, and the probability densities for the bound states are overlaid on the PES. Moreover, the position of the probability densities corresponds to the state eigenenergies. The highest bound states are $m_\text{max}=16$ and $m_\text{max}=20$ respectively, and are coloured red. The gradient fill beyond $m_\text{max}$ represents the continuum of unbound states. The insets display the transition energy between successive bound states.}\label{main:fig:PES}
\end{figure}

The stretching mode can be unambiguously identified with H desorption. To see this, consider the ground-state PESs for desorption of a single H atom from the $\text{H--C(111):}1\times1$ and $\text{H--C(100):}2\times1$ surfaces. These have been calculated using our slab model with PBE functionals and are depicted in Figure~\ref{main:fig:PES}. The reaction coordinate has been chosen parallel to the stretching mode vector and is parameterised by the C--H bond displacement from its equilibrium position (denoted as $Q$). For $\text{H--C(111):}1\times1$, a transition state can be identified at $Q=1.52$~\AA \ with a reaction barrier of 4.35~eV. Similar results are found for the $\text{H--C(100):}2\times1$ surface with a transition state of $Q=1.94$~\AA \ and a reaction barrier of 4.33~eV. The position of the transition state is extended for $\text{H--C(100):}2\times1$ due to the angle of the C--H stretching mode relative to the surface plane. Note that these barriers include contributions from both the dissociation of the C--H bond and the H atom overcoming the electrostatic repulsion of the proximate H termination. Regardless, beyond the transition state the H atom is considered to be fully desorbed and therefore ejected into the vacuum.

The ground-state PES defines the vibrational eigenstates central to the desorption model.  At the outset, an important distinction must be made between a single C--H stretch vibration targeted during HDL and the collective stretch eigenmodes. In the absence of localisation effects from the tip (discussed in \hyperref[supp:sec:vib-localisation]{Section~S4.3} of the SI), the former is not strictly an energy eigenmode. Instead, an isolated vibration is formally composed as a linear combination of de-localised planewaves. It will therefore diffuse across the surface after a characteristic timescale given by the dispersion of the optical stretch branch. Successful desorption requires that heating is faster than this timescale, and when this condition is satisfied, an isolated C--H stretch vibration may be treated as an effective mode. From an alternative perspective, consider that the collective stretch modes at $\Gamma$ are formed through a superposition of degenerate stretch vibrations localised at each C--H bond. As the coupling energy between adjacent vibrations is small (the phonon band structure in \hyperref[supp:fig:phonon_modes]{Figure~S6} of the SI reveals a dispersion of 5~meV) compared to the vibration energy (360~meV), each C--H vibration can then be considered as nearly independent. Hence, a target C--H vibration can be isolated as an effective mode through an appropriate change of basis in the degenerate subspace.

With this caveat, we now calculate the effective eigenmodes for an isolated C--H stretch vibration. These constitute the level structure for the aforementioned master equation framework and are obtained through numerical solution of the 1D nuclear Schr\"odinger equation. That is,
\begin{equation}\label{main:NSE}
\hat{H}_g \Psi = \left ( -\frac{\hbar^2}{2 \mu}\frac{d^2}{dQ^2}  + V_g(Q) \right ) \Psi = \Omega \Psi,
\end{equation}
for $\hat{H}_g$ the nuclear Hamiltonian, $\mu$ the reduced mass of the C--H vibration (approximately equal to the H mass), $V_g$ the ground-state PES, $\Psi$ the nuclear wavefunction, and $\Omega/\hbar$ the vibrational frequency. The bound states are denoted as $\hat{H}_g|m\rangle=\Omega_m |m\rangle$ and their real-space probability densities are overlaid on the PESs within Figure~\ref{main:fig:PES}. We identify $m_\text{max}=16$ and $m_\text{max}=20$ bound states for $\text{H--C(111):}1\times1$ and $\text{H--C(100):}2\times1$ respectively. The insets of Figure~\ref{main:fig:PES} display the transition energies between successive bound states, $\Omega_{m+1\rightarrow m}$. These decrease with increasing mode number indicating divergence from harmonic behaviour. The calculated anharmonicity for the first two transitions is large, with $\Delta\Omega_{2,1} -\Delta\Omega_{1,0} \approx -12$~meV for $\Delta \Omega_{m,n} = \Omega_m - \Omega_n$. This agrees well with the experimental value of 13.6~meV\cite{main:Chin1995Anharmonicity}. The large anharmonicity of the C--H bond has significant implications for relaxation and inelastic scattering.

\subsection{Vibrational relaxation}

Assessment of the relaxation rate is complicated due to the strong anharmonicity of the C--H bond. This has important consequences for the two forms of relaxation relevant to H desorption, coherent and incoherent. While the relaxation rate for the former can be determined relatively simply, calculation of the latter is a complex undertaking which is not performed in this work. Consequently, we now estimate a range of plausible relaxation rates through an evaluation of the literature. The desorption rate will then ultimately be solved over this range. This section provides an overview of our analysis, with a detailed assignment of relaxation rates provided in \hyperref[supp:sec:vibRel]{Section~S4.2} and \hyperref[supp:fig:updown]{Figure~S7} of the SI.

Firstly, consider coherent relaxation due to diffusion of an isolated vibration across the surface (also termed lateral energy transfer)\cite{main:Persson1995,main:Avouris1996}. This describes population loss in the target C--H bond due to interactions with neighbouring stretch vibrations. Recall that the isolated C--H vibration is not an eigenmode of the total system, but is instead composed of a superposition of optical stretching phonons which diffuse across the surface. The population loss from the target C--H bond occurs over a characteristic timescale determined by the dispersion of the relevant optical branch. This diffusion time therefore defines the coherent relaxation rate. First consider coherent relaxation for the $1\rightarrow0$ transition. Consulting \hyperref[supp:fig:phonon_modes]{Figure~S6} in the SI, the $m=1$ excited state of a target C--H bond possesses an appreciable PDOS throughout the Brillouin zone of the optical stretching branch. As long as the $m=1$ excited state is resonant with this optical branch, the isolated vibration will transfer into optical phonons which subsequently diffuse across the surface. The dispersion of the optical stretch modes was noted above as 5~meV, corresponding to a relaxation rate of $\gamma^\text{coh}_{1\rightarrow0} \approx 7 $~THz.

Fortunately, lateral energy transfer is expected to be negligible for higher excited states due to anharmonicity. For example, the $2\rightarrow1$ transition energy is reduced by 12~meV relative to $1\rightarrow0$ and hence it is no longer resonant with the narrow band of optical stretching modes. Coherent diffusion is still possible through the resonant transfer of two vibrational quanta between adjacent C--H stretch vibrations, but the rate of this process is expected to be negligible as it requires a quartic interaction. Indeed, due to strong anharmonicity the $m=2$ excited state has been characterised experimentally as a ``two-phonon bound state'' with extremely limited dispersion\cite{main:Chin1995Anharmonicity}. Lastly, note that dephasing from substrate phonons can also cause incoherent diffusion through F\"orster transfer\cite{main:Stokbro1999}. However, this is expected to occur on longer timescales of $T_2'=340$~ps and is therefore negligible\cite{main:Lin1996}.

Incoherent relaxation is the primary limitation to H desorption as it causes significant population loss for all vibrational eigenstates. While it has received modest experimental and theoretical attention in the literature, these results only pertain to the $1\rightarrow0$ and $2\rightarrow1$ transitions. These studies are now briefly reviewed beginning with experimental work. Sum-frequency generation measurements using an infrared pump and probe scheme have identified a $T_1$ lifetime of $19$~ps for the first excited state of the C--H stretch mode on $\text{H--C(111):}1\times1$ at 300~K\cite{main:Chin1995Anharmonicity}. Similar lifetimes are observed on the (100) and (110) facets\cite{main:Zhigilei1997}, corresponding to an incoherent relaxation rate of $\gamma^\text{inc}_{1\rightarrow0}=0.05$~THz. Note that these experiments probe collective excitations of the surface, and therefore it must be assumed that the relaxation rates for an individual bond are comparable. This approximation is effective for simulating desorption on the H--Si surface\cite{main:StokbroLUMO,main:StokbroHOMO}.

The $1\rightarrow0$ relaxation rate has been validated computationally using a combination of Bloch–Redfield theory and classical molecular dynamics\cite{main:Sun1994,main:Sun1997,main:Lu1998,main:Smirnov1998}. The decay pathway is believed to occur through a 1:3 resonance with two C--H bending modes and one substrate phonon with an energy of approximately $30$~meV. The same theory also predicts that higher-energy excited states may have a much lower lifetime. Strong anharmonicity reduces the transition energy for excited states, thereby enabling lower-order decay pathways. Of these, only the transition $2\rightarrow1$ has been calculated explicitly and found to have a lifetime of 0.3~ps at 300~K through a 1:2 resonance with two C--H bending modes~\cite{main:Sun1994}.

This relaxation rate is fast ($3.5$~THz) and would render HDL challenging if similar results also hold for $m>2$. As calculated below in Section~\ref{main:sec:CC}, the current tunnelling into a single C--H bond would have to exceed $100$~nA. However, directly extrapolating this lifetime to higher excited states is not straightforward due to the complexity of anharmonic coupling and modelling difficulties therein. Proper treatment requires high quality simulations including careful consideration of the following parameters: interaction order, resonance, mode overlap, and density of states for both surface and substrate phonons. While such work has been performed for H-terminated Si surfaces, these have not yet been extended to diamond and their calculation is not attempted in this work. Instead, the relaxation rate for an individual C--H vibration is estimated using literature results in tandem with the previously calculated vibrational structures. This analysis is performed in \hyperref[supp:sec:vibRel]{Section~S4.2} of the SI. We conclude that a plausible regime for relaxation between vibrational modes is $0.05$--$7$~THz, which is constrained by the rates for the incoherent and coherent $1\rightarrow0$ transitions. These relaxation rates will be used to calculate the critical current required for desorption, but first it is necessary to determine the inelastic scattering rate.

% Source: text/sections/inelastic.tex
\section{Inelastic tunnelling and electronic resonances}
\label{main:sec:EP}

Heating of the C--H bond occurs through inelastic scattering of tunnelling carriers. Recall that this is quantified through the inelastic tunnelling current, $I^\text{in}_{n,m}$, which must be determined for each transition between vibrational eigenstates. The aim of this section is to adapt existing perturbative techniques for calculating $I^\text{in}_{n,m}$ such that they are compatible with strongly anharmonic systems. After derivation, it will be applied to C--H bonds on the diamond surface in preparation for explicit calculation of the desorption rate.

\subsection{Anharmonic perturbation theory}

\begin{figure*}[t]
    \centering
    \begin{subfigure}[t]{0.42\textwidth}
        \includegraphics[width=\linewidth]{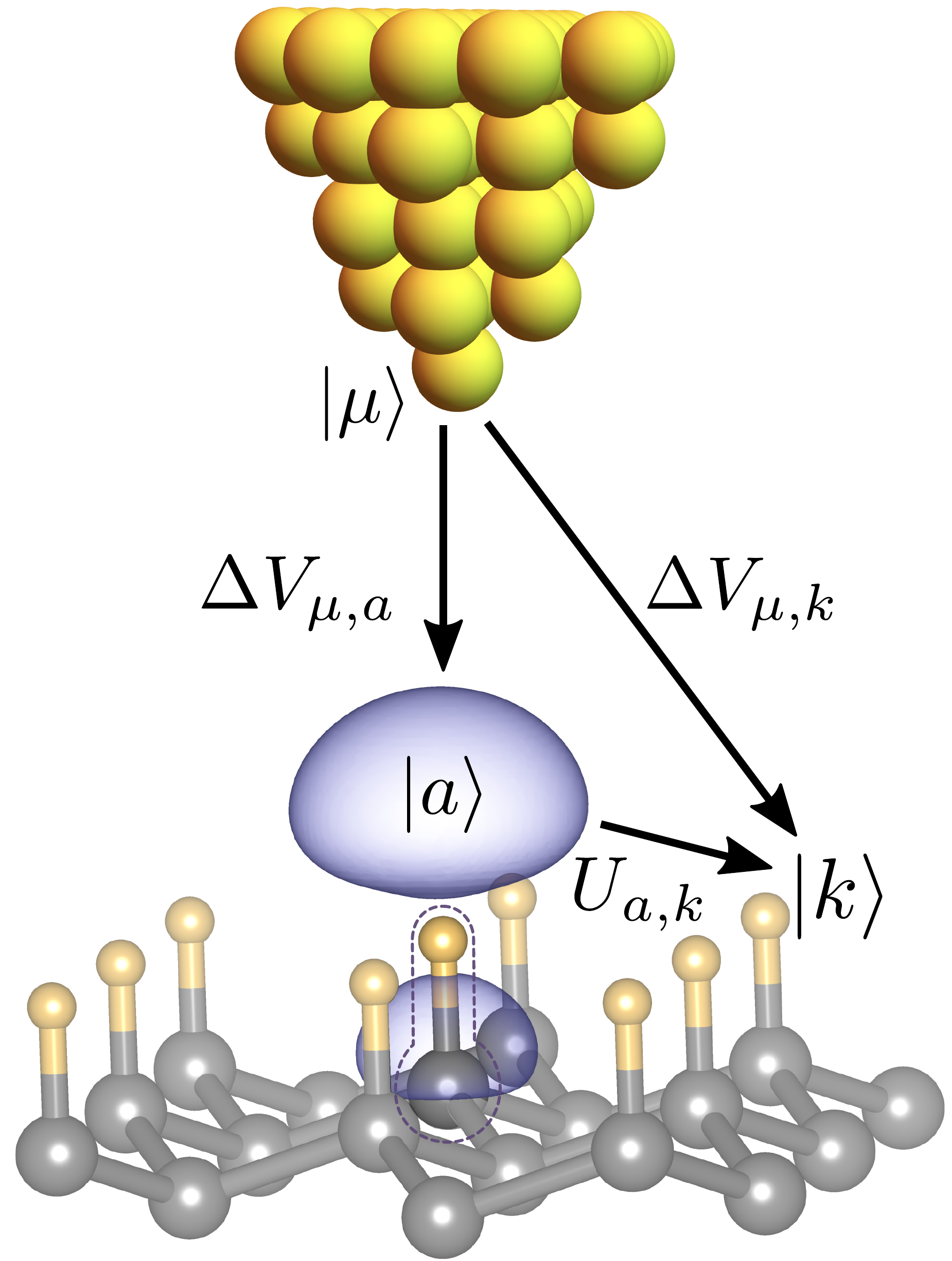}
        \caption{}
    \end{subfigure}\hfill
    \begin{subfigure}[t]{0.42\textwidth}
        \includegraphics[width=\linewidth]{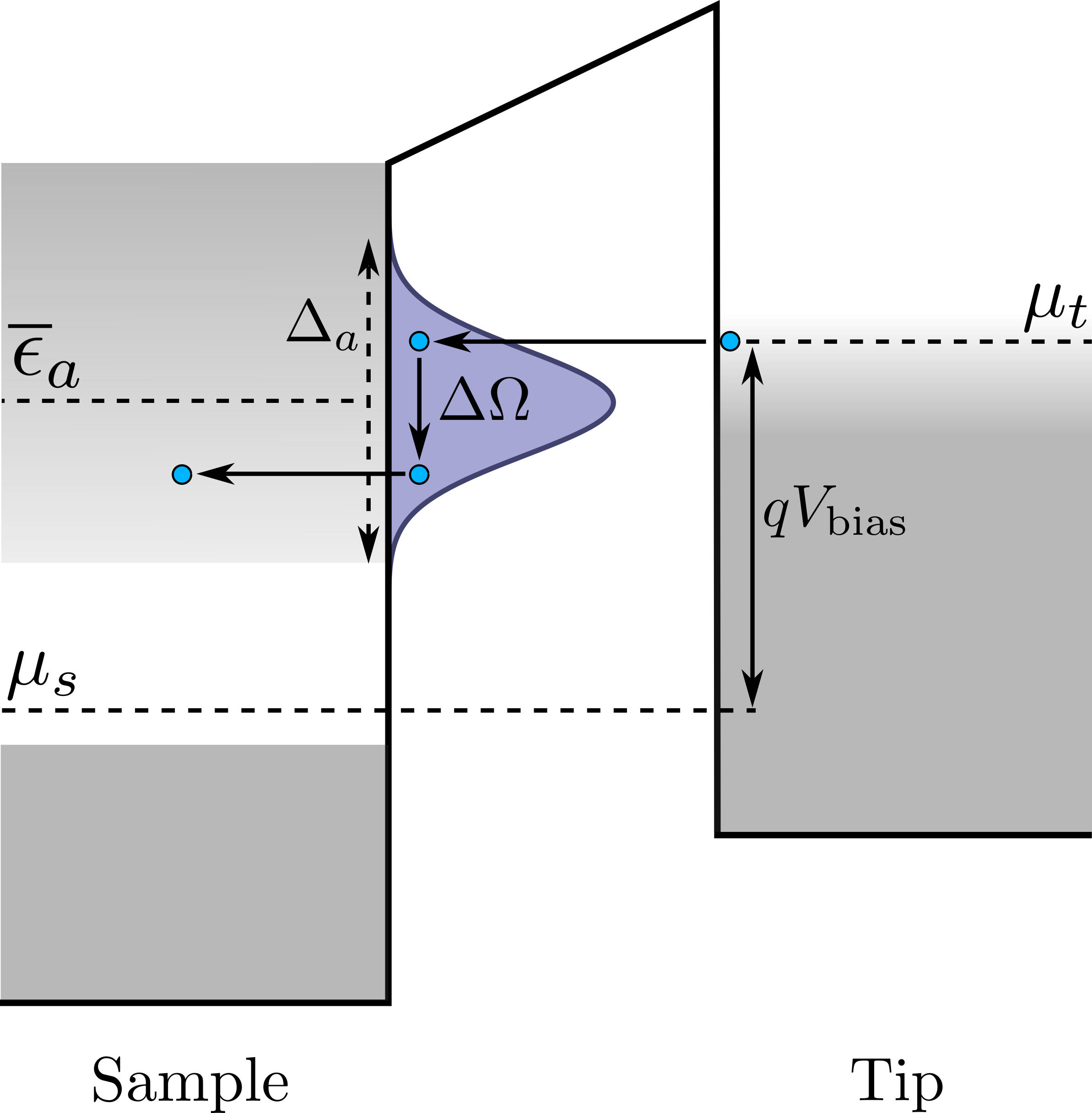}
        \caption{}
    \end{subfigure}
\caption{Schematic diagrams for inelastic electron tunnelling via a C--H bond on the $\text{H--C(111):}1\times1$ surface. (a) Carriers may tunnel directly from the tip states $|\mu\rangle$ to sample states $|k\rangle$, or alternatively via an electronic resonance associated with an excited state of the C--H bond, $|a\rangle$. Depicted in purple is the charge density for the excited state $|a\rangle$, an unoccupied orbital of an isolated C--H bond which couples strongly with the C--H stretch mode. Note that it is not an eigenstate for the $\text{H--C(111):}1\times1$ surface, but has simply been superimposed onto the surface geometry. (b) Energy band diagram depicting the situation in (a). Electronic interactions with the surface result in broadening of $|a\rangle$ to form a mid-band electron resonance (purple Gaussian). Inelastic scattering occurs when the electron (blue dot) tunnels via the resonance. This process results in absorption or emission of a phonon by the C--H bond. For the electron resonance depicted here, the resonance energy is centred around $\overline{\epsilon}_a$ and resides in the conduction band, whereas hole resonances reside in the valence band. Note that surface bonds typically possess a broad resonance width $\Delta_a$, resulting in femtosecond-scale lifetimes.}\label{main:fig:IETdiag}
\end{figure*}

The first quantitative description of inelastic tunnelling was provided by Persson and Baratoff using second-order perturbation theory\cite{main:Persson1987}. This was later formalised using scattering theory by Stokbro~\textit{et al.}, including additional compatibility with existing methods for \textit{ab initio} simulation\cite{main:StokbroLUMO,main:StokbroHOMO}. The physical picture underlying these perturbative treatments is depicted in Figure~\ref{main:fig:IETdiag}. Carriers tunnelling between tip and sample may transit via the target C--H bond through temporary occupation of an electronic resonance. This resonance is associated with the excited state of the bond, $|a\rangle$, and is classified as either positively or negatively charged depending on whether the carrier is a hole or electron. Due to differences between the excited and ground-state PES (recall Figure~\ref{main:fig:DIMET}), occupation of the resonance can couple vibrational eigenstates through emission or absorption of a phonon. To summarise, carriers tunnelling via the resonance scatter inelastically with the C--H bond.

Existing perturbative treatments have only considered linear electron-phonon coupling of harmonic eigenstates. This is inadequate for modelling the strong anharmonicity of the C--H bond. These deficiencies can be overcome by either adapting the perturbative theory or using a full \textit{ab initio} treatment via the Boltzmann transport equation\cite{main:Protik2022}. While the latter constitutes the modern state-of-the-art, implementation is computationally intractable for anything but small bulk systems. Consequently, we derive a perturbative theory which considers electron-phonon coupling of anharmonic eigenstates. Only the critical details are included here, with the full derivation provided in \hyperref[supp:sec:supp-anharmonic-theory]{Section~S5} of the SI. Note that throughout the subscript $a$ will be used to refer to the C--H bond, but the derivation is compatible with desorption of any adsorbate.

The effective system Hamiltonian is decomposed as 
\begin{equation}\label{main:effHam}
\hat{H}_\text{eff} = \hat{H}_{s+a} + \hat{H}_t  + \Delta \hat{V} + \hat{H}_\text{ph} + \hat{H}_{e-\text{ph}},
\end{equation}
where $\hat{H}_{s+a}$ describes the combined surface and target C--H bond, $\hat{H}_{t}$ the tip, $\Delta\hat{V}$ the tunneling Hamiltonian, $\hat{H}_\text{ph}$ the vibrational structure of the C--H bond, and $\hat{H}_{e-\text{ph}}$ the electron-phonon coupling. The first three terms describe conventional elastic tunneling with $\Delta\hat{V}$ as a perturbation. By adding the final two terms, the effective Hamiltonian~\eqref{main:effHam} describes inelastic scattering with $\hat{H}_{e-\text{ph}}$ as a perturbation. The challenge in applying Fermi's golden rule lies in constructing physically meaningful vibrational and excited states for the target C--H bond undergoing dissociation.

Assume the vibrational structure can be constrained to the stretching mode characterising C--H desorption and parameterised through $Q$. An effective vibrational Hamiltonian can then be constructed through the crude adiabatic approximation. In the electronic ground state, $|g\rangle$, this contributes an energy
\begin{equation}\label{main:Hph}
\hat{H}_\text{ph} = \hat{T}_a + V_g(Q)|g\rangle \langle g |,
\end{equation}
for $\hat{T}_a$ the kinetic energy of the bond and $V_g$ the ground-state PES. The eigenstates of~\eqref{main:Hph} are simply the solutions to the nuclear Schr\"odinger equation~\eqref{main:NSE} identified in Figure~\ref{main:fig:PES}. Consider also an electronic state, $|e\rangle$, which characterises ionisation of the bond through an electron or a hole. This excited state has a PES denoted by $V_e(Q)$ which must be referenced relative to the ground-state PES. It would contribute an electron-phonon coupling term to the effective Hamiltonian, given by
\begin{equation}\label{main:e-ph}
\hat{H}_{e-\text{ph}} = [V_e(Q) - V_g(Q)] |e \rangle \langle e|.
\end{equation}
In practice, identifying $|e\rangle$ and $V_e$ is extremely difficult. Each surface unit couples electronically with its neighbours to produce de-localised wavefunctions and hence there is no eigenstate $|e\rangle$ corresponding to a target C--H bond. Accepting this, the remedy is to construct an $|e\rangle$ which represents an excited state localised at the bond, but is not necessarily an eigenstate.

An essential feature of this representation is that it couples to the vibrational mode responsible for desorption in a meaningful way. Namely, the electronic energy varies significantly with $Q$. A pragmatic solution is to approximate $|e\rangle$ using eigenstates of an isolated C--H bond, $|a\rangle$, which is completely disconnected from the rest of the electronic system. As an example, consider the charge density superimposed onto the $\text{H--C(111):}1\times1$ surface in Figure~\ref{main:fig:IETdiag}. As will be shown later, this is the unoccupied molecular orbital of the isolated C--H bond which couples with the stretch mode. Interactions with the surrounding surface cause $|a\rangle$ to broaden and form an electronic resonance. The properties of this resonance can then be modelled using first-principles calculations and used to approximate the electron-phonon coupling term in equation~\eqref{main:e-ph}.

A formal description of resonance properties can be derived using Anderson's model of localised states in a continuum\cite{main:Mahan2000}. This shows that all values relevant to electron-phonon coupling can be obtained by projecting the density of surface states onto the eigenstates of the isolated C--H bond. Namely, for surface eigenstates $|\nu\rangle$ with energy $\epsilon_\nu$, the projected density of states is  
\begin{equation}\label{main:PDOSa}
\rho_a(\epsilon,Q) = \sum_\nu|\langle \nu(Q)|a\rangle |^2\delta(\epsilon_\nu(Q) - \epsilon),
\end{equation}
where we note that the distribution varies explicitly along the reaction coordinate $Q$. Expression~\ref{main:PDOSa} can be determined numerically using two separate first-principles simulations. One for the isolated bond and the other for the surface including the target bond. This calculation is performed in the following subsection, and for a given $Q$ yields a characteristic energy distribution located in either the valence or conduction bands. The first moment of this distribution corresponds to the \textit{resonance energy}. This is the re-normalised energy for the target C--H bond and is denoted as $\overline{\epsilon}_a$. Its variation as a function of $Q$ describes how strongly the resonance couples with the vibrational stretch mode. We may therefore approximate the electron-phonon coupling Hamiltonian as
\begin{equation}
    \hat{H}_{e-\text{ph}} \approx \overline{\epsilon}_a(Q) |a\rangle \langle a|. \label{main:finalHEPC}
\end{equation} 
Moreover, the square root of the second moment of $\rho_a$ corresponds to the \textit{resonance width} and is denoted as $\Delta_a$. It characterises the resonance lifetime and is critical for calculating the inelastic scattering rate. As an example, consider the electron resonance depicted through a Gaussian in Figure~\ref{main:fig:IETdiag}. The expectation value of the energy (i.e. the mean) represents $\overline{\epsilon}_a$ whereas its standard deviation represents $\Delta_a$.

As derived in \hyperref[supp:sec:supp-anharmonic-theory]{Section~S5} of the SI, the inelastic scattering rate between vibrational eigenstates $m$ and $n$ can be calculated to second order using Fermi's golden rule. For tunnelling via the resonance state, the ratio of inelastic to elastic current is
\begin{equation}\label{main:ratiol}
\frac{I^\text{in}_{m\rightarrow n}}{I} \approx |\langle n | \overline{\epsilon}_{a}(Q)|m \rangle |^2\frac{\pi \overline{\rho}_a}{\Delta_a}, 
\end{equation}
where $\overline{\rho}_a$ is the C--H bond PDOS averaged near the resonance energy. Equation~\eqref{main:ratiol} is extremely valuable for simulation purposes. Once the unknown parameters are determined using \textit{ab initio} techniques or other means, it can be directly substituted into the rate model~\eqref{main:matMEf} to calculate the desorption rate as a function of elastic tunnelling current. This is a practical necessity, as the elastic current, not the inelastic current, is the controlled variable during STM operation.

\subsection{Electronic resonances on the diamond surface}

We use DFT to characterise the electronic resonances of C--H bonds on the diamond surface. The aim is to determine $\overline{\epsilon}_a$, $\Delta_a$, and $\overline{\rho}_a$ required for simulating the inelastic tunnelling current using equation~\eqref{main:ratiol}. This is achieved by calculating PDOS for the relevant C--H bond, $\rho_a(\epsilon,Q)$, using equation~\eqref{main:PDOSa}. The computational methodology is straightforward. A single C--H bond is isolated from the slab supercell and the geometry is fixed. A single electronic optimisation is performed using VASP to obtain a set of molecular orbitals. These are projected against the slab wavefunctions, and the process is repeated as a function of $Q$. Note that only the geometry of the slab is modified whereas the C--H bond geometry remains fixed to that of the relaxed slab. Finally, as the electron-phonon coupling strength depends on the variation of $\overline{\epsilon}_a(Q)$, it suffices to use PBE functionals. The absolute position of $\overline{\epsilon}_a$ can then be determined through comparison to hybrid calculations or the $\Delta$-SCF method.

\begin{figure*}[t]
    \centering
    \begin{subfigure}[t]{0.48\textwidth}
        \includegraphics[width=\linewidth]{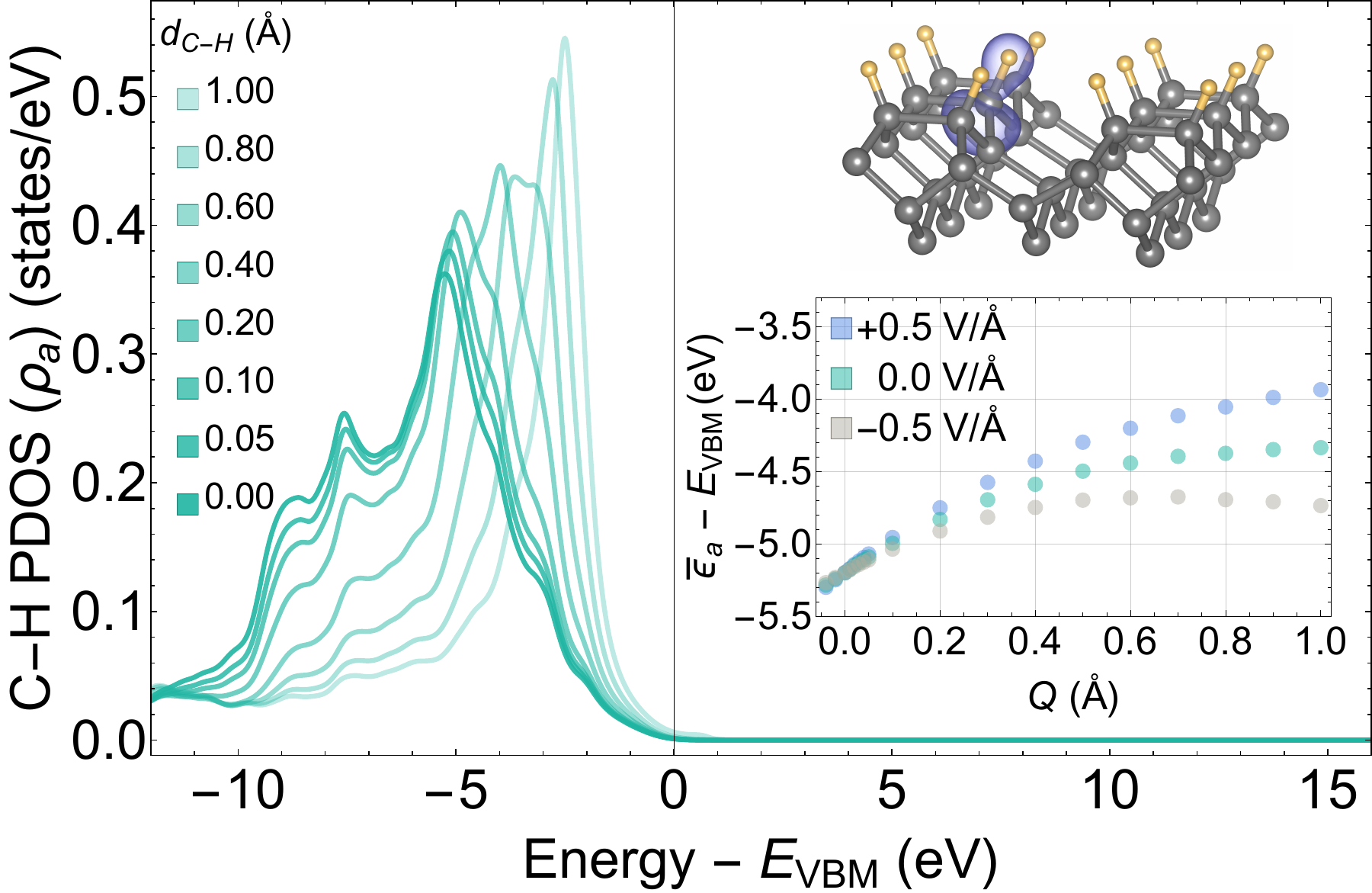}
        \caption{$\text{H--C(100):}2\times1$ -- hole resonance.}\label{main:fig:val100}
    \end{subfigure}\hfill
    \begin{subfigure}[t]{0.48\textwidth}
        \includegraphics[width=\linewidth]{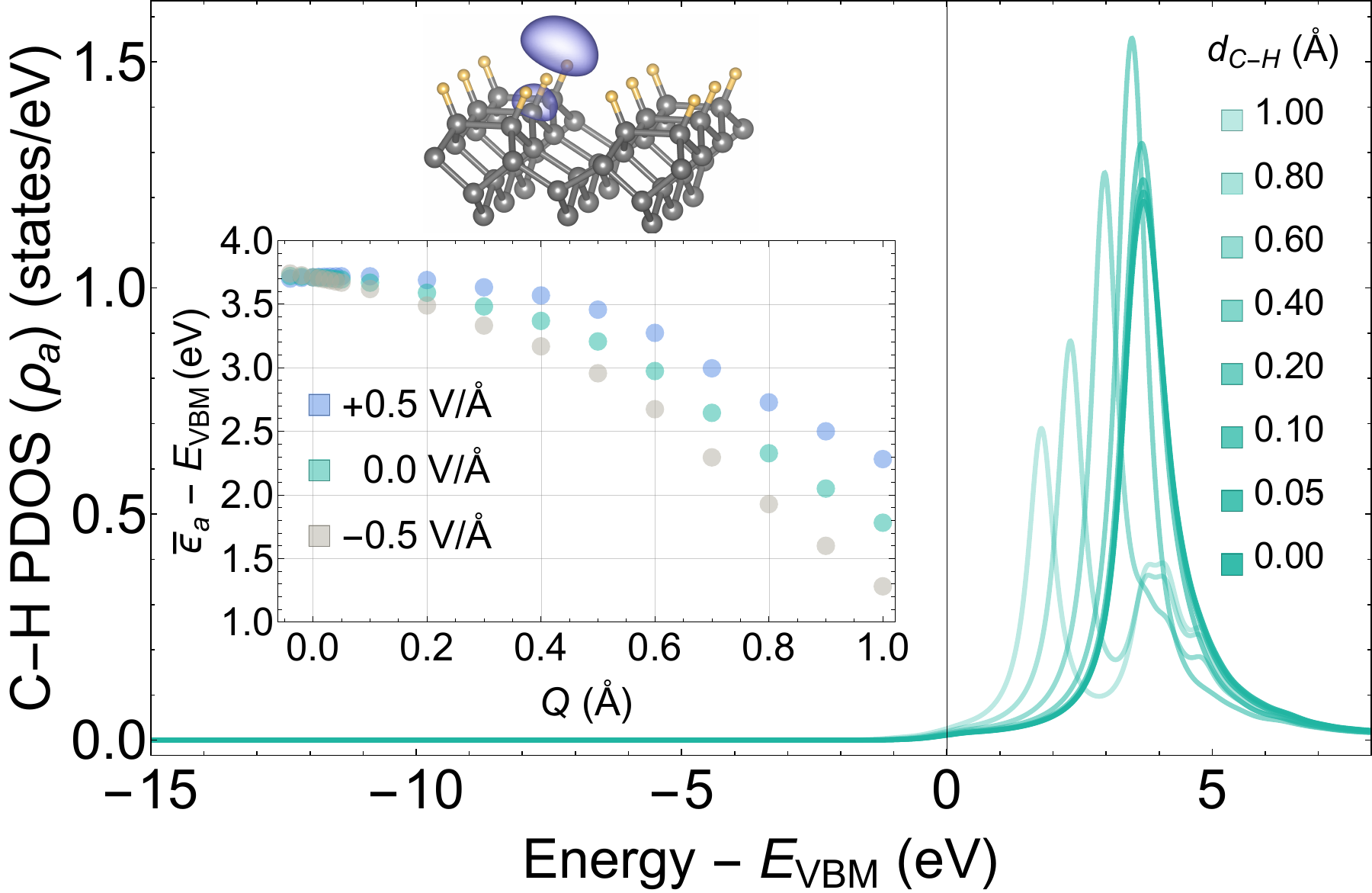}
        \caption{$\text{H--C(100):}2\times1$ -- electron resonance.}\label{main:fig:con100}
    \end{subfigure}

    \begin{subfigure}[t]{0.48\textwidth}
        \includegraphics[width=\linewidth]{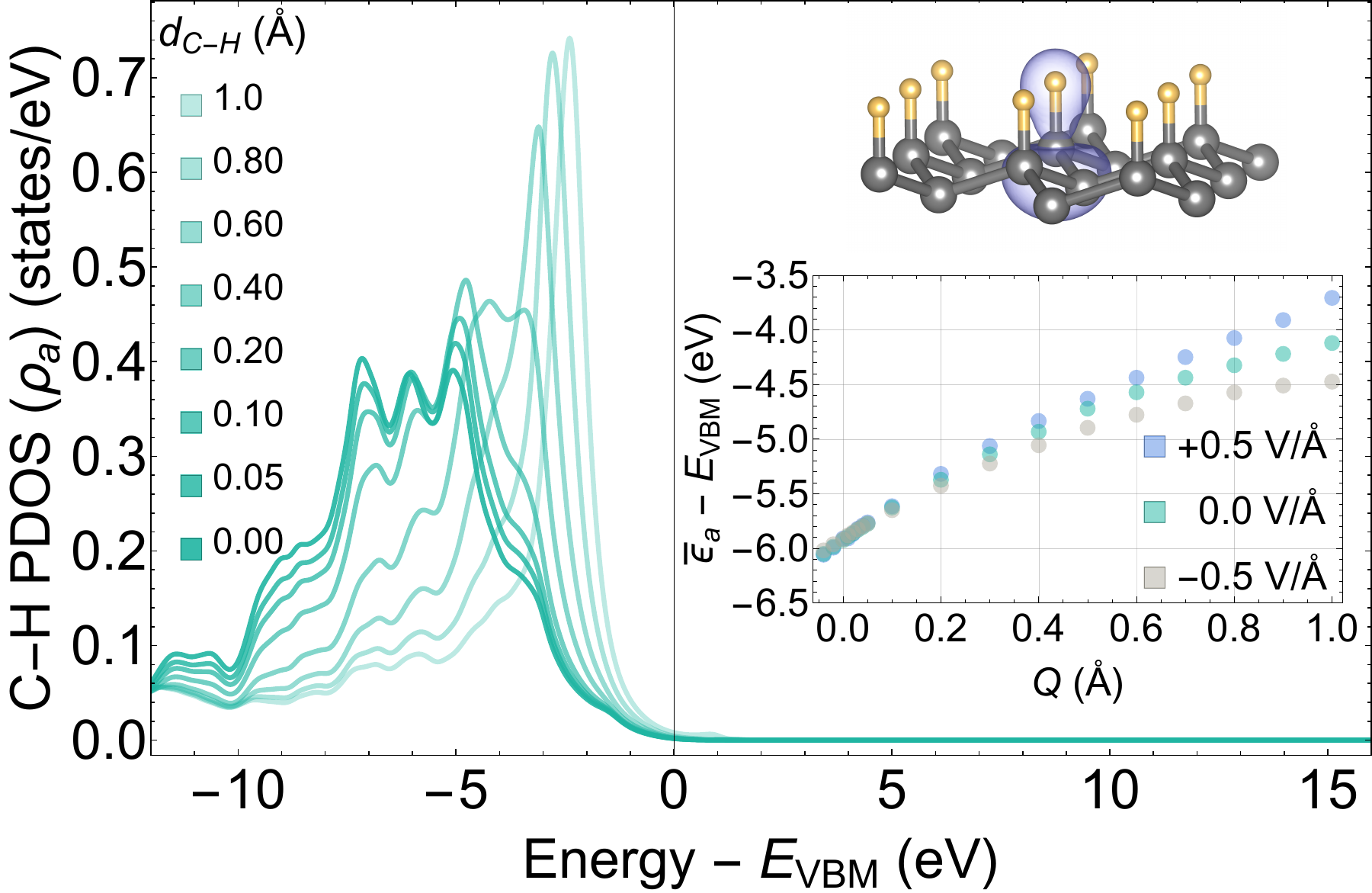}
        \caption{$\text{H--C(111):}1\times1$ -- hole resonance.}\label{main:fig:val111}
    \end{subfigure}\hfill
    \begin{subfigure}[t]{0.48\textwidth}
        \includegraphics[width=\linewidth]{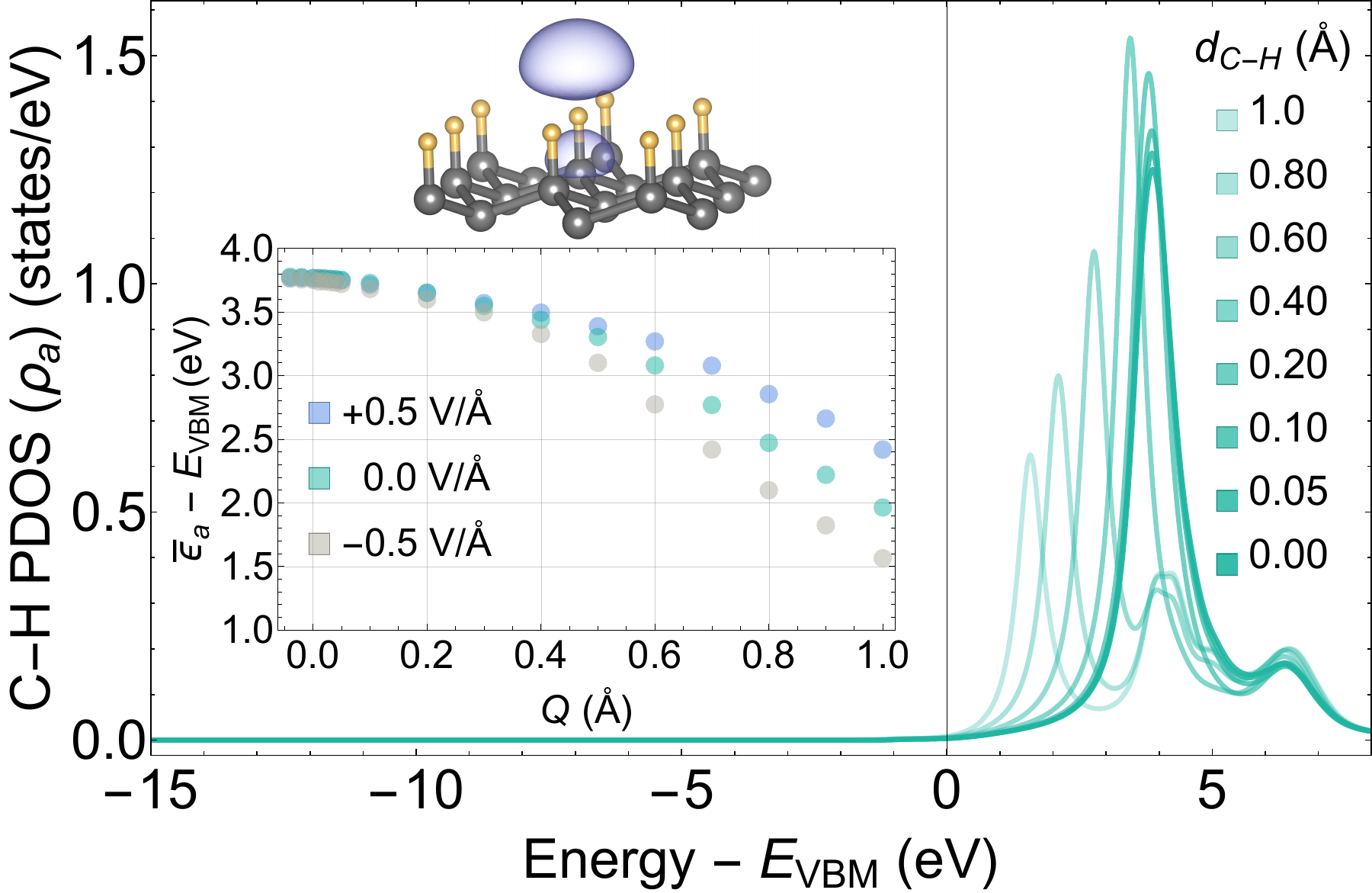}
        \caption{$\text{H--C(111):}1\times1$ -- electron resonance.}\label{main:fig:con111}
    \end{subfigure}
    \caption{Projected density of states for key C--H orbitals on the $\text{H--C(100):}2\times1$ and $\text{H--C(111):}1\times1$ surfaces. For each surface, one occupied and one unoccupied orbital of the C--H bond are observed to couple with the C--H stretch mode. This is indicated by the variation in the PDOS, $\rho_a(\epsilon,Q)$, with reaction coordinate $Q$ as calculated using equation~\eqref{main:PDOSa}. The C--H orbitals broaden to form resonances under interaction with other surface states. They are labelled as the `electron' or `hole' resonance depending on whether they coincide with occupied or unoccupied states respectively. Inset at the top of each figure is the charge density isocontour for the corresponding C--H orbital overlaid on the surface geometry. The lower inset plots $\overline{\epsilon}_a(Q)$, the expectation value of the resonance energy (i.e. the first moment of the distribution) for different electric fields.}\label{main:fig:resonances}
\end{figure*}

This methodology was performed for a target C--H bond on the $\text{H--C(100):}2\times1$ and $\text{H--C(111):}1\times1$ surfaces. The C--H orbitals were projected against the slab wavefunctions to construct $\rho_a(\epsilon,Q)$, which revealed well-defined peaks corresponding to electronic resonances. Recall that the orbitals relevant to desorption are those which couple to the C--H stretch mode, indicated by variation of their respective PDOS with $Q$. For both surface orientations we identify one occupied orbital and one unoccupied orbital which satisfy this criterion. The respective PDOS for these key orbitals are presented in Figure~\ref{main:fig:resonances}, where the upper inset depicts the corresponding charge densities, $|\langle \vec{\mathbf{r}} | a\rangle|^2$, overlaid on top of the surface geometry. The lower inset depicts the resonance energy ($\overline{\epsilon}_a$) as a function of $Q$, calculated as the first moment of $\rho_a(\epsilon)$. Furthermore, these calculations have been repeated for positive and negative electric fields.

Figures~\ref{main:fig:val100} and~\ref{main:fig:val111} depict the hole resonances for the (100) and (111) surfaces. At zero displacement, these are centred at $\overline{\epsilon}_a\approx-5.5$~eV below the VBM, with a peak density of $\overline{\rho}_a\approx 0.4$~eV${}^{-1}$ and resonance width of $\Delta_a \approx 4$~eV. Comparing the C--H PDOS with the surface bandstructure and DOS depicted in Figures~\ref{main:fig:comp-HC100-bands} and~S3a, it is clear that the hole resonances are associated with the surface C--H bonding states identified in Section~\ref{main:sec:CM}. This comparison is further consolidated by the similarity between the charge densities for the C--H orbitals and the surface states, the latter of which are depicted in Figures~\ref{main:fig:comp-HC100-bonding} and~S3b. Similarly, Figures~\ref{main:fig:con100} and~\ref{main:fig:con111} depict the electron resonances for the (100) and (111) surfaces. At zero displacement, these are centred at $\overline{\epsilon}_a\approx3.7$~eV above the VBM, with a peak density of $\overline{\rho}_a\approx 1.3$~eV${}^{-1}$ and resonance width of $\Delta_a \approx 2$~eV. Comparison to the surface band structure and charge densities reveals that the electron resonances are associated with C--H anti-bonding/image states. Recall that these charge densities are depicted in Figures~\ref{main:fig:comp-HC100-antibonding} for (100) and S3c for (111).

Hydrogen desorption on the diamond surface is therefore facilitated by inelastic tunnelling into either the C--H bonding or anti-bonding orbitals. This has significant practical implications due to band bending. Diamond UHV-STM is typically realised through $p$-type boron doping. Although the hole resonance is positioned approximately 5 eV below the VBM, substantially larger applied biases would be required to achieve resonance between the tip Fermi level and these states. This is due to the poor screening response of ionised acceptors which causes band bending at negative sample biases. Attaining the required voltage drop is impractical even at large B concentrations, and therefore the most pragmatic option for H desorption is inelastic tunnelling via the electron resonance. In contrast, recent theoretical and experimental results demonstrate excellent screening due to hole accumulation at boron-doped surfaces under positive sample biases and relatively low B concentrations ($N_A \gtrsim 10^{17}$~cm${}^{-3}$)~\cite{main:Oberg2026DanglingBond}. As the anti-bonding/image state is positioned in the middle of the band gap, the onset of inelastic tunnelling with applied bias should be sharp. Hence, we expect that the electron resonance is more suitable for performing H desorption.

The variation of $\overline{\epsilon}_a$ with $Q$ determines the electron-phonon coupling strength between vibrational eigenstates as per equation~\eqref{main:finalHEPC}. The insets of Figure~\ref{main:fig:resonances} indicate the presence of two different regimes applicable to both surfaces. For the hole resonances, $\overline{\epsilon}_a$ varies more strongly at smaller displacements ($Q \lesssim 0.1$~\AA) than at larger displacements ($Q \gtrsim 0.1$~\AA). Taking the (111) surface as an example, linear fitting to these two regimes yields coupling strengths of $\epsilon_a'(Q < 0.1~\text{\AA})=2.98$~eV/\AA \ and $\epsilon_a'(Q > 0.1~\text{\AA})=1.12$~eV/\AA. This relationship is reversed for the electron resonance, with weaker coupling at smaller displacements ($\epsilon_a'(Q < 0.1~\text{\AA})=-0.33$~eV/\AA) than at larger displacements ($\epsilon_a'(Q > 0.1~\text{\AA})=-2.78$~eV/\AA). Regardless, the full functional form for $\overline{\epsilon}_a$ is used in calculation of the scattering matrix elements.

Also investigated was the effect of a constant electric field in the out-of-plane direction, $E_z \hat{z}$. The resonance state is charged, and hence theoretically one should expect the resonance energy to shift by an additional term $q E_z Q$. This expectation was verified through explicit introduction of an electric field into the DFT simulations. When targeting the electron resonance using a positive bias, the effect of the electric field is undesirable. The downwards shift in resonance energy due to bond extension is counteracted by the electric field, and hence the coupling strength is reduced. In contrast, the electric field is beneficial when targeting the hole resonance using a negative bias. The resonance energy is shifted upwards by both bond extension and the electric field, and hence the coupling strength is increased. In summary, DFT simulations have quantified the resonance energy with $Q$. This fully defines the electron-phonon coupling term in the effective Hamiltonian~\eqref{main:finalHEPC}.

The vibrational matrix elements can now be explicitly calculated using the resonance energy. This was performed numerically, by interpolating $\overline{\epsilon}_a(Q)$ and integrating $\langle n | \overline{\epsilon}_{a}|m \rangle$ for all transitions $m\rightarrow n$. For both surfaces and types of resonance, the condition $|\langle n | \overline{\epsilon}_{a}|m \rangle|<|\Delta \Omega_{n,m}|$ was well-satisfied for distinct $m,n\leq 12$. Hence the use of perturbation theory for these transitions is appropriate. For $m,n > 12$, $|\langle n | \overline{\epsilon}_{a}|m \rangle|\approx|\Delta \Omega_{n,m}|$ indicating that a higher-order perturbation theory is necessary. However, these high energy vibrational states are likely poorly represented using the simplified ground-state PES and the effective-mode framework. Consequently, it is doubtful whether higher-order interactions would yield a substantial increase in accuracy. Accepting these limitations, recall that the errors are partially subsumed by the strong scaling of desorption with tunnelling current. Hence, even moderate uncertainties in the coupling strength will not drastically alter the critical current required for desorption.

The broad resonance widths permit scattering between vibrational states separated by multiple energy levels. All transitions $m\rightarrow n$ which satisfy $|\Delta \Omega_{n,m}|<~\Delta_a$ may contribute to the inelastic scattering rate. For the hole and electron resonances on both diamond surfaces, $\Delta_a>2$~eV is large, indicating that the target C--H bond interacts strongly with the electronic states of the surface (this corresponds to a sub-fs resonance lifetime, and hence the charge carrier spends a negligible amount of time occupying the C--H bond compared to the mean interval between tunnelling events, approximately $10^5$~fs). This enables transitions between multiple vibrational levels and therefore drastically enhances the rate of desorption. For reference, the left-hand side of \hyperref[supp:fig:updown]{Figure~S7} in \hyperref[supp:sec:vibRel]{Section~S4.2} of the SI depicts all possible transitions accessible via the electron resonance on $\text{H--C(111):}1\times1$. In contrast, most relaxation mechanisms only permit transitions between adjacent vibrational modes. Hence, there are more accessible transitions for resonance scattering than vibrational relaxation. The former enables climbing multiple `rungs' of the vibrational ladder at once, whereas the latter is largely restricted to descending the `rungs' one-by-one. This asymmetry in heating and cooling mechanisms greatly enhances the desorption rate, which will now be calculated explicitly in the following section.

% Source: text/sections/critical_current.tex
\section{Desorption rate and the critical elastic current}
\label{main:sec:CC}

The preceding sections have characterised the vibrational and electronic properties of C--H bonds on the diamond surface. This has culminated in a set of vibrational eigenstates along with corresponding transition rates due to vibrational relaxation and inelastic scattering. These can now be incorporated into the rate equation~\eqref{main:matMEf} and solved to determine the desorption rate. The results will be expressed as a function of two key parameters: the elastic current tunnelling into the resonance ($I$), and a universal relaxation rate ($\gamma$). An important caveat is that the elastic current $I$ considered in this section specifically pertains to tunnelling via the resonance states for a target C--H bond. This is not necessarily the total tunnelling current through all surface states generally. However, due to the exponential decay in tunneling current with distance, the dominant contribution should be from resonance states positioned directly beneath the tip apex. Consequently, the elastic current $I$ referred to below provides a good representation of the total tunnelling current.

\begin{figure*}[t]
    \centering
    \includegraphics[width=1\textwidth]{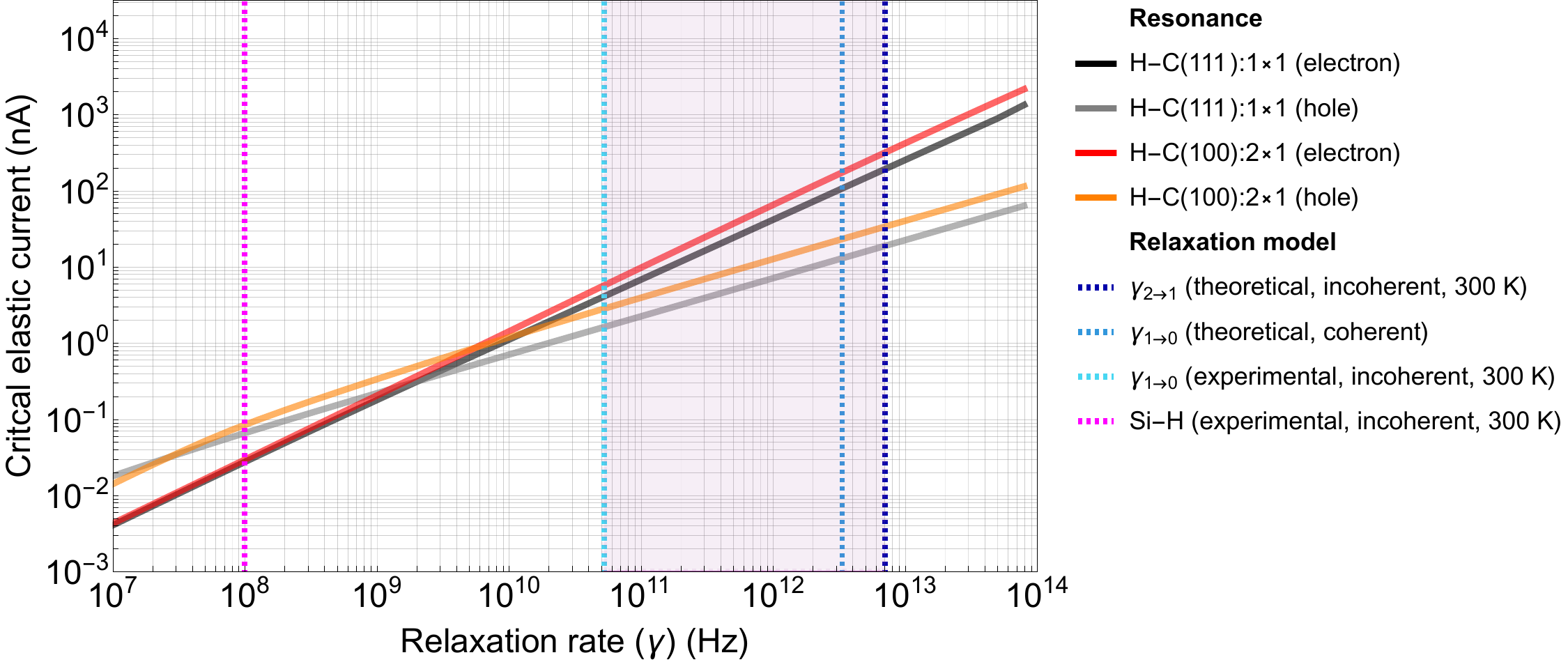}
    \caption{Critical elastic current required to obtain a H desorption rate of 1~Hz as a function of relaxation rate. The dashed lines indicate several key relaxation rates relevant to diamond. The shaded region indicates the range of plausible values discussed in \hyperref[supp:sec:vibRel]{Section~S4.2} and depicted in \hyperref[supp:fig:updown]{Figure~S7} of the SI. The incoherent relaxation rate for H-terminated Si is also included for comparison. The critical current varies considerably depending on the relaxation rate, spanning from 5~nA for $\gamma = 0.05$~THz to 200~nA for $\gamma=7$~THz.
    }
    \label{main:fig:criticalcurrent}
\end{figure*}

 The desorption rate was calculated as a function of $I$ and $\gamma$ using equation~\eqref{main:desSS2}. For each $\gamma$ there exists a sharp onset of desorption beyond a critical elastic current. We define the critical current as that required to achieve a desorption rate of 1~Hz. This rate serves as a practical operating benchmark for scalable experiments. Below this current, the desorption yield rapidly decreases and HDL becomes infeasible, whereas above this current desorption becomes extremely facile. The onset of desorption is depicted explicitly in Figure~\ref{main:fig:criticalcurrent}, which plots the critical elastic current as a function of $\gamma$. Additionally, several key relaxation rates extracted from the literature review are indicated.

The relationship between critical elastic current and relaxation rate differs depending on the type of resonance. When considering the range of plausible relaxation rates for diamond, desorption is more facile via the hole resonance than the electron resonance. This can be attributed to the greater width of the hole resonance and enhanced electron-phonon coupling due to electric field effects. The desorption rate and critical current are comparable between the (100) and (111) surfaces, reflecting the similarity of the vibrational and electronic properties of the C--H bonds. Desorption on (111) is slightly preferable, which can be attributed to the lower number of vibrational eigenstates required for desorption.

The feasibility of desorption depends primarily on the magnitude of the critical elastic current. Focusing specifically on the electron resonances, the expected critical current varies from 5~nA for $\gamma = 0.05$~THz to 200~nA for $\gamma=7$~THz. Recall that these two values define the range of plausible relaxation rates on H-terminated diamond determined in \hyperref[supp:sec:vibRel]{Section~S4.2} of the SI. For clarity, this range is represented by the shaded region in Figure~\ref{main:fig:criticalcurrent}. While tunnelling currents on the order of 5~nA are fairly large, they are nonetheless routinely achieved during STM imaging on diamond\cite{main:Stallcup1995,main:Bobrov2003}. In contrast, tunnelling currents on the order of 200~nA are much too large for routine imaging. This is largely due to practical constraints. At such high currents the tip is very close to the surface, which drastically increases the risk of tip-surface collisions during rastering. This risk is acutely increased on diamond surfaces, which often possess high roughness relative to other materials. Moreover, due to diamond's material hardness, collisions can often shatter the tip requiring a huge time investment to replace in the vacuum chamber.

Regardless, these results bode exceptionally well for the feasibility of nanopatterning diamond surfaces for bottom-up NV fabrication. Admittedly, H desorption on diamond surfaces is certainly less facile than on silicon surfaces. For example, the relaxation rate for H--Si(100):$2\times1$\cite{main:StokbroLUMO} is known to be exceptionally low at $\gamma\approx10^{8}$~Hz. If this were the case for diamond, Figure~\ref{main:fig:criticalcurrent} indicates that a critical current of 20~pA would be sufficient for desorption. Nonetheless, the critical elastic currents are practically achievable across the estimated range of relaxation rates.

% Source: text/sections/conclusion.tex
\section{Conclusion}
\label{main:sec:conc}

Controlled H desorption is critical to bottom-up fabrication of diamond quantum technologies. The capability for reproducible and high resolution desorption is essential for surface reactivity to molecular adsorbates and positioning of the fabricated NV centres. Prior literature has demonstrated the feasibility of H desorption on diamond but provided little systematic understanding of the underlying physics. Consequently, this work has developed the first comprehensive model for diamond H desorption on the (100) and (111) surfaces through a synthesis of new and existing models.

The key findings of this work were the sample bias and tunnelling current required for achieving desorption. Desorption is enabled by inelastic tunnelling into either the electron or hole resonances, positioned approximately $+4$~eV and $-5.5$~eV relative to the bulk VBM. Although the hole resonance provides marginally greater desorption rates, we recommend performing desorption via the electron resonance for two practical reasons. Firstly, the electron resonance is energetically isolated in the band gap and can be targeted using relatively low bias voltages of approximately $5$~V in \textit{p}-type samples. Secondly, desorption via the electron resonance should be reproducible across different samples, as the voltage requirements are less susceptible to variations in doping concentrations. The tunnelling current required to achieve desorption via the electron resonance depends critically on the relaxation rate and could range between 5~nA and 200~nA. While this should reduce at lower temperatures, doing so may have limited effectiveness due to carrier freeze out. Similar results were found for both the (111) and (100) surfaces.

This work therefore concludes with an optimistic outlook. The historical dearth of literature cannot be attributed to any fundamental limitations of H desorption, but is likely a reflection of the difficulties in performing diamond STM more generally. With recent advances in the quality and reproducibility of tip fabrication and surface preparation, these difficulties can now be overcome with increasing reliability. Armed with a theoretical understanding of the desorption process, we propose a comprehensive experimental study into the capabilities of diamond HDL beginning with the recommendations of this work. The incentives for atom-scale lithography of diamond surfaces are immense, much like they were for silicon surfaces thirty years ago. With sustained community effort, the technology can similarly mature to meet the demands of bottom-up fabrication.

\renewcommand{\bibsection}{\section*{References}}

% Bibliography embedded for self-contained arXiv compilation.

% Start the Supplementary Information on a new page in its original one-column format.
\CombinedOneColumn
\renewcommand{\CombinedPart}{supp}
\setcounter{section}{0}
\setcounter{subsection}{0}
\setcounter{subsubsection}{0}
\setcounter{equation}{0}
\setcounter{figure}{0}
\setcounter{table}{0}
\renewcommand{\thesection}{S\arabic{section}}
\renewcommand{\thesubsection}{\thesection.\arabic{subsection}}
\renewcommand{\theequation}{S\arabic{equation}}
\renewcommand{\thefigure}{S\arabic{figure}}
\renewcommand{\thetable}{S\arabic{table}}
\renewcommand{\theHsection}{supp.\arabic{section}}
\renewcommand{\theHsubsection}{supp.\arabic{section}.\arabic{subsection}}
\renewcommand{\theHsubsubsection}{supp.\arabic{section}.\arabic{subsection}.\arabic{subsubsection}}
\renewcommand{\theHequation}{supp.\arabic{equation}}
\renewcommand{\theHfigure}{supp.\arabic{figure}}
\renewcommand{\theHtable}{supp.\arabic{table}}
\CombinedRestartFrontmatter

\title{\Large Supplementary Information:\\
Theory of STM-Induced Hydrogen Desorption from Diamond}
\vspace{1em}

\author{Lachlan Oberg$^{1}$}\email{Corresponding author: l.oberg@qut.edu.au}
\author{Cedric Weber$^2$}
\author{Marcus W. Doherty$^2$}

\affiliation{%
  $^1$ Advanced Sensing and Quantum Systems,
  Queensland University of Technology, Gardens Point Campus, Brisbane, QLD 4000, Australia.%
}
\affiliation{%
  $^2$ Quantum Brilliance Pty Ltd, 60 Mills Road, Acton, ACT 2601, Australia.%
}

\date{\today}

\maketitle

% Source: supplementary/sections/introduction.tex
\section{Introduction}

This supplementary provides technical details which expand on the \hyperref[main:sec:int]{main text}. The outline is as follows. In Section~\ref{supp:sec:supp-slab-model} we present geometries for the slab models used for representing the diamond surfaces in first-principles simulations as well as the electronic structure of the H--C(111):$1\times1$ surface. Section~\ref{supp:sec:supp-electronic} derives the properties of the image state through effective mass theory and compares effective-mass results to density functional theory (DFT) simulations. Section~\ref{supp:sec:supp-vibrational-properties} details our calculations and analysis of the vibrational properties of diamond surfaces. It includes DFT simulations of the surface vibrational states, an analysis of relaxation rates, and the influence of the scanning tunneling microscope (STM) tip on mode confinement. Finally, Section~\ref{supp:sec:supp-anharmonic-theory} performs a full derivation of the anharmonic perturbation theory for the inelastic tunneling rate.

% Source: supplementary/sections/slab_models.tex
\section{Slab model and (111) band structure}
\label{supp:sec:supp-slab-model}

\begin{figure}[]
    \centering
    \begin{subfigure}[b]{0.36\textwidth}
        \centering
        \includegraphics[width=\linewidth]{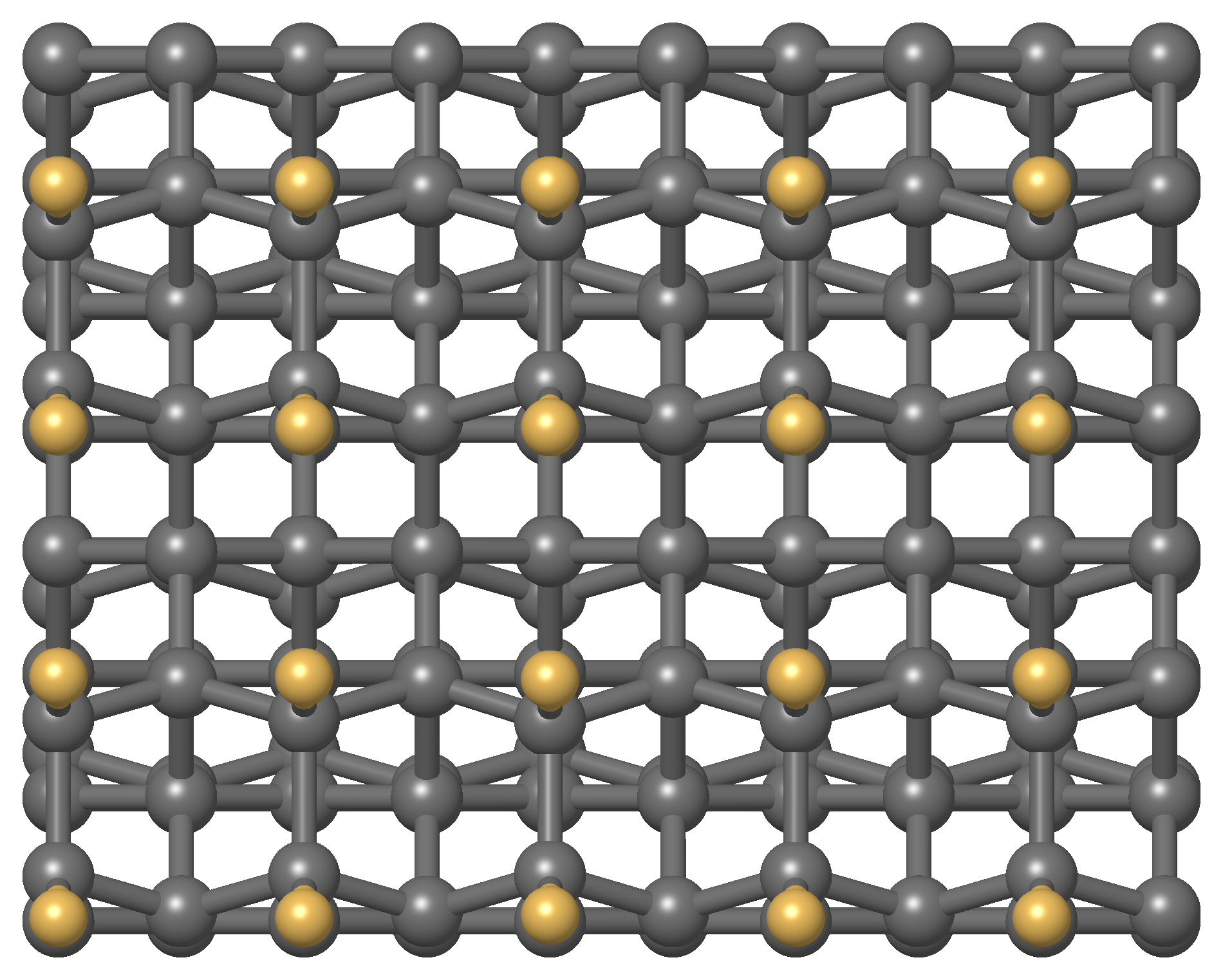}
        \caption{Top view.}
        \label{supp:fig:supp-slab-100-top}
    \end{subfigure}\hfill
    \begin{subfigure}[b]{0.255\textwidth}
        \centering
        \includegraphics[width=\linewidth]{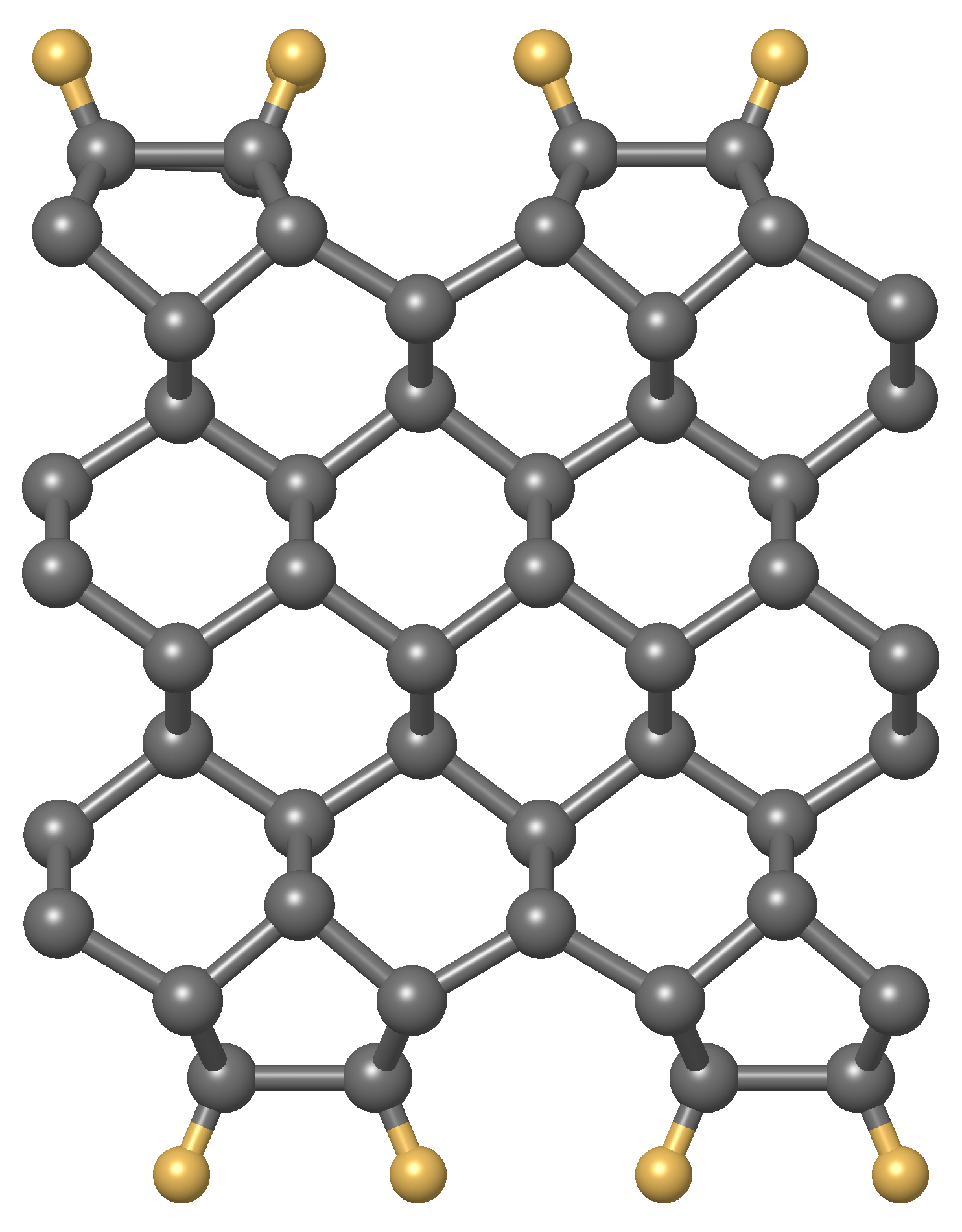}
        \caption{Side view.}
        \label{supp:fig:supp-slab-100-side}
    \end{subfigure}\hfill
    \begin{subfigure}[b]{0.285\textwidth}
        \centering
        \includegraphics[width=\linewidth]{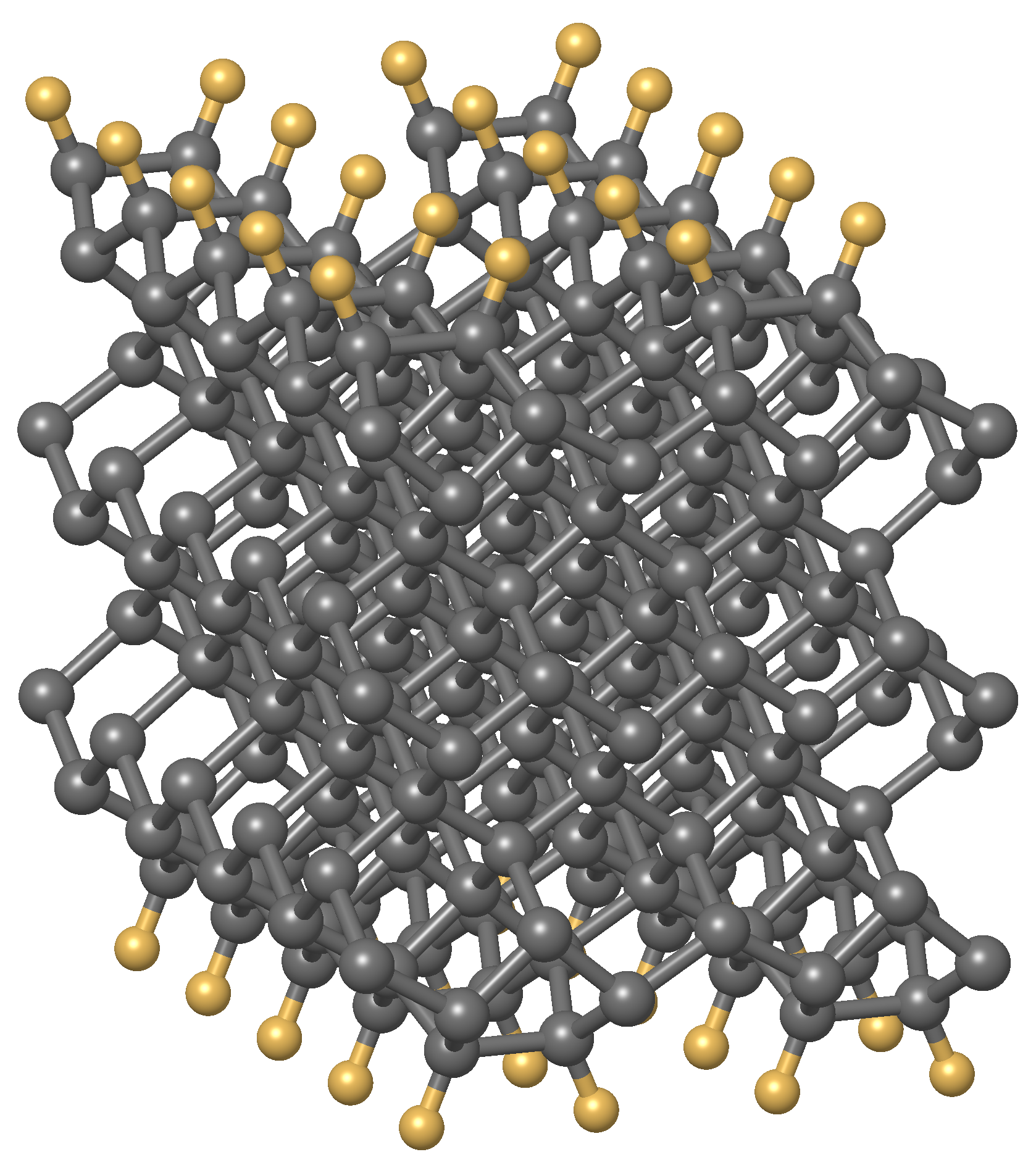}
        \caption{Oblique view.}
        \label{supp:fig:supp-slab-100-oblique}
    \end{subfigure}
    \caption{Hydrogen-terminated diamond (100):$2\times1$ slab containing 240 C atoms and 40 H atoms.}
    \label{supp:fig:supp-slab-100}
\end{figure}

\begin{figure}[]
    \centering
    \begin{subfigure}[b]{0.30\textwidth}
        \centering
        \includegraphics[width=\linewidth]{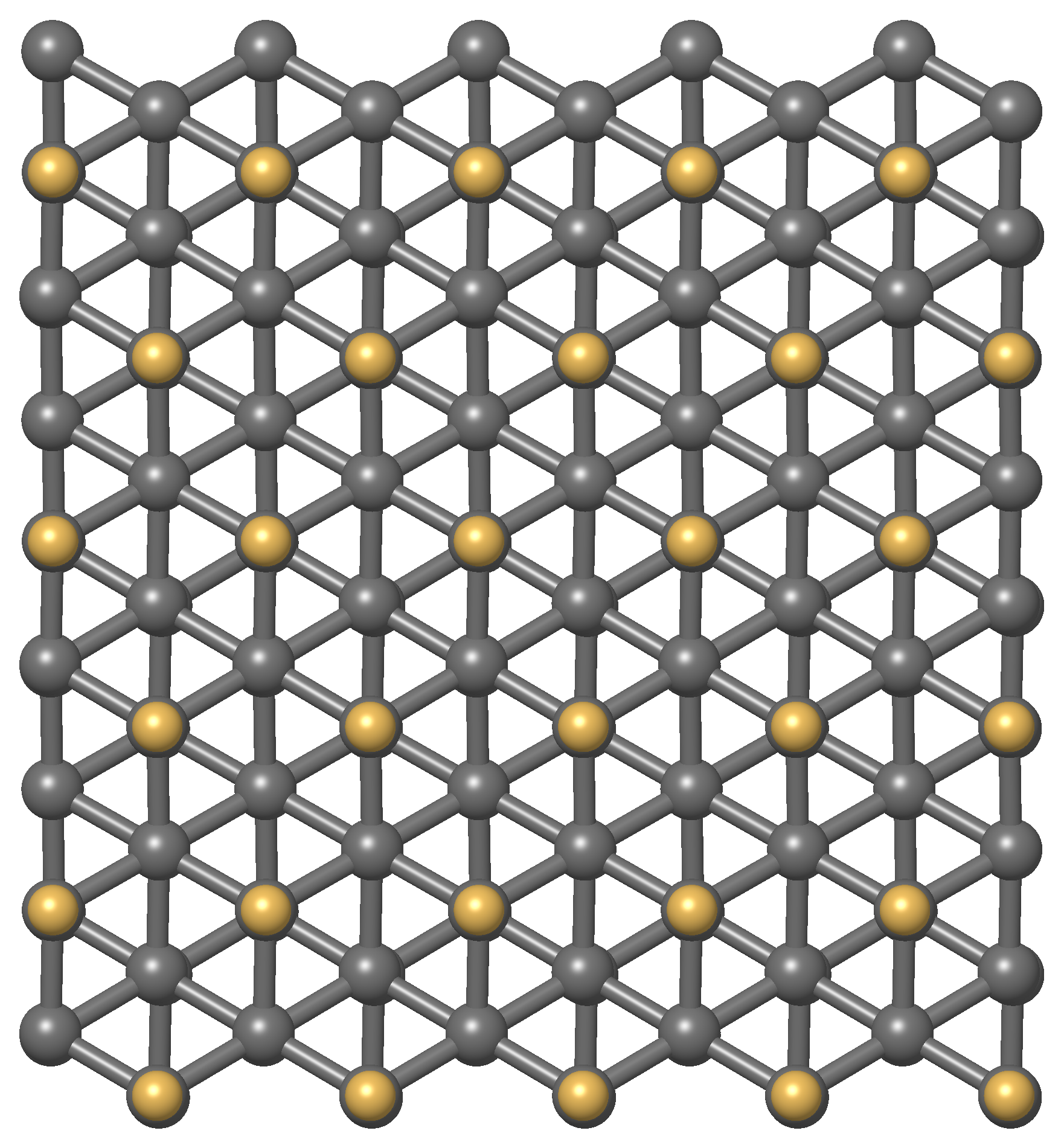}
        \caption{Top view.}
        \label{supp:fig:supp-slab-111-top}
    \end{subfigure}\hfill
    \begin{subfigure}[b]{0.33\textwidth}
        \centering
        \includegraphics[width=\linewidth]{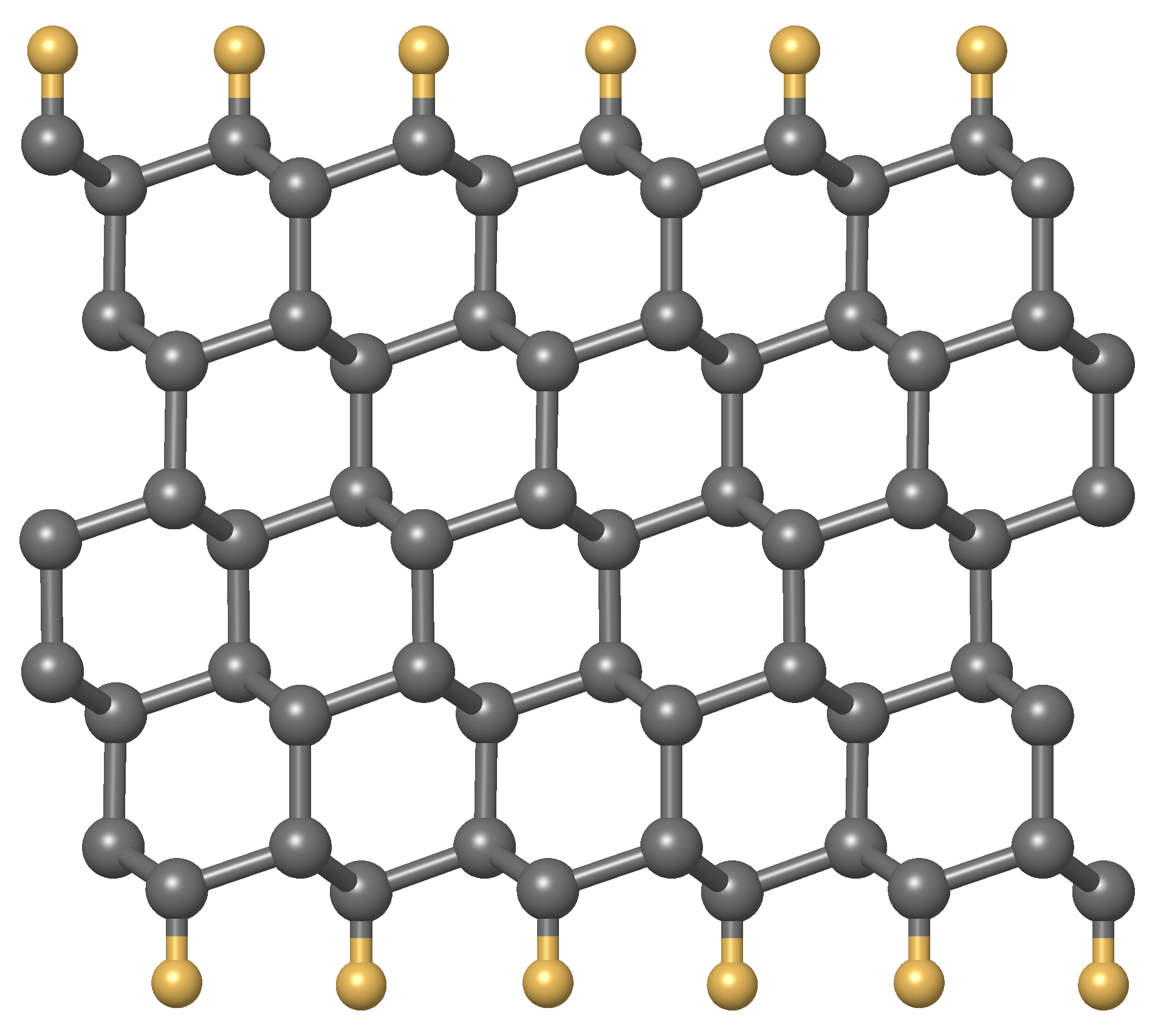}
        \caption{Side view.}
        \label{supp:fig:supp-slab-111-side}
    \end{subfigure}\hfill
    \begin{subfigure}[b]{0.33\textwidth}
        \centering
        \includegraphics[width=\linewidth]{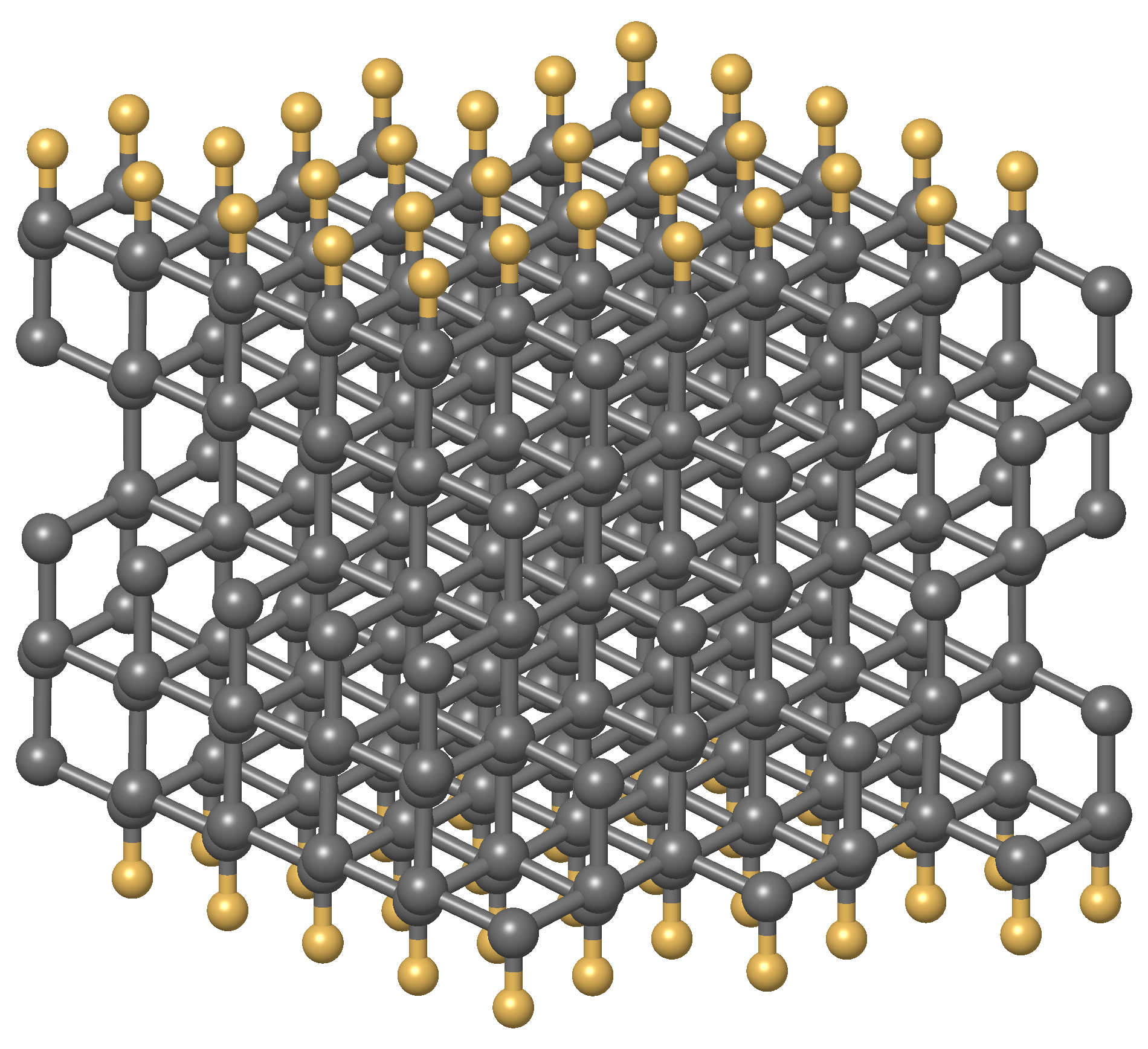}
        \caption{Oblique view.}
        \label{supp:fig:supp-slab-111-oblique}
    \end{subfigure}
    \caption{Hydrogen-terminated diamond (111):$1\times1$ slab containing 300 C atoms and 60 H atoms.}
    \label{supp:fig:supp-slab-111}
\end{figure}

\begin{figure*}[]
    \centering
    \begin{subfigure}[b]{0.88\textwidth}
        \centering
        \includegraphics[width=\linewidth]{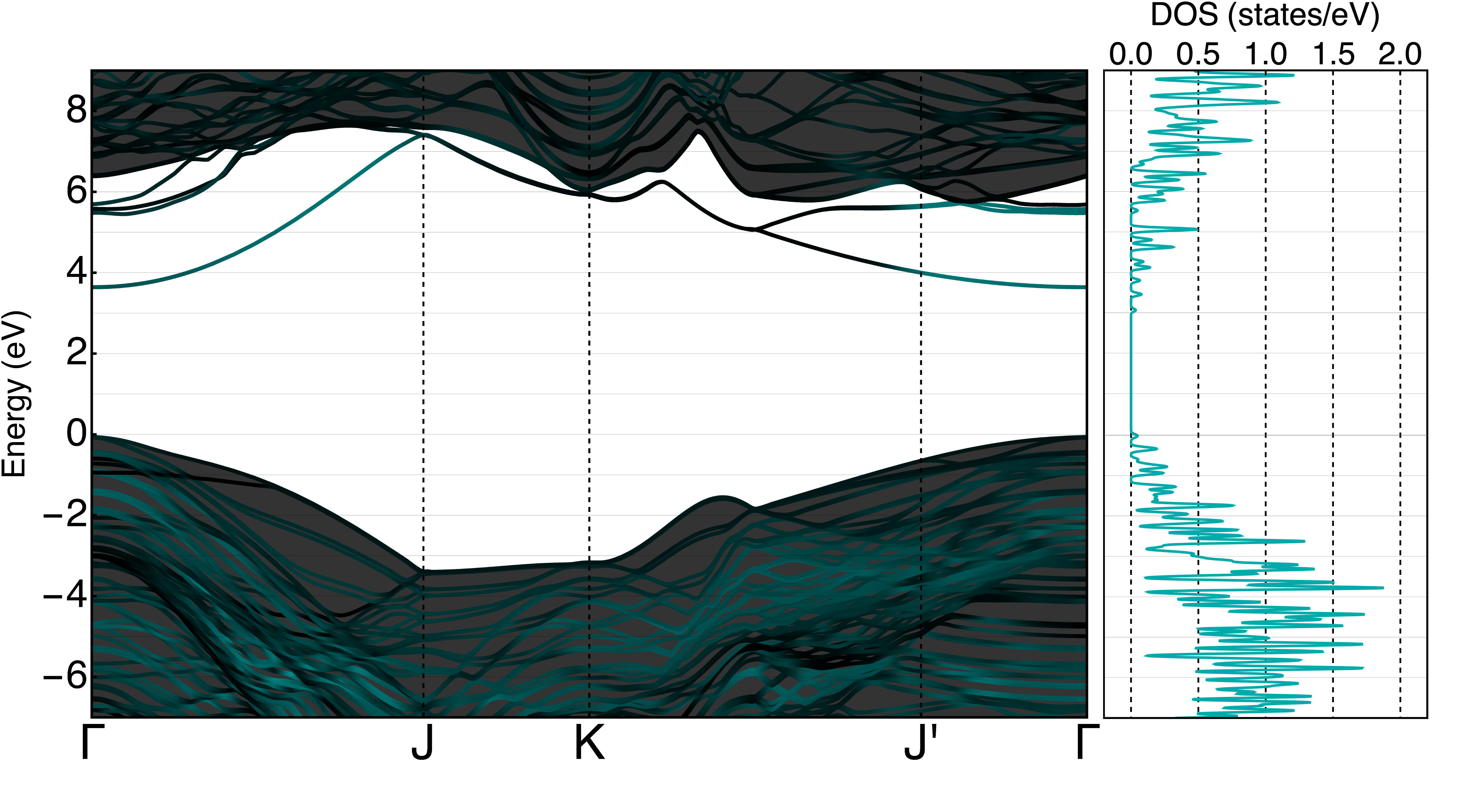}
        \caption{Band structure. States related to surface C atoms are identified through a PDOS and depicted in cyan.}
        \label{supp:fig:comp-HC111-bands}
    \end{subfigure}

    \medskip
    \begin{subfigure}[b]{0.35\textwidth}
        \centering
        \includegraphics[height=1.35in,width=\linewidth,keepaspectratio]{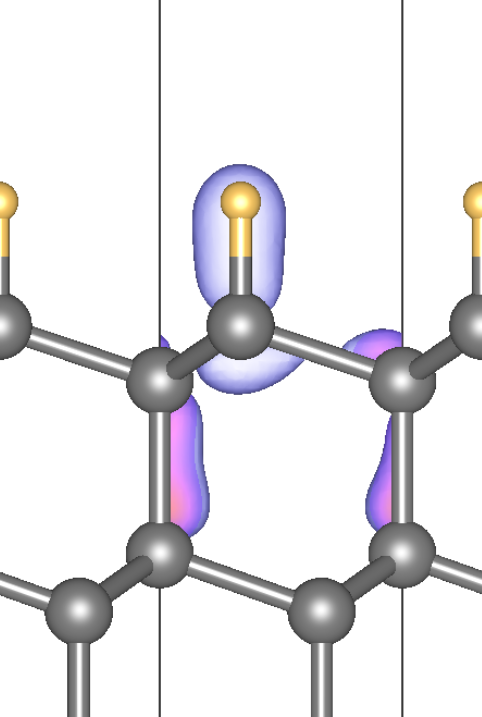}
        \caption{The C--H bonding orbital sampled at $J$.}
        \label{supp:fig:comp-HC111-bonding}
    \end{subfigure}\hspace{0.08\textwidth}
    \begin{subfigure}[b]{0.43\textwidth}
        \centering
        \includegraphics[height=1.35in,width=\linewidth,keepaspectratio]{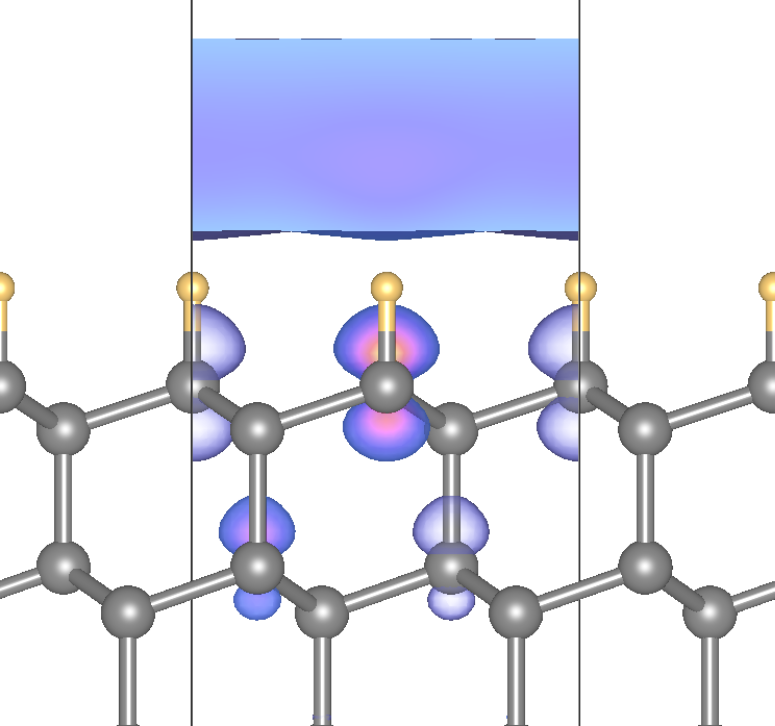}
        \caption{The C--H anti-bonding orbital/image state sampled at $\Gamma$.}
        \label{supp:fig:comp-HC111-antibonding}
    \end{subfigure}
    \caption{Electronic structure of the H--C(111):$1\times1$ diamond surface calculated using the HSE06 functional.}
    \label{supp:fig:comp-HC111}
\end{figure*}

Figures~\ref{supp:fig:supp-slab-100} and~\ref{supp:fig:supp-slab-111} depict the hydrogen-terminated (100) and (111) slab geometries. Carbon (C) atoms are depicted in grey and hydrogen (H) atoms in gold. The electronic band structure for the H--C(111):$1\times1$ band structure is presented in Figure~\ref{supp:fig:comp-HC111}. This also includes charge density isocontours for the bonding and anti-bonding orbitals relevant to H desorption.

% Source: supplementary/sections/electronic_properties.tex
\section{Electronic properties of the anti-bonding orbital/image state}
\label{supp:sec:supp-electronic}

Given the relevance of the image state/anti-bonding orbital to H desorption, it is worthwhile to investigate its unconventional properties further. To do so, we will briefly summarise an illustrative and straightforward treatment of its image character through effective mass theory following Cole and Cohen\cite{supp:Cole1969}. We emphasise that the following is simply a phenomenological model which provides a qualitative description of the DFT results.

\begin{figure}[]
	\centering
	\includegraphics[width=0.5\textwidth]{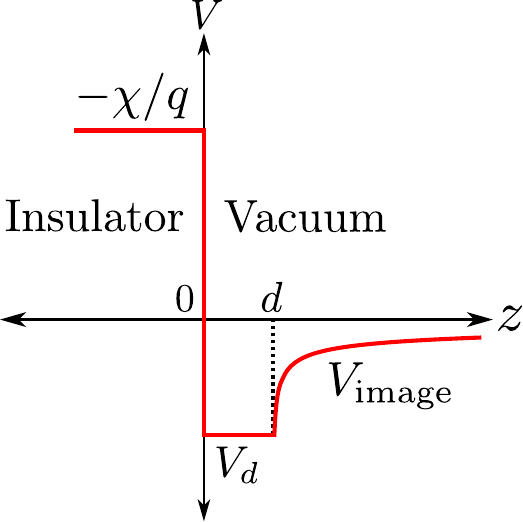}
	\caption{Potential energy profile of $V_\text{EMT}$ in the effective mass equation~\eqref{supp:eff_eq}. Within the insulator ($z<0$), the electron occupies the CBM state and experiences a repulsive potential due to the surface's negative electron affinity. In the vacuum region $(z>0)$ the electron experiences an attractive image potential. This results in an image state, with a charge density localised external to the surface.}\label{supp:fig:eff_mass}
\end{figure}

Consider an idealised and electrically neutral insulator with a surface located on the plane $z=0$. A single electron in the vacuum region ($z>0$) experiences an attractive image potential as per
\begin{equation}\label{supp:image_pot}
V_\text{image}(z) = -\frac{q^2}{16\pi \epsilon_0}\frac{(\varepsilon-1)}{(\varepsilon+1)}\frac{1}{z},
\end{equation}
for $q$ the electron charge and $\varepsilon$ the dielectric constant. This expression is assumed to remain valid beyond some small distance $d$ from the surface, below which atomic-scale surface effects dominate. For simplicity, the potential is assumed to be a constant $V_\text{image}(d)$ in the domain $0<z<d$. Within the insulating material the electron resides in the state of the bulk conduction band minimum (CBM) with potential $-\chi$ referenced to the vacuum level. Here $\chi$ is the electron affinity. The total effective mass potential is therefore given by
\begin{equation}\label{supp:effective}
    V_\text{EMT}(z)= \begin{cases}
      -\chi, & \text{if} \ z<0, \\
      V_\text{image}(d) & \text{if}  \ 0\leq z \leq d, \\
      V_\text{image}(z), & \text{if} \ z>d.
    \end{cases}
\end{equation}
A graphical representation of the potential~\eqref{supp:effective} is provided in Figure~\ref{supp:fig:eff_mass}.

\begin{figure}[]
	\centering
	\includegraphics[width=0.75\textwidth]{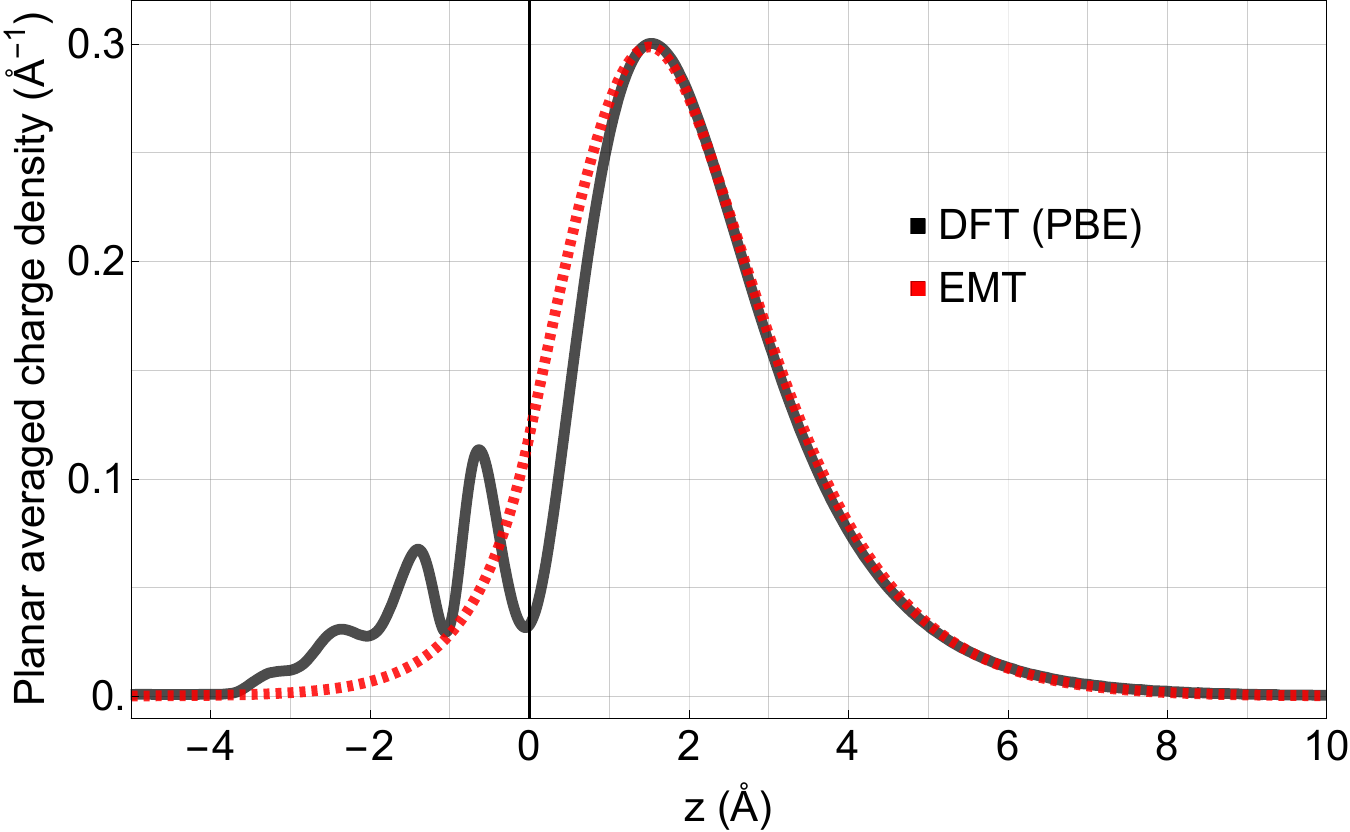}
	\caption{Planar-averaged charge density vs height above the surface. The black line corresponds to the image state charge density obtained from the VASP simulations of the H--C(100)$:2\times1$ surface. It has been re-normalised in the vacuum region for the purpose of comparison. The red dashed line is the solution to the approximate effective mass equation~\eqref{supp:perp_solver}. Note that it possesses a similar functional form as the radial Schr\"odinger equation for $n=1$ and $l=0$. The distance of $d=0.85$~\AA \ has been fitted using the method of least squares to the DFT result.}
	\label{supp:fig:image_states}
\end{figure}

For a negative electron affinity, the electron experiences a repulsive potential $-\chi>0$ within the insulator. In contrast, when the electron is outside the insulator it experiences a weak attraction. It is therefore expected that the effective mass states will be localised in the vacuum but near the surface. This can be formalised through the relevant effective mass equation, 
\begin{equation}\label{supp:eff_eq}
\left ( \frac{\hat{p_\parallel}^2}{2m_\parallel}  + \frac{\hat{p}_\perp^2}{2m_\perp} + V_\text{EMT}(z) \right )\psi = E\psi,
\end{equation}
which has been separated into momentum operators parallel and perpendicular to the $z=0$ plane with their own respective effective masses. The solution to equation \eqref{supp:eff_eq} is given by
\begin{equation}\label{supp:eff_vec}
\psi_{\mathbf{k}_\parallel,n}(\mathbf{r}_\parallel,z)=\exp\left ( i \mathbf{k}_\parallel \cdot \mathbf{r}_\parallel \right)\phi_n(z),
\end{equation}
for $\mathbf{r}_\parallel$ ($\mathbf{k}_\parallel$) a position vector (wavevector) within the surface plane and $\phi_n(z)$ a perpendicular wavefunction to be solved for. The corresponding eigenvalue solutions are
\begin{equation}\label{supp:eff_en}
E_n(\mathbf{k}_\parallel)=\frac{\hbar^2 \mathbf{k}_\parallel^2}{2m_\parallel}+E_n,
\end{equation}
corresponding to 2D parabolic bands symmetric about the $\Gamma$-point and offset by $E_n$. For $n=1$, this provides a good approximation to the dispersion observed in \hyperref[main:fig:comp-HC100]{Figure~1} of the main text for the image states of the $\text{H--C(100):}2\times1$ surface. For $z>d$, the equation governing $\phi_n$ is
\begin{equation}\label{supp:perp_solver}
-\frac{\hbar^2}{2m_\perp}\frac{d^2 \phi_n}{dz^2}-\frac{q^2}{16\pi \epsilon_0 z}\frac{(\varepsilon-1)}{(\varepsilon+1)}\phi_n = E_n \phi_n.
\end{equation}
Note that the form of equation~\eqref{supp:perp_solver} is similar to the radial Schr\"odinger equation for $l=0$. The Coulomb-like potential resembles that of a hydrogenic nucleus with effective charge $qZ=q(\varepsilon-1)/[4(\varepsilon+1)]$.

The comparison between the image state and the hydrogenic wavefunction is made explicit in Figure~\ref{supp:fig:image_states}. Plotted in black is the planar-averaged charge density of the image state obtained from the DFT slab simulations. Dashed in red is the ground state solution to the effective mass equation~\eqref{supp:eff_eq} which has been calculated numerically using values appropriate for diamond ($\varepsilon_D = 5.7$, $Z\approx0.175$, $\chi = -1.3$~eV). The value of $d=0.85$~\AA \ was optimised through least-squares fitting to the DFT result. While there is impressive agreement between the effective mass treatment and DFT simulations for $z>d$, it must be emphasised that the former is an approximate model. It can only offer a qualitative description of the physics underlying the image state. Furthermore, it fails to capture any features characteristic of the C--H anti-bonding orbital.

In addition to the image state/anti-bonding orbital at $3.7$~eV above the VBM, \hyperref[main:fig:comp-HC100]{Figure~1} of the main text demonstrates the existence of higher energy states within the band gap. These are also image states, as evidenced by their parabolic dispersion about the $\Gamma$ point. Within the framework of the hydrogenic model, they can be conceptualised as the $n\geq2$ solutions to equation~\eqref{supp:eff_eq}. However, unlike the $n=1$ state at $3.7$~eV, they do not possess any anti-bonding character. The energetic position of these higher energy image states depends strongly on the level of theory used. The PBE functional predicts they are not located within the band gap, whereas the GW approximation predicts the existence of more image states within the band gap\cite{supp:Marsili2010}. Regardless, as identified in the \hyperref[main:sec:CM]{main text}, only the $n=1$ image state is relevant to H desorption. Fortunately, the properties of this state predicted at the PBE and HSE06 levels of theory are consistent with state-of-the-art many-body perturbation theory (with the obvious exception of the `band gap' problem).

The image states of $\text{H--C(100):}2\times1$ and other surfaces have received considerable theoretical and experimental attention. \textit{Ab initio} work has confirmed that the existence of image states on the diamond surface is conditional on a negative electron affinity. This informs the choice of surface termination in diamond quantum sensors, as image states are believed to cause undesirable bleaching of near-surface NV centres\cite{supp:Kaviani2014}. Additionally, image states are also observed as the LUMO (lowest unoccupied molecular orbital) of H terminated nanodiamonds, where they are sometimes referred to as Rydberg states\cite{supp:Voros2009,supp:Patrick2013}. However, the origin of this effect is believed to be more complicated than the simple picture of image states presented here\cite{supp:Han2017}.

% Source: supplementary/sections/vibrational_properties.tex
\section{Vibrational Properties of the Diamond Surface}
\label{supp:sec:supp-vibrational-properties}

\subsection{Surface modes}
\label{supp:sec:vibstruc}

\begin{figure}[]
    \centering
    \begin{subfigure}[t]{0.47\textwidth}
        \includegraphics[width=\textwidth]{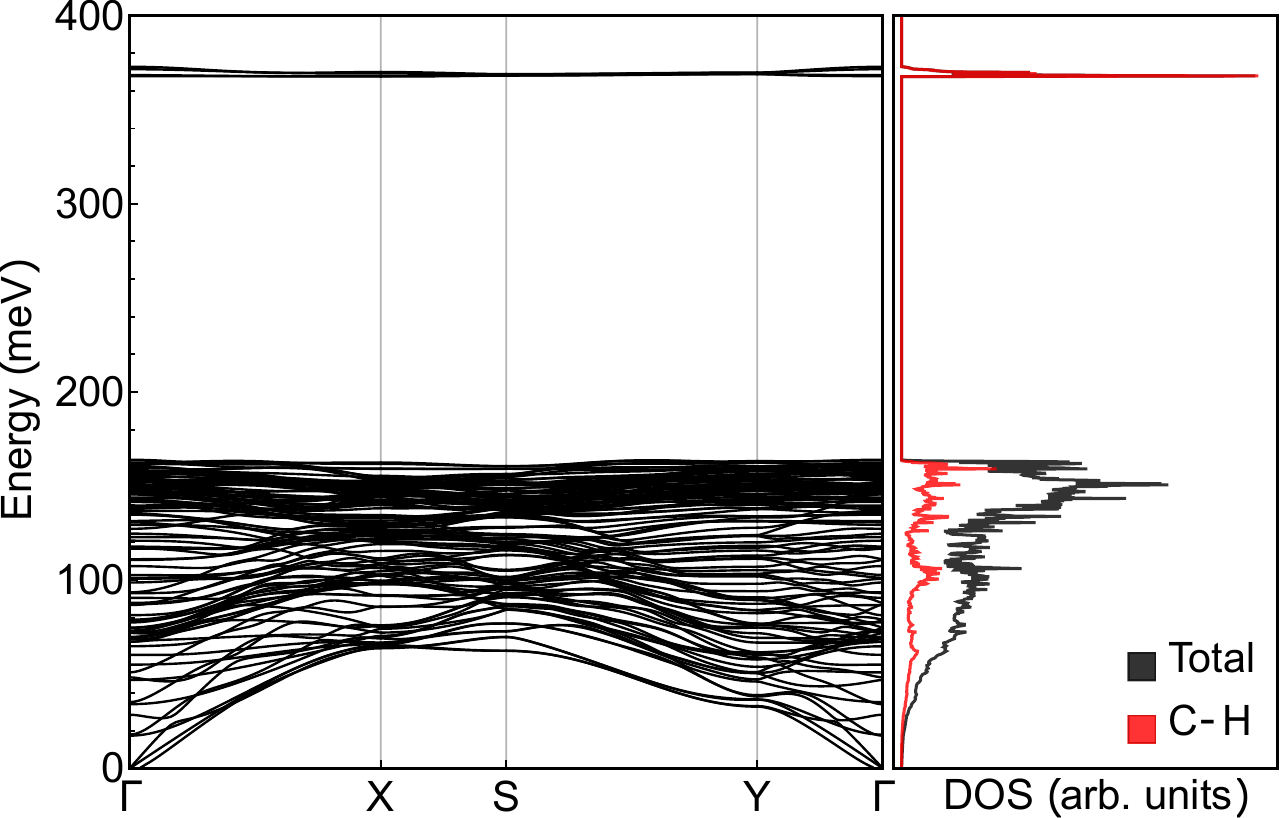}
        \caption{}
    \end{subfigure}
~
    \begin{subfigure}[t]{0.47\textwidth}
        \includegraphics[width=\textwidth]{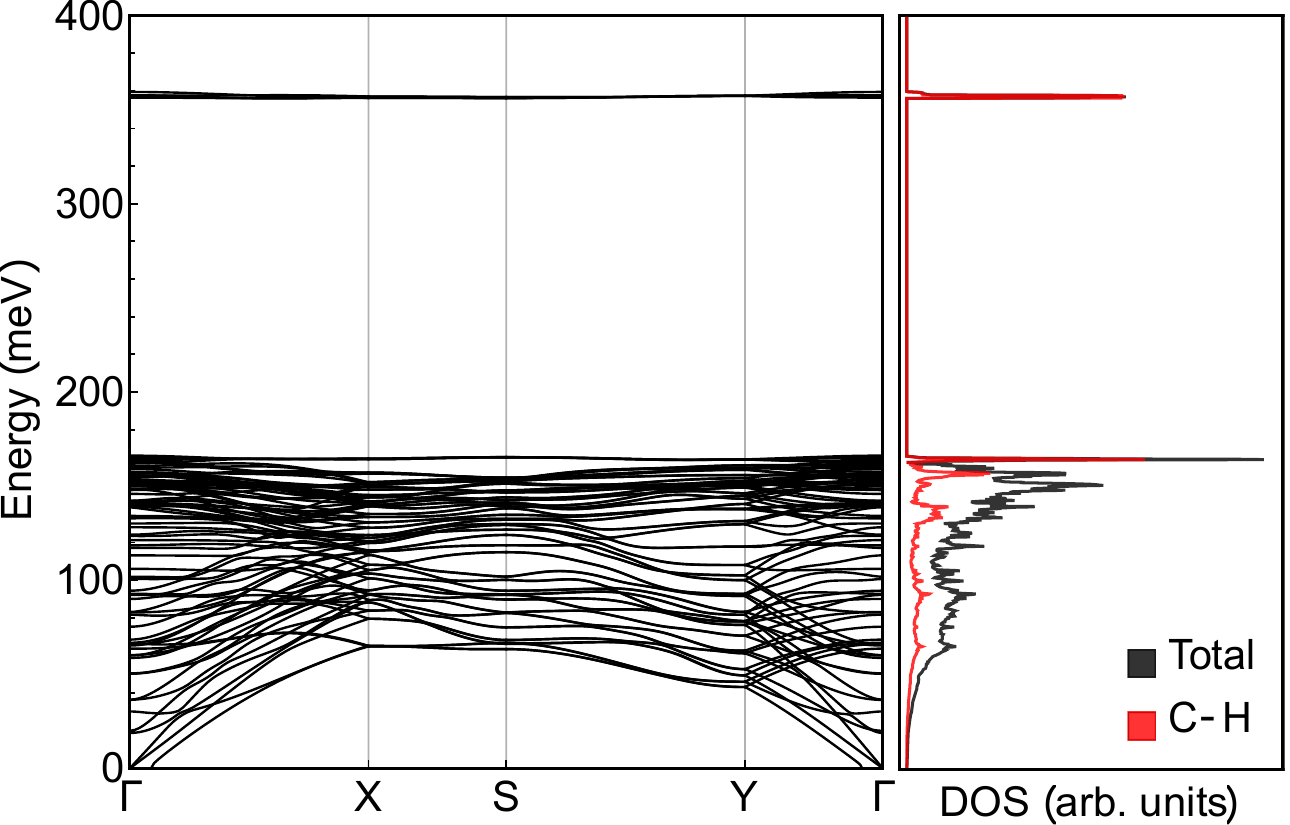}
        \caption{}
    \end{subfigure}

    \begin{subfigure}[t]{0.47\textwidth}
        \includegraphics[width=\textwidth]{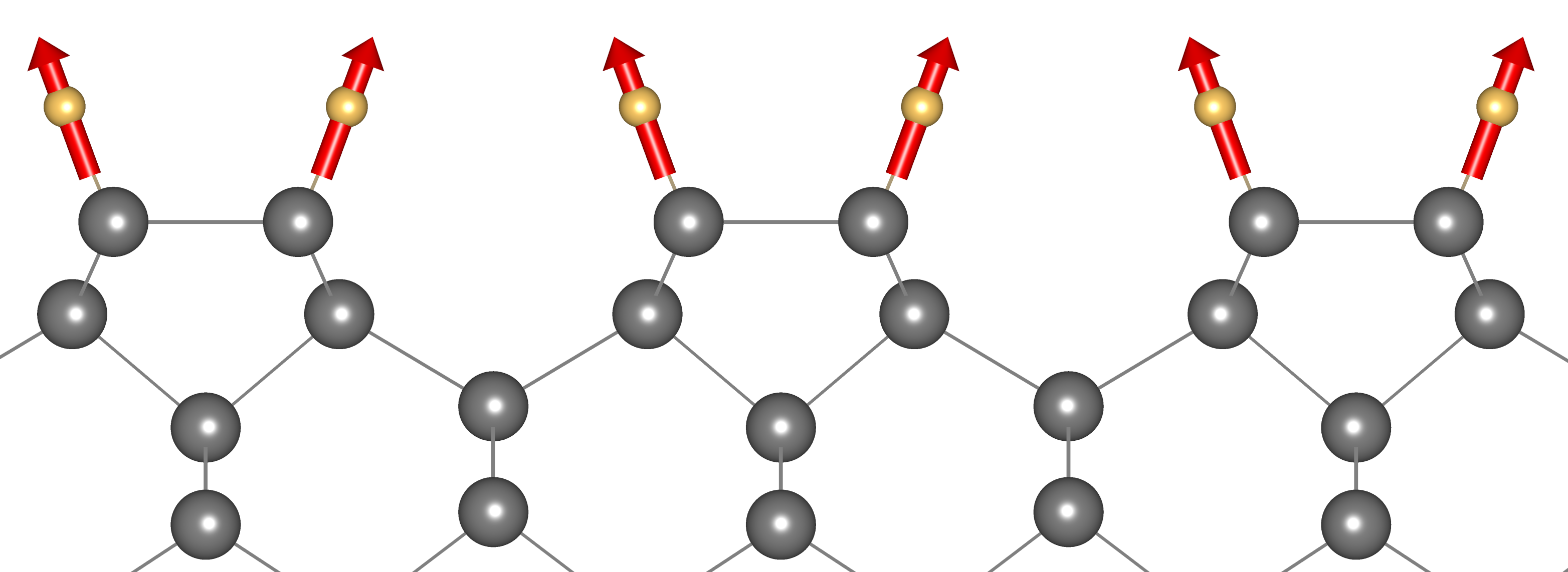}
        \caption{}
    \end{subfigure}
~
    \begin{subfigure}[t]{0.33\textwidth}
        \includegraphics[width=\textwidth]{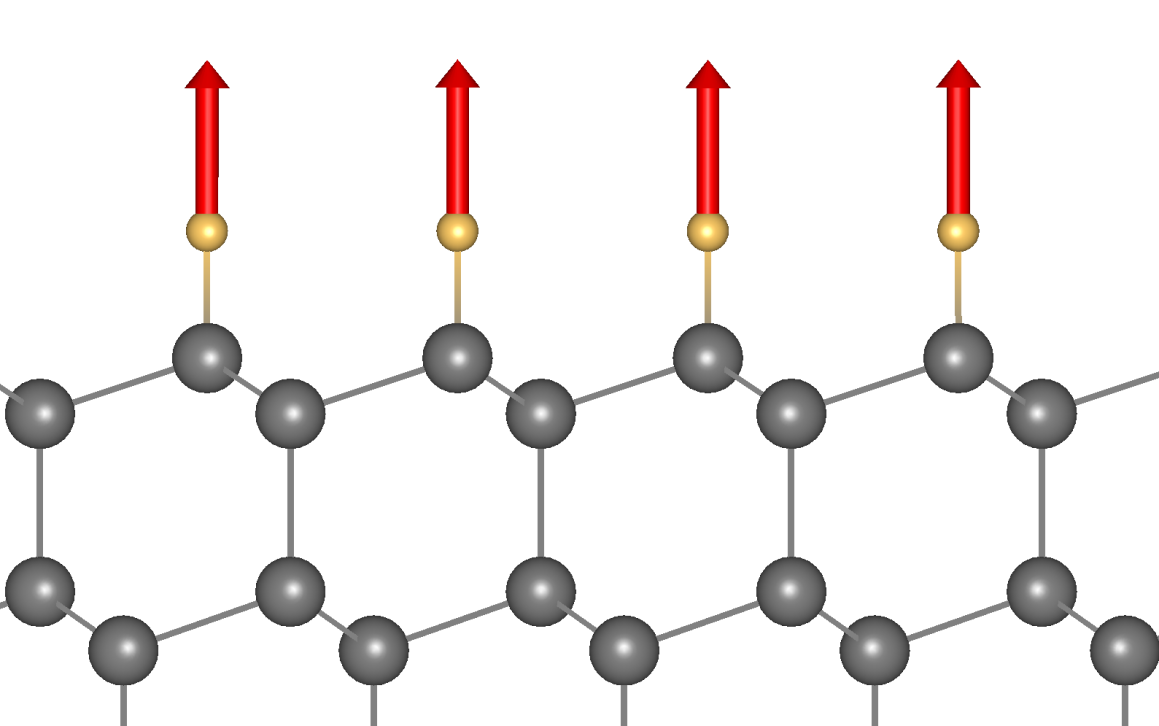}
        \caption{}
    \end{subfigure}
\caption{Vibrational properties of the H-terminated diamond surface. These have been calculated using VASP through the method of finite differences. Phonon band structure, total DOS, and C--H PDOS for (a) the $\text{H--C(100):}2\times1$, and (b) the $\text{H--C(111):}1\times1$ surface. Depiction of the C--H stretching eigenmodes at $\Gamma$ for (c) the $\text{H--C(100):}2\times1$ and (d) the $\text{H--C(111):}1\times1$ surface.}\label{supp:fig:phonon_modes}
\end{figure}

The vibrational structure of the H--C(100):$2\times1$ and H--C(111):$1\times1$ surfaces was reproduced with VASP using the method of finite differences. The Hessian was calculated using displacements of 0.01~\AA \ to an electronic convergence tolerance of $10^{-7}$~eV. PBE functionals were used. Other computational details follow the methodology outlined in the \hyperref[main:sec:CM]{main text}. The phonon band structures and C--H bond PDOS are plotted in Figure~\ref{supp:fig:phonon_modes}. Also depicted are the symmetric stretching modes at $\Gamma$, which demonstrate that the modes are highly localised to the surface C--H bonds. These optical branches all possess relatively weak dispersion of approximately 5~meV, and the symmetric and asymmetric stretching modes at the $\Gamma$ point are separated by approximately 4~meV.

\subsection{Vibrational relaxation}
\label{supp:sec:vibRel}

\begin{figure}[]
    \centering
    \includegraphics[width=0.85\textwidth]{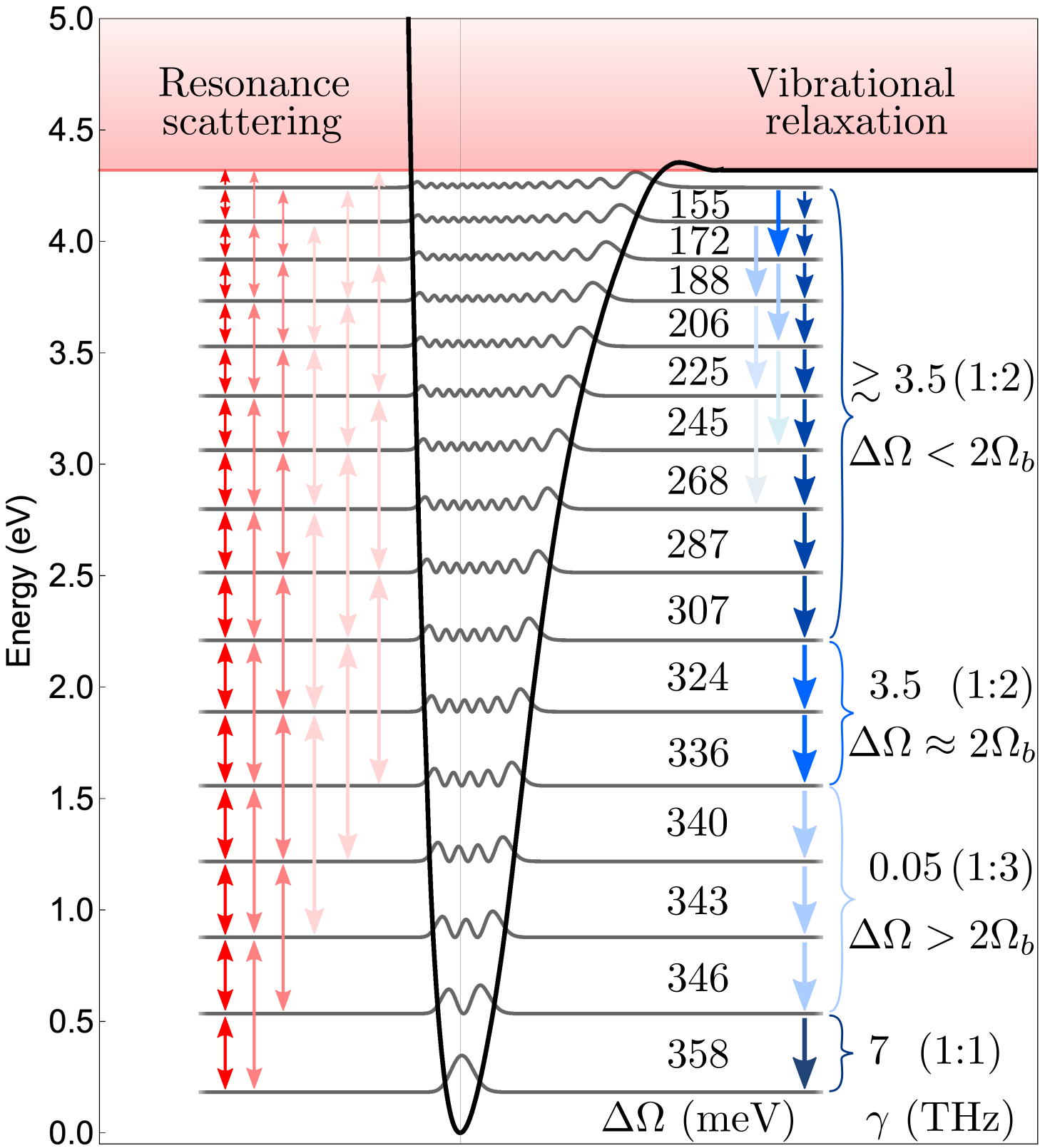}
    \caption{Scattering and relaxation interactions within an effective C--H stretch mode on $\text{H--C(111):}1\times1$. The left side of the diagram displays scattering interactions which occur during inelastic tunnelling through the electron resonance. These scattering events couple together the effective vibrational eigenstates to generate bond heating. Scattering is permitted only if the two states are separated by an energy less than the resonance width of approximately $1$~eV. The strength of the interaction is indicated by the depth of the red colouring. The right side of the diagram displays the dominant cooling pathways through vibrational relaxation with surface and substrate phonons. Denoted are the transition energies ($\Delta \Omega$), the estimated relaxation rate, and the order of the anharmonic coupling. The different relaxation pathways have been distinguished by $\Delta \Omega$ relative to the energy of the surface bending mode, $\Omega_b \approx 165$~meV. The magnitude of the estimated relaxation rate is indicated by the depth of the blue colouring.}
    \label{supp:fig:updown}
\end{figure}

The relaxation rate for an individual C--H vibration will now be estimated using literature results in tandem with the vibrational structures presented in the \hyperref[main:sec:VP]{main text}. Values for the (111) surface will be used as an example, but the conclusions for (100) are qualitatively similar. The results are summarised in Figure~\ref{supp:fig:updown}. The assignment of relaxation rates for each transition is based on guiding principles related to the following parameters: interaction order, resonance, mode overlap, and density of states for both surface and substrate phonons. Firstly, remark that incoherent relaxation results in negligible amounts of excitation. Even for multi-phonon transitions, the rate of excitation and de-excitation for a given transition are related via detailed balance\cite{supp:Persson1997}. Comparing the sizable transition energies ($50$ -- $360$~meV) to the modest temperature regimes applicable to H desorption ($4$ -- $600$~K), in all circumstances the decay pathway dominates.

Secondly, it is assumed that the decay pathway with the lowest interaction order provides the dominant contribution to the relaxation rate. Consulting the transition energies in Figure~\ref{supp:fig:updown}, this always corresponds to relaxation from an eigenstate to the one immediately below it. This can be reasoned through the phonon DOS displayed in Figure~\ref{supp:fig:phonon_modes}. Excluding the stretch branch, the surface bending branch possesses the greatest phonon energies of $\Omega_b \approx 165$~meV. However, for all eigenstates $|m\rangle$ with $m\geq2$, $\Delta \Omega_{m,m-2}>\Delta\Omega_{m,m-1}+\Omega_b$. Hence, the $m\rightarrow m-1$ transition always possesses the lowest possible interaction order.

The third guiding principle relates to mode overlap. It is assumed that due to their spatial proximity, surface bending phonons and C--H stretch vibrations have greater anharmonic coupling compared to substrate phonons and C--H stretch vibrations. The dominant decay pathway therefore involves the greatest number of bending modes possible. Finally, all relaxation rates will be estimated at 300~K, as there is a dearth of literature at other temperatures. While lower temperatures are expected to reduce the relaxation rate by suppressing the population of bending and substrate phonons, the magnitude of this effect is difficult to quantify without explicit calculations. Regardless, cryogenic cooling of doped samples is not viable due to carrier freeze out. A substantial reduction in sample conductivity would render STM impossible, especially given the relatively large ionisation energies for B and P dopants.

Through these guiding principles, the vibrational relaxation rates can be classified into four different regimes as per Figure~\ref{supp:fig:updown}. Firstly, the $1\rightarrow0$ transition is dominated by coherent relaxation at a rate of 7~THz. Secondly, working up the ladder are transitions with $\Delta \Omega > 2\Omega_b$. These are expected to decay incoherently via a 1:3 resonance~\cite{supp:Sun1997} at a rate comparable to the $1\rightarrow0$ transition. Recall that both experiments and theory obtain this rate as $0.05$~THz\cite{supp:Chin1995Anharmonicity}. Thirdly, transitions with $\Delta \Omega \approx 2\Omega_b$ are expected to decay very quickly via a 1:2 resonance with two surface bending modes. The relaxation rate is estimated to be commensurate with that predicted theoretically, on the order of 3.5~THz~\cite{supp:Sun1994}.

Finally, transitions with $\Delta \Omega<2 \Omega_b$ are expected to decay via either a 1:2 resonance with a substrate phonon and a surface bending mode. The relaxation rate is estimated to be $\gtrsim3.5$~THz, comparable or higher than that of the previous regime. Although the decay involves one less bending mode, the DOS for substrate phonons is much larger than that of surface phonons. However, estimating these transition rates is challenging as the effective mode picture likely breaks down for such high energy states. To summarise, strong anharmonicity causes the relaxation rates to vary depending on the mode number, and quantitative calculations are sorely needed to accurately ascertain this relationship. Regardless, for the modelling in this work, we conclude that a plausible regime for relaxation between vibrational modes is $0.05$--$7$~THz. This range is constrained by the rates for the incoherent and coherent $1\rightarrow0$ transitions.

\subsection{Tip-induced vibrational localisation}
\label{supp:sec:vib-localisation}

A biased STM tip is capable of local modification of the adsorbate vibrational properties. The two dominant sources for this modification are lateral variation in the electric field and Van der Waals (VdW) interactions. These both have the potential to localise stretching modes beneath the tip apex and reduce the barrier energy required for desorption. We now investigate the magnitude and implications of these effects. It will be concluded that the tip has negligible impact on both relaxation rates and desorption energy, and therefore the resolution for H desorption on diamond does not originate from localisation of surface vibrational properties.

Firstly, consider modifications to the stretching mode frequency due to the electric field produced by the tip. This variation is called the vibrational Stark shift and is linear for small fields. The origin of this effect may be conceptualised in a tight-binding framework, where the electric field raises or lowers the on-site one-electron energies of the C--H bonding orbital\cite{supp:Persson1989b}. There are two principal ways that a localised Stark shift could reduce the relaxation rate of a target C--H stretching mode. Firstly, recall that in the absence of any tip, the eigenstates of the optical stretching branch are de-localised planewaves. However, if there is a substantial lateral variation of the Stark shift between adjacent C--H bonds, then bound vibrational states can form beneath the tip apex. When the Stark shift of the localised bound state is greater than the dispersion of the optical stretching branch, coherent lateral energy transfer would be significantly reduced~\cite{supp:Persson1995}. Secondly, recall that anharmonicity is predicted to enable a fast decay pathway of excited stretching modes through a resonance with two surface bending modes. Consequently, a large positive Stark shift could disable this resonance thereby decreasing the relaxation rate of excited vibrational states.

\begin{figure}[tbp]
    \centering
    \includegraphics[width=0.6\textwidth]{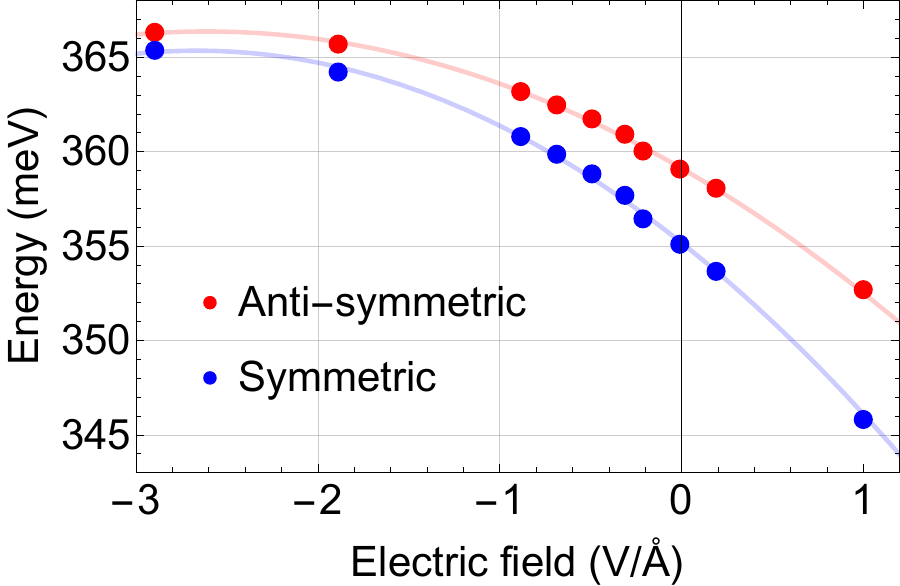}
    \caption{Energy of the symmetric and anti-symmetric C--H stretching mode on $\text{H--C(111):}1\times1$ (sampled at $\Gamma$) as a function of applied electric field. The mode energies shift linearly with small electric fields ($|E_z|\leq 1$~V/\AA) and quadratically at larger fields. The symmetric and asymmetric modes converge at approximately $-3$~V/\AA.}
    \label{supp:fig:starkShift}
\end{figure}

To assess these effects, the magnitude of the Stark shift on the $\text{H--C(111):}1\times1$ surface was determined using VASP. An electric field was applied parallel to the stretching mode vector, termed $E_z\hat{z}$, and the energies of the symmetric and anti-symmetric stretch modes were calculated at the $\Gamma$ point using the method of finite differences. The relationship between applied field and mode energy is depicted in Figure~\ref{supp:fig:starkShift}. A least-squares fitting has been performed within the linear regime ($|E_z|\leq 1$~V/\AA). This demonstrates that $\Omega(E_z) = \Omega_0+\alpha E_z$, where $\alpha=-6.82$~$\text{meV}\cdot\text{(V/\AA)}^{-1}$ for the symmetric mode and $\alpha=-4.88$~$\text{meV}\cdot\text{(V/\AA)}^{-1}$ for the anti-symmetric mode. Similar results are expected for $\text{H--C(100):}2\times1$, but with a smaller coefficient as the C--H stretching mode vector is not parallel with the $\hat{z}$-axis.

Note that the mode energy deviates from the linear fitting for large negative biases and the symmetric and asymmetric modes converge. Interpreted through a tight-binding framework, this is because the difference in on-site energies between the C and H one-electron orbitals reduces at high field strength until they become equal. However, self-consistent corrections to the one-electron energies become important in this regime, and the linear model for the Stark shift breaks down as perturbations become large. Regardless, Figure~\ref{supp:fig:starkShift} indicates that even for very large electric fields (and therefore tip biases), the vibrational Stark shift is small compared to anharmonicity of the stretching mode (approximately 13~meV). Consequently, the electric field from the tip is not expected to reduce the relaxation rate due to substrate phonons.

It is also unlikely that the Stark shift reduces the rate of lateral energy transfer. Recall that the optical stretching branch has a dispersion of approximately 5~meV. Consulting Figure~\ref{supp:fig:starkShift}, the formation of bound states beneath the tip apex therefore requires that adjacent C--H bonds are subject to a difference in electric field on the order of $\pm0.5$~V/\AA. This is an approximation, and a proper treatment of mode localisation would consider an effective model for stretching modes in the presence of a tip-induced field (e.g. see \cite{supp:Stokbro1999}), or ideally a full first-principles simulation. However, this is not necessary in our context as the variation in tip-induced electric field is negligible on the dimensions of the surface unit cell.

\begin{figure}[tbp]
    \centering
    \begin{subfigure}[t]{0.47\textwidth}
        \includegraphics[width=\textwidth]{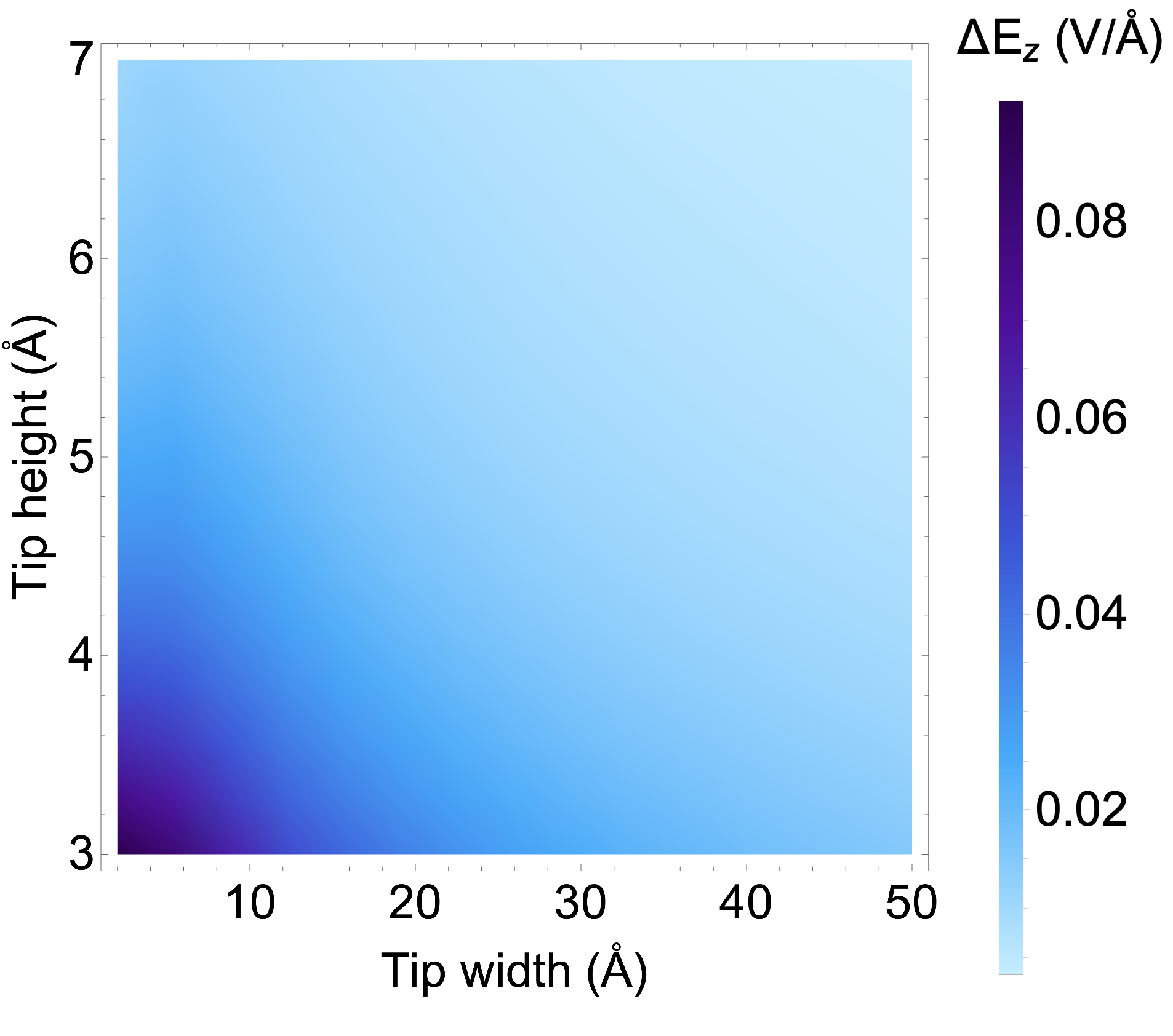}
        \caption{$-5$~V.}\label{supp:fig:fieldshiftneg}
    \end{subfigure}
~
    \begin{subfigure}[t]{0.47\textwidth}
        \includegraphics[width=\textwidth]{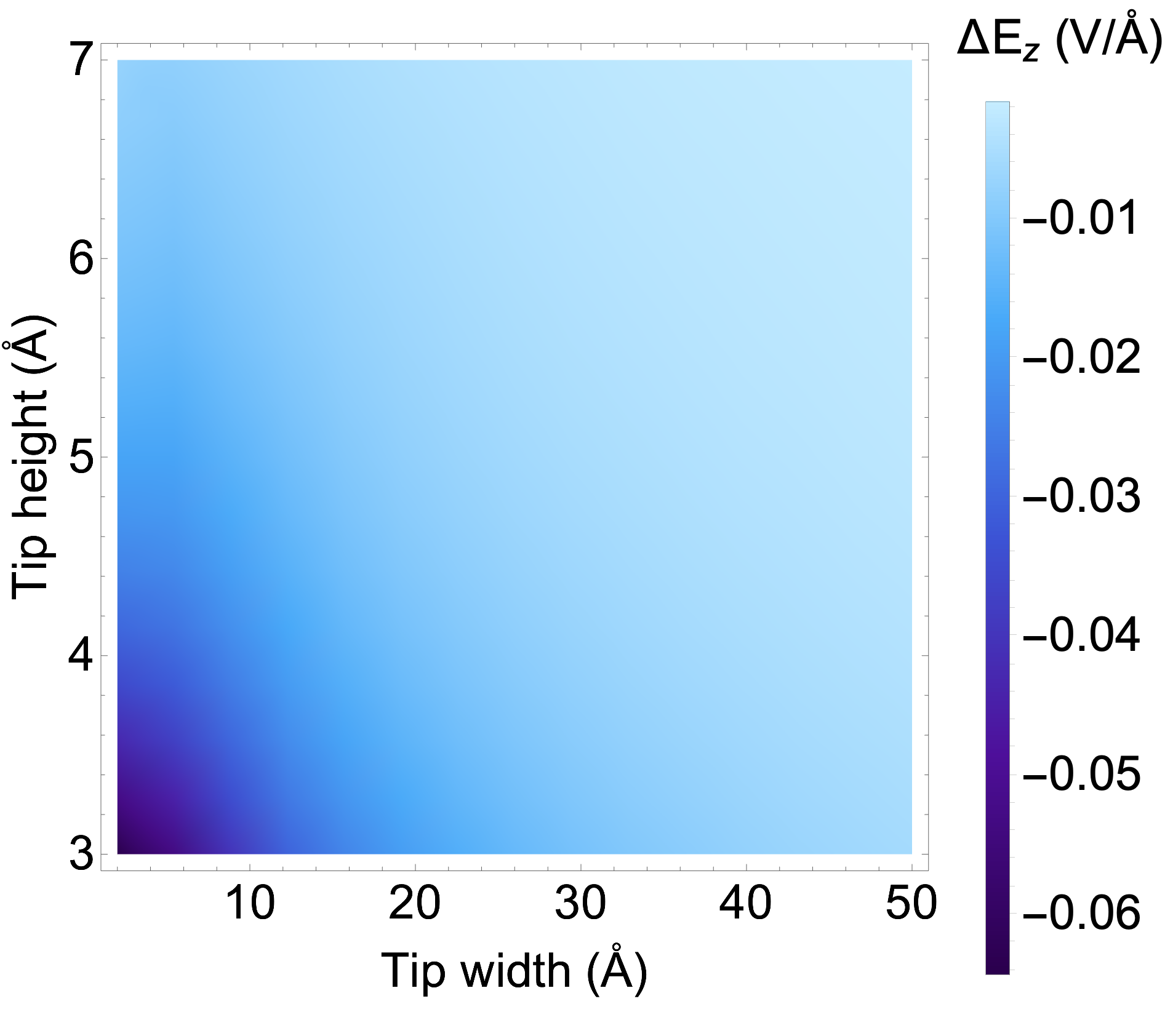}
        \caption{$+5$~V.}\label{supp:fig:fieldshiftpos}
    \end{subfigure}
    \caption{Difference in electric field between two adjacent C--H bonds on the $\text{H--C(111):}1\times1$ surface. This is labelled as $\Delta E_z$ and plotted as a function of tip height and tip radius. The tip is assumed to be directly above one of the C--H bonds. The sample is B doped at a concentration $N_A = 10^{18}$~cm${}^{-3}$ and is either positively or negatively biased.}\label{supp:fig:fieldshift}
\end{figure}

The variation in electric field along the diamond surface was determined using electrostatic modelling. COMSOL simulations were performed for a range of tip radii and tip-surface separations through the same formalism presented in Section~4.3.2 of Ref.~\cite{supp:ObergThesis2024}. The model uses an axisymmetric hyperbolic metallic tip, fixed potentials at the tip and sample back contact, and vanishing far-boundary fields. Diamond has relative permittivity $5.7$, with carriers, ionised dopants, and occupied surface states treated self-consistently through Poisson's equation and Fermi--Dirac statistics. The modelling indicated that vibrational localisation should not occur for any experimentally realisable tip dimensions. Specifically, Figure~\ref{supp:fig:fieldshift} depicts $\Delta E_z$, the change in electric field on the surface directly beneath the tip apex and $2.5$~\AA \ away from the tip apex. This is approximately the distance between neighbouring H atoms on both the (111) and (100) surfaces. We have considered a B-doped sample at a concentration of $N_A=10^{18}$~cm${}^{-3}$ and biased at $\pm5$~V as a representative example. We find that $|\Delta E_z|<0.08$~V/\AA \ even under extreme conditions of $r_0 = 2$~\AA \ and $h_0=3$~\AA, for $r_0$ the tip radius and $h_0$ the tip height above the surface. Clearly, the variation in electric field produced by the tip is much too small to induce vibrational localisation on the scale of the inter-atomic spacing.

\begin{figure}[tbp]
    \centering
    \begin{subfigure}[t]{0.47\textwidth}
        \includegraphics[width=\textwidth]{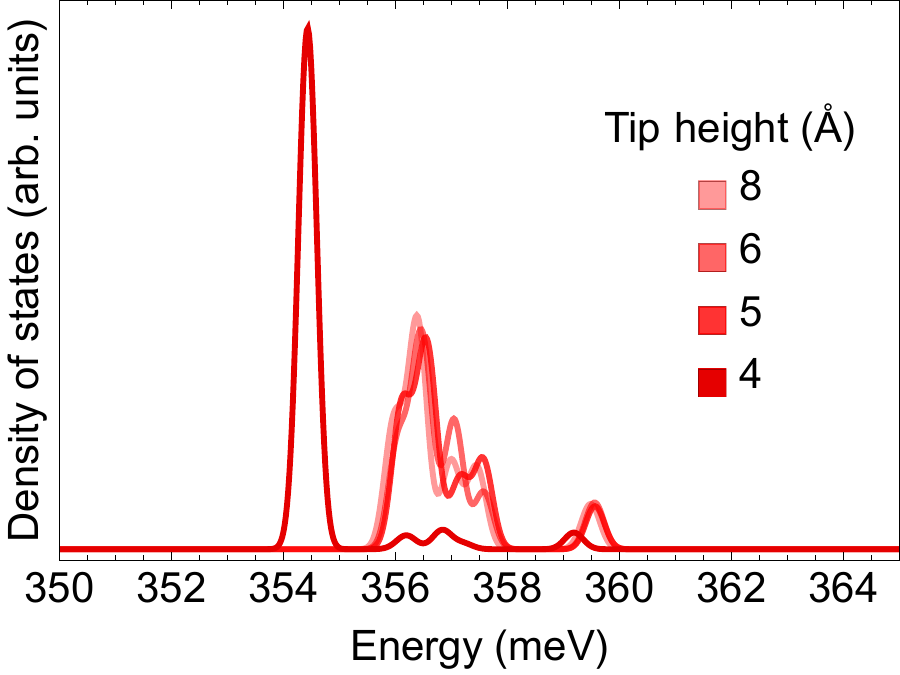}
        \caption{}\label{supp:fig:modeMoveB}
    \end{subfigure}
~
    \begin{subfigure}[t]{0.47\textwidth}
        \includegraphics[width=\textwidth]{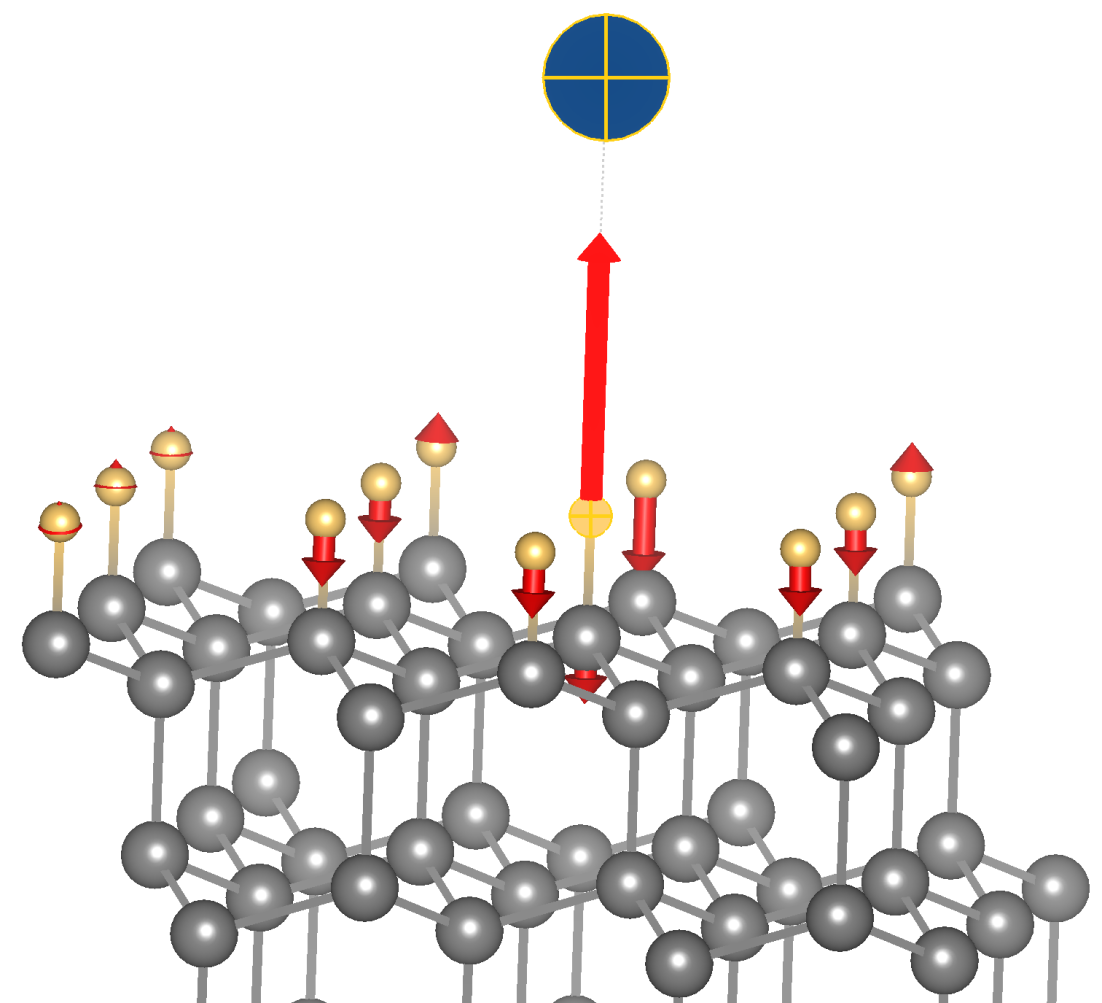}
        \caption{}\label{supp:fig:modeMoveA}
    \end{subfigure}
    \caption{(a) PDOS of a C--H stretching mode positioned directly beneath a tungsten tip (approximated as a single atom). For $h_0=4$~\AA, the VdW interaction produces a localised eigenstate depicted in (b). The bound state has an energy approximately 3~meV lower than the optical stretching branch.}\label{supp:fig:modeMove}
\end{figure}

This motivates consideration of the VdW interaction which scales sharply as $\sim1/r^6$. At small tip-surface separations, this weakly attractive but highly localised potential could form bound vibrational modes through targeted reduction in C--H bond strength. The magnitude of the VdW interaction was assessed using VASP through a single W atom placed above a C--H bond on the $\text{H--C(111):}1\times1$ surface. While this is an idealised approximation for the tip geometry, it is justifiable because the atom of tip apex closest to the surface should produce the dominant contribution to the short-ranged VdW interaction. The DFT-D3 method of Grimme~\textit{et al.} was used to include a VdW dispersion energy-correction term to the PBE functional\cite{supp:Grimme2010}. Vibrational modes were calculated using the method of finite differences, and the target C--H PDOS is depicted for various tip heights in Figure~\ref{supp:fig:modeMoveB}.

For $h_0\geq5$~\AA \ there is no substantial modification to the stretching mode optical branch. The VdW interaction is too weak at these distances. However, at $h_0=4$~\AA \ a localised bound state is formed through isolation of the target C--H stretching mode. The mode eigenvector is depicted in Figure~\ref{supp:fig:modeMoveA}, and possesses an energy approximately 3~meV lower relative to the stretching mode optical branch. Consequently, while the VdW interaction can form bound states, it requires an exceptionally small tip-surface separation distance. At 4~\AA, the bluntness of the tip apex likely becomes important, and it is difficult to justify the single atom approximation. The contribution of the VdW interaction to the overall desorption resolution is therefore negligible.

Finally, the impact of both the electric field and VdW interaction on the desorption energy was assessed using VASP. Nudged elastic band calculations were performed on the $\text{H--C(111):}1\times1$ surface with sample biases of $\pm5$~V and tip heights down to $h_0=5$~\AA \ (once again approximated through a single W atom). Neither of these tip effects had a substantial impact on the desorption energy, which was modified by less than $\Delta\Omega_{1,0}$. These results are expected. Due to the exceptionally short resonance lifetimes, on average the H atom is electrically neutral during desorption. Hence, the only modification to $E_\text{des}$ by the electric field is due to a small Stark shift. Moreover the transition state is too close to the surface ($Q\approx1.6$~\AA) for the dissociation energy to be substantially influenced by the VdW interaction. To summarise, the electrostatic properties of the tip do not significantly impact the vibrational properties of the diamond surface.

% Source: supplementary/sections/anharmonic_theory.tex
\section{Anharmonic perturbation theory}
\label{supp:sec:supp-anharmonic-theory}

\subsection{The effective Hamiltonian}

The inelastic tunnelling rate due to scattering with a C--H bond is derived using perturbation theory. For convenience, and to emphasise the generality of the derivation with other anharmonic systems, the target C--H bond will be referred to as the adsorbate and denoted by subscript $a$. Firstly, an effective Hamiltonian for the combined tip, sample, and adsorbate system is constructed sequentially through each of its individual terms.

Begin by separating the vibrational and electronic degrees of freedom through the Born-Oppenheimer approximation. Then the solved electronic Hamiltonians for the tip and surface \textit{including} adsorbate are given by
\begin{align}
\hat{H}_t &= \sum_\mu E_\mu | \mu \rangle \langle \mu| \nonumber \\
\hat{H}_{s+a} &= \sum_\nu \epsilon_\nu |\nu \rangle \langle \nu |.\label{supp:hamsurfanda}
\end{align}
The two systems are coupled through the tunnelling Hamiltonian $$\Delta \hat{V} = \sum_{\nu,\mu}\Delta V_{\nu,\mu} |\nu \rangle \langle \mu | + \text{h.c.},$$ where the tunnelling matrix elements are defined assuming orthogonality of tip and sample states as per conventional treatments of elastic tunneling. Indeed, the elastic tunnelling rate may be calculated using Fermi's golden rule assuming that $\Delta \hat{V}$ is a weak perturbation~\cite{supp:bardeen}.

The vibrational structure is constrained to a single mode characteristic of adsorbate desorption (e.g. the stretching mode of C--H) and parameterised through variable $Q$. An effective vibrational Hamiltonian can then be constructed through the crude adiabatic approximation. In the electronic ground state, $|g\rangle$, this contributes an energy
\begin{equation}\label{supp:Hph}
\hat{H}_\text{ph} = \hat{T}_a + V_g(Q),
\end{equation}
for $\hat{T}_a$ the kinetic energy of the adsorbate and $V_g$ the ground-state PES, with the identity in the electronic space implicit. When applied to a C--H bond on diamond, the eigenstates of~\eqref{supp:Hph} are simply the solutions to the nuclear Schr\"odinger equation. Similarly, assume that there exists an electronic state, $|e\rangle$, which characterises ionisation of the adsorbate through an electron or a hole. This excited state has a PES denoted by $V_e(Q)$ which must be referenced relative to the ground-state PES. It contributes an electron-phonon coupling term to the effective Hamiltonian, given by
\begin{equation}\label{supp:e-ph}
\hat{H}_{e-\text{ph}} = [V_e(Q) - V_g(Q)] |e \rangle \langle e|.
\end{equation}
The Hamiltonian~\eqref{supp:e-ph} is considered a weak perturbation which enables transitions between the vibrational eigenstates of~\eqref{supp:Hph}.

To summarise, the effective Hamiltonian is given by,
\begin{equation}\label{supp:effHam}
\hat{H}_\text{eff} = \hat{H}_{s+a} + \hat{H}_t + \hat{H}_\text{ph} + \Delta \hat{V} + \hat{H}_{e-\text{ph}},
\end{equation}
where the first three terms have been solved and the final two terms are perturbations. The inelastic scattering rate between vibrational levels of the electronic ground state, $I^\text{in}_{m,n}/q$, can now be calculated using Fermi's golden rule. However, this first requires a clear definition for $\hat{H}_{e-\text{ph}}$. As discussed in the \hyperref[main:sec:EP]{main text}, this is achieved through describing the excited state through an electronic resonance. 

\subsection{Representing the excited state}

Firstly, consider the electronic interaction of the adsorbate state with the rest of the surface. Begin by separating the electronic Hamiltonian for the surface and adsorbate state into three separate components,
\begin{align*}
\hat{H}_{s+a} &= \hat{H}_{s} + \hat{H}_{a} + \hat{H}_{s-a},
\end{align*}
where $\hat{H}_s = \sum_k \epsilon_k | k\rangle \langle k|$ describes the diagonalised states of the surface \textit{without} the adsorbate state $|a\rangle$, and $\hat{H}_a=\epsilon_a |a\rangle \langle a|$ describes the isolated adsorbate state. Note that $\hat{H}_a$ only contains the relevant molecular orbital which couples to the vibrational mode. The remaining orbitals of the adsorbate have been subsumed in the diagonalisation of $\hat{H}_s$. In the usual language of the Anderson model, $|a\rangle$ is considered the `impurity' state. Lastly, the Hamiltonian $\hat{H}_{s-a} = \sum_{k} U_{a,k} |a\rangle \langle k | + \text{h.c.}$ describes coupling between the adsorbate state and surface states with matrix elements $U_{a,k}$.

Diagonalisation of $\hat{H}_{s+a}$ yields the states $|\nu\rangle$ as described by the Hamiltonian~\eqref{supp:hamsurfanda}. These can be written explicitly through the closed-form solution of the Lippmann--Schwinger equation, 
\begin{equation}
|\nu_k\rangle = |k\rangle + \hat{g}^{\dagger}(\epsilon_{\nu_k}) |a\rangle U_{ak},\label{supp:CLS}
\end{equation}
where $\hat{g}(\epsilon) = (\epsilon-\hat{H}_{s+a} + i0^+)^{-1}$ is the retarded Green's function for the surface plus adsorbate state. The density of surface states can then be extracted as
\begin{equation}\label{supp:DOSG}
\rho_{s+a}(\epsilon) = \sum_\nu \delta(\epsilon-\epsilon_\nu) = -\frac{1}{\pi}\operatorname{Im}\operatorname{Tr}\hat{g}(\epsilon).
\end{equation}

Interaction with the surface causes broadening of the adsorbate state to form a resonance located within the continuum of surface states. This is clearly demonstrated through the Green's function for the adsorbate-surface interaction, given by\cite{supp:Mahan2000}
\begin{equation}\label{supp:GFa}
\langle a | \hat{g}(\epsilon) | a \rangle = \frac{1}{\epsilon-\epsilon_a - \Lambda(\epsilon) + i\Delta(\epsilon)},
\end{equation}
where $\Lambda$ and $\Delta$ are the real and imaginary components of the retarded self energy,
\begin{align}
\Lambda(\epsilon) &= \mathcal{P} \sum_k \frac{|U_{a,k}|^2}{\epsilon-\epsilon_k}, \nonumber \\ 
\Delta(\epsilon) &= \pi\sum_k \left | U_{a,k} \right |^2\delta(\epsilon-\epsilon_k),\label{supp:ISF}
\end{align}
for $\mathcal{P}$ the Cauchy principal value.

The resonance energy and width can be estimated using \textit{ab initio} techniques. This is enabled through the following identity derived from equations~\eqref{supp:ISF}, \eqref{supp:GFa}, and~\eqref{supp:DOSG},
\begin{align}\label{supp:GFaidentity}
|\langle a | \hat{g}(\epsilon) |a \rangle|^2 &= \frac{\pi \sum_\nu|\langle \nu|a\rangle |^2\delta(\epsilon_\nu - \epsilon)}{\Delta(\epsilon)} \nonumber \\
&= \frac{\pi \rho_a(\epsilon)}{\Delta(\epsilon)}
\end{align}
Equation~\eqref{supp:GFaidentity} contains $\rho_a$, the density of states projected on $|a\rangle$. Moreover, this distribution varies with $Q$ as per
\begin{equation}\label{supp:PDOSa}
\rho_a(\epsilon,Q) = \sum_\nu|\langle \nu(Q)|a\rangle |^2\delta(\epsilon_\nu(Q) - \epsilon),
\end{equation}
where $|\nu(Q)\rangle$ and $\epsilon_\nu(Q)$ are the eigenstates and eigenenergies along the reaction coordinate. Following the treatment of Stokbro et al.~\cite{supp:StokbroLUMO}, we estimate the resonance energy from the first moment of the PDOS,
\[
\overline{\epsilon}_a=\frac{\int\epsilon\rho_a(\epsilon)\,d\epsilon}{\int\rho_a(\epsilon)\,d\epsilon},
\]
and an effective width from the square root of its second central moment,
\[
\Delta_a\approx\left[\frac{\int (\epsilon-\overline{\epsilon}_a)^2\rho_a(\epsilon)\,d\epsilon}{\int\rho_a(\epsilon)\,d\epsilon}\right]^{1/2}.
\]

Finally, the resonance energy can be used to define the electron-phonon coupling in the effective Hamiltonian~\eqref{supp:effHam}. This requires relating the excited-state PES to $\overline{\epsilon}_a$ as determined through DFT and equation~\eqref{supp:PDOSa}. Denoting the charge densities of the ground and excited states as $\rho_g$ and $\rho_e$, we approximate that
\begin{equation}\label{supp:relate}
V_e(Q)-V_g(Q) = E[\rho_e(Q)]-E[\rho_g(Q)] \approx \pm \overline{\epsilon}_a(Q),
\end{equation}
where $E[\rho]$ denotes the total electronic energy functional and $\pm$ differentiates between the electron and hole resonance. The accuracy of equation~\eqref{supp:relate} relies on the faithful representation of the excited-state energies using one-electron energies. Or more specifically, the variation of these energies with $Q$, which will ultimately define the coupling strength between vibrational eigenstates.

The validity of this approximation is highly dependent on the system in question. For the C--H stretching mode on the diamond surface, it is expected that equation~\eqref{supp:relate} provides a better representation of the electron resonance than the hole resonance. As demonstrated in the \hyperref[main:sec:EP]{main text}, the electron resonance is associated with the C--H anti-bonding orbital at the $\Gamma$ point. Indeed, this is the lowest unoccupied molecular orbital of the surface electronic ground state, and hence equation~\eqref{supp:relate} is simply the DFT analogue of Koopmans' theorem. In contrast, the hole resonance corresponds to the C--H bonding orbital, which resides deep within the surface valence band. Hence, Koopmans' theorem is less applicable and equation~\eqref{supp:relate} likely provides a poor representation of exchange, correlation, and classical Coulomb interactions.

Ultimately, the approximation in equation~\eqref{supp:relate} must be accepted for compatibility with our computational method. It would be ideal to evaluate the energy functionals for the ground and excited states exactly and circumvent the use of one-electron energies altogether. This would entail construction of the resonance states using equation~\eqref{supp:CLS} and then explicit calculation of the energy using an appropriate DFT functional. Unfortunately, implementing this approach would require the terms $U_{a,k}$, which are readily available in a tight-binding framework but not in plane-wave codes such as VASP. Even with an adequate description of the exchange, correlation, and Coulomb interactions, the extent that electron-phonon coupling within the true many-electron excited state is well represented through a single-electron framework is questionable. For example, single-electron calculations are known to provide a poor description of coupling between the NV centre and bulk diamond phonons\cite{supp:Gali2019}. It is therefore difficult to quantify the error associated with equation~\eqref{supp:relate} without resorting to much higher-level theory. Finally, we emphasise that the challenges encountered in this subsection are not unique to diamond or its surface. Instead, it attests to the general difficulty of modelling electron-phonon interactions using first-principles calculations.

In summary, the electron-phonon coupling term may be approximated as
\begin{align}
\hat{H}_{e-\text{ph}} &= [V_e(Q) - V_g(Q)] |e \rangle \langle e| \nonumber \\
&\approx \overline{\epsilon}_a(Q) |a\rangle \langle a|. \label{supp:finalHEPC}
\end{align}

\subsection{The inelastic tunnelling rate}
\label{supp:sssec:inelast}

The inelastic tunnelling current from tip to sample between distinct vibrational eigenstates $m$ and $n$ can be calculated to second order using Fermi's golden rule as
\begin{equation}\label{supp:IETR}
I^\text{in}_{m\rightarrow n}(V) = \frac{2\pi q}{\hbar}\sum_{\nu,\mu} f(E_\mu -\mu_t)[1-f(\epsilon_\nu-\mu_s+qV)]|T_{\mu m, \nu n}|^2\delta(E_\mu-\epsilon_\nu + \Omega_m-\Omega_n),
\end{equation}
where $\mu_s$ and $\mu_t$ are the Fermi levels for sample and tip (at zero applied bias) and $f$ is the Fermi-Dirac distribution. The coupling matrix elements are given by
\begin{align}\label{supp:transferMat}
T_{\mu m, \nu n} &=  \langle \nu n |(\Delta \hat{V} + \underline{\hat{H}_{e-\text{ph}}})\hat{G}(E_\mu+\Omega_m) (\underline{\Delta \hat{V}}+ \hat{H}_{e-\text{ph}}) | \mu m \rangle,
\end{align}
where 
$\hat{G}(\epsilon) = {(\epsilon - \hat{H}_{s+a}-\hat{H}_\text{ph}+i0^+)}^{-1}$ is the retarded Green's function for the uncoupled electronic and vibrational systems of the surface and adsorbate. It is first necessary to simplify this combined Green's function before evaluating equation~\eqref{supp:transferMat}. This is achieved through the following relation to $\hat{g}(\epsilon)$, the Green's function for the electronic system alone. Consider acting on a vibrational eigenstate as per
\begin{align}
\hat{G}(\epsilon_\nu + \Omega_n) | m\rangle &= \sum_{\nu',m'}\frac{|\nu'm'\rangle\langle m'\nu'| }{\epsilon_\nu + \Omega_n - \epsilon_{\nu'} - \Omega_{m'} + i0^+}|m\rangle \label{supp:derive_eq} \\
&= \sum_{\nu'}\frac{|\nu'\rangle\langle \nu' |}{\epsilon_\nu + \Omega_n-\Omega_m  - \epsilon_{\nu'}+i0^+}|m\rangle \nonumber\\
&= \hat{g}(\epsilon_\nu +\Delta\Omega_{n,m})|m\rangle, \nonumber \\
&\approx \hat{g}(\epsilon_\nu)|m\rangle.
\end{align}
Here $\Delta\Omega_{n,m}=\Omega_n-\Omega_m$ and the final approximation is used only within the adsorbate-projected matrix elements below, when their variation over $|\Delta\Omega_{n,m}|$ is small. This is motivated by the large resonance widths identified the \hyperref[main:sec:EP]{main text} and requires $|\Delta\Omega_{n,m}|\ll\Delta_a$ for the transitions considered.

Continuing, only the combination of underlined terms in equation~\eqref{supp:transferMat} contribute to the scattering rate. They yield
\begin{align}
T_{\mu m, \nu n} &=  \langle \nu   n | \hat{H}_{e-\text{ph}}\hat{G}(\epsilon_\nu+\Omega_n) \Delta \hat{V} | \mu m \rangle \nonumber \\
&\approx \langle \nu   n | \hat{H}_{e-\text{ph}}\hat{g}(\epsilon_\nu) \Delta \hat{V} | \mu m \rangle \nonumber \\
&= \langle \nu n | \left ( \overline{\epsilon}_a|a\rangle\langle a| \right )\hat{g}(\epsilon_\nu)\Delta \hat{V} | \mu m \rangle  \nonumber \\
&= \langle n | \overline{\epsilon}_{a}|m \rangle \langle \nu|a\rangle\langle a| \hat{g}(\epsilon_\nu)\Delta \hat{V} | \mu \rangle \nonumber \\
&= \langle n | \overline{\epsilon}_{a}|m \rangle \langle \nu|a\rangle\langle a| \hat{g}(\epsilon_\nu) \sum_{\nu',\mu'}\Delta V_{\nu',\mu'} |\nu' \rangle \langle \mu' | \mu \rangle \nonumber \\
&= \langle n | \overline{\epsilon}_{a}|m \rangle \langle \nu|a\rangle\sum_{\nu'}\Delta V_{\nu',\mu} \langle a|\hat{g}(\epsilon_\nu)|\nu'\rangle. \label{supp:noapprox}
\end{align}
Equation~\eqref{supp:noapprox} reveals that the matrix elements are composed of three terms: a vibrational coupling, an electronic overlap between the adsorbate state and surface state, and an electronic coupling due to tunnelling. Evaluating the latter is cumbersome as it requires a double sum over the sample states. Fortunately, it can be drastically simplified using equation~\eqref{supp:CLS} as follows
\begin{align}
\langle \nu | a\rangle &\sum_{\nu'} \Delta V_{{\nu'},\mu} \langle a | \hat{g}(\epsilon_\nu)|{\nu'}\rangle \nonumber \\
&= (\langle k | + U_{ak}^{*} \langle a | \hat{g}(\epsilon_{\nu_k}))|a\rangle \sum_{\nu'} \Delta V_{{\nu'},\mu} \langle a | \hat{g}(\epsilon_\nu)|{\nu'}\rangle \nonumber \\
&= \langle k |a\rangle \sum_{\nu'} \Delta V_{{\nu'},\mu} \langle a | \hat{g}(\epsilon_\nu)|{\nu'}\rangle + \langle a |\hat{g}(\epsilon_{\nu_k}) | a\rangle \sum_{\nu'} \Delta V_{{\nu'},\mu} \langle a | \hat{g}(\epsilon_\nu)U_{ak}^{*} |{\nu'}\rangle \nonumber \\
&= \langle k |a\rangle \sum_{\nu'} \Delta V_{{\nu'},\mu} \langle a | \hat{g}(\epsilon_\nu)|{\nu'}\rangle + \langle a |\hat{g}(\epsilon_{\nu_k}) | a\rangle \sum_{\nu'} \Delta V_{{\nu'},\mu} ( \langle \nu_k | - \langle k |)|{\nu'}\rangle \ \ \  \nonumber \\
&=\langle k |a\rangle \sum_{\nu'} \Delta V_{{\nu'},\mu} \langle a | \hat{g}(\epsilon_\nu)|{\nu'}\rangle + \langle a |\hat{g}(\epsilon_{\nu_k}) | a\rangle \sum_{\nu'} \Delta V_{{\nu'},\mu} \bigl(\langle \nu_k | {\nu'}\rangle-\langle k | {\nu'}\rangle\bigr) \nonumber  \\
&= \langle k |a\rangle \sum_{\nu'} \Delta V_{{\nu'},\mu} \langle a | \hat{g}(\epsilon_\nu)|{\nu'}\rangle + \langle a |\hat{g}(\epsilon_{\nu_k}) | a\rangle (\Delta V_{{\nu_k}, \mu}-\Delta V_{k,\mu}), \label{supp:fin}
\end{align}
where the final line has been obtained using the identity
$$\Delta V_{\kappa,\mu} = \sum_{\nu'} \langle \kappa | \nu' \rangle \Delta V_{\nu',\mu},$$
for $\kappa = k$ or~$\nu$.

The first term in equation~\eqref{supp:fin} is assumed to be small compared to the second as it contains an additional overlap term $\langle k | a\rangle$. Recall that the states $|k\rangle$ were diagonalised without $|a\rangle$ and hence $\langle k | a\rangle$ is expected to be negligible. The matrix elements are therefore given by
\begin{align}\label{supp:Tsquared}
|T_{\mu m, \nu n}|^2 &\approx |\langle n | \overline{\epsilon}_{a}|m \rangle |^2 |\langle a | \hat{g}(\epsilon_\nu) |a \rangle|^2 |\Delta V_{k,\mu} - \Delta V_{{\nu_k}, \mu}|^2
\end{align}
Furthermore, the second term of~\eqref{supp:Tsquared} can be approximated using the identities \eqref{supp:GFaidentity} and~\eqref{supp:PDOSa} as
\begin{equation}
|\langle a | \hat{g}(\epsilon_\nu) |a \rangle|^2 = \frac{\pi \sum_{\nu'}|\langle \nu'|a\rangle |^2\delta(\epsilon_{\nu'} - \epsilon_\nu)}{\Delta(\epsilon_\nu)} \approx \frac{\pi \overline{\rho}_s|\langle \nu | a\rangle|^2}{\Delta_a},
\end{equation}
where $|\langle\nu|a\rangle|^2$ is understood as a representative average over states near the resonance energy, so that $\overline{\rho}_s|\langle \nu | a\rangle|^2 \approx \sum_{\nu'}|\langle \nu'|a\rangle |^2\delta(\epsilon_{\nu'} - \epsilon_\nu)$ for $\overline{\rho}_s = \sum_{\nu'}\delta(\epsilon_{\nu'}-\overline{\epsilon}_a)$ the surface density of states at $\overline{\epsilon}_a$, and similarly $\Delta(\epsilon_\nu)\approx \Delta(\overline{\epsilon}_a)\equiv \Delta_a$. 
During H desorption, the approximation that $\epsilon_\nu\approx \overline{\epsilon}_a$ is valid because the bias voltage is specifically chosen to align the tip Fermi level to the adsorbate resonance energy.

These approximations can be incorporated into the matrix elements of equation~\eqref{supp:IETR} to arrive at the final expression for the inelastic tunnelling rate. To leading order in tunnelling and electron-phonon coupling, 
\begin{align}\label{supp:IETRfin}
I^\text{in}_{m\rightarrow n}(V) &\approx \frac{2\pi q}{\hbar}\frac{\pi \overline{\rho}_s}{\Delta_a}|\langle n | \overline{\epsilon}_{a}|m \rangle |^2\sum_{\nu,\mu} f(E_\mu-\mu_t)[1-f(\epsilon_\nu-\mu_s+qV)] \nonumber \\
&\quad\times |\langle \nu | a\rangle |^2| \Delta V_{{\nu_k}, \mu}-\Delta V_{k,\mu}|^2\delta(E_\mu-\epsilon_\nu-\Delta\Omega_{n,m}) \nonumber \\
&\approx \frac{2\pi q}{\hbar}\frac{\pi \overline{\rho}_s }{\Delta_a}|\langle n | \overline{\epsilon}_{a}|m \rangle |^2 \int_{-\infty}^{\infty} f(\epsilon-\mu_t)[1-f(\epsilon-\Delta\Omega_{n,m}-\mu_s+qV)] \nonumber \\
&\quad\times |\langle \nu | a\rangle |^2| \Delta V_{{\nu_k}, \mu} - \Delta V_{k,\mu}|^2\rho_t(\epsilon)\rho_s(\epsilon-\Delta\Omega_{n,m}+qV)\,d\epsilon,
\end{align}
where $\rho_s$ and $\rho_t$ are the tip and sample density of states. Note that the energy and voltage dependence of states $|\nu\rangle$ is implicit and the matrix elements for $\Delta \hat{V}$ have been averaged across energy in accordance with Fermi's golden rule.

Equation~\eqref{supp:IETRfin} bears a strong resemblance to the first-order expression for the elastic tunnelling current. This is a standard result from Bardeen's theory~\cite{supp:bardeen} and is given 
\begin{equation}\label{supp:tun}
I(V) = \frac{2\pi q}{\hbar}\int_{-\infty}^\infty|\Delta V_{\nu,\mu} |^2 \rho_t(E)\rho_s(E+qV) \left [ 1- f(E+qV - \mu_s)\right ]f(E-\mu_t)dE.
\end{equation}
Indeed, the expressions for elastic and inelastic tunneling are related through the vibrational energy transfer and a modification to the tunneling matrix element. Explicitly,
\begin{align}
|\Delta V_{\nu,\mu} |^2 \rightarrow  &|\langle n | \overline{\epsilon}_{a}|m \rangle |^2\frac{\pi \overline{\rho}_s|\langle \nu | a\rangle |^2}{\Delta_a} | \Delta V_{{\nu_k}, \mu} - \Delta V_{k,\mu}|^2 \nonumber \\
&=|\langle n | \overline{\epsilon}_{a}|m \rangle |^2\frac{\pi \overline{\rho}_s|\langle \nu | a\rangle |^2}{\Delta_a}|\langle \mu | \Delta \hat{V}  \big [ \hat{g}^{\dagger}(\epsilon_{\nu_k}) U_{a,k} |a\rangle \big ] |^2.\label{supp:importantEq}
\end{align}
The expression~\eqref{supp:importantEq} contains a wealth of detail regarding the physics of desorption. These include the rate, resolution, and voltage requirements, which are now explored. 

Firstly, the pre-factor contains a term $|\langle n | \overline{\epsilon}_{a}|m \rangle |^2$ which describes the coupling strength between vibrational states. Recall that equation~\eqref{supp:derive_eq} was obtained using the approximation $|\Delta \Omega_{n,m}|\ll\Delta_a$, which makes this approximation applicable when the energy transfer is small compared to the resonance width. This is consistent with the physical interpretation depicted in \hyperref[main:fig:IETdiag]{Figure~4} of the main text, in which scattering is facilitated by broadening of the adsorbate state to form a resonance. Consequently, a single tunnelling electron can excite/de-excite multiple vibrational levels to first order in $\hat{H}_{e-\text{ph}}$. This is a new result which emerges from the generalised treatment of e-p coupling and anharmonicity. It cannot be obtained using previous works which are constrained to linear coupling between harmonic modes. For example, due to symmetry constraints previous treatments require second-order interactions to obtain non-zero amplitudes for transitions of the form $m\rightarrow m+2$~\cite{supp:StokbroLUMO}. However, these transitions drastically increase the rate of bond heating. As demonstrated in the results of the \hyperref[main:sec:CC]{main text}, we find that they are essential for H desorption on diamond surfaces.

Secondly, the term $|\langle \nu | a\rangle |^2$ demonstrates that inelastic scattering can only occur when the overlap between sample and adsorbate wavefunctions is large. Following equation~\eqref{supp:PDOSa}, this overlap is maximised at the resonance energy of $\overline{\epsilon}_a$. Hence, the majority of scattering occurs when carriers tunnel via the resonance. This is the source of the voltage requirement for desorption. The tip Fermi level must be either higher in energy than the electron resonance or lower in energy than the hole resonance. This voltage requirement is re-enforced by the form of the matrix elements. They demonstrate explicitly that all inelastic scattering occurs via the resonance. We have emphasised this through the second line of equation~\eqref{supp:importantEq}, which re-casts the tunnelling elements into a form resembling equation~\eqref{supp:CLS}.

For tunnelling dominated by the resonance state, the ratio of inelastic to elastic current can be quantified as
\begin{equation}\label{supp:ratiol}
\frac{I^\text{in}_{m\rightarrow n}}{I} \approx |\langle n | \overline{\epsilon}_{a}|m \rangle |^2\frac{\pi \overline{\rho}_s|\langle \nu | a\rangle |^2}{\Delta_a} \approx |\langle n | \overline{\epsilon}_{a}|m \rangle |^2\frac{\pi \overline{\rho}_a}{\Delta_a}. 
\end{equation}
The final approximation is made by averaging $\overline{\rho}_s|\langle \nu | a \rangle|^2$ near the resonance energy. As discussed in the \hyperref[main:sec:EP]{main text}, identifying $I$ with the measured elastic current additionally requires that this current is dominated by the target resonance. Equation~\eqref{supp:ratiol} is extremely valuable for simulation purposes. Once the unknown parameters are determined using \textit{ab initio} techniques or other means, it can be directly substituted into the rate model, \hyperref[main:matMEf]{equation~(3)} of the main text, to calculate the desorption rate as a function of elastic tunnelling current. This is a practical necessity, as the elastic current, not the inelastic current, is the controlled variable during STM operation.

Finally, the spatial variation in the coupling term $|\Delta V_{{\nu_k}, \mu} - \Delta V_{k,\mu}|^2$ determines the desorption resolution. Whereas the sample wavefunctions are de-localised, the resonance has a well-defined spatial extent which can be determined explicitly through construction of $\hat{g}^{\dagger}(\epsilon_{\nu_k}) U_{a,k} |a\rangle$. The inelastic tunnelling rate through the resonance can then be simulated as a function of tip position using equation~\eqref{supp:IETRfin}. By incorporating this spatial information into the desorption rate model, one can use a variety of metrics to define the desorption resolution. These ideas are developed in \cite[Chapter~5]{supp:ObergThesis2024} and applied to the H-terminated diamond surface. Regardless, it is still important here to discuss the limitations of DFT codes in constructing the resonance wavefunctions.

Explicit calculation of $\hat{g}^{\dagger}(\epsilon_{\nu_k}) U_{a,k} |a\rangle$ requires knowledge of the coupling matrix elements $U_{a,k}$ between surface and adsorbate. These are not directly accessible in plane-wave codes such as VASP and are ideally suited for tight-binding frameworks. Unfortunately, such frameworks are not used in this work hence further approximation is required for compatibility with VASP. The approach adopted here is to substitute
\begin{equation}\label{supp:subsub}
|\Delta V_{{\nu_k}, \mu} - \Delta V_{k,\mu}|^2 \rightarrow |\langle\nu_k|a\rangle|^2| \Delta V_{a,\mu} |^2,
\end{equation}
thereby approximating the tip coupling using the isolated adsorbate orbital while retaining its overlap with the sample states. Equation~\eqref{supp:IETRfin} can be formally derived with this modified matrix element using the same approach as above, if one employs the simplified tunnelling matrix
$$\Delta \hat{V} = \sum_{\mu}\Delta V_{a,\mu} |a\rangle\langle \mu | + \text{h.c.}$$

The tip-to-adsorbate tunnelling matrix elements are therefore calculated using the isolated adsorbate state. While this approach is accessible and convenient, it likely overestimates the tunnelling resolution. As the surface wavefunctions are de-localised, electronic interactions should increase the spatial extent of $|a\rangle$ as it broadens to form a resonance. Consequently, we recommend that future work looking to calculate quantities such as a desorption resolution should forgo plane-wave codes such as VASP and instead use tight-binding frameworks. To summarise, this section has derived an expression for the inelastic tunnelling current which is applicable to anharmonic systems. An important result is equation~\eqref{supp:ratiol}, which demonstrates that the inelastic current can be expressed as a function of the elastic current plus a pre-factor.

\FloatBarrier
%

% Bibliography embedded for self-contained arXiv compilation.

\end{document}